\pdfoutput=1
\documentclass[11pt,a4paper]{article}

\usepackage[utf8]{inputenc}
\usepackage[T1]{fontenc}
\usepackage{lmodern}
\usepackage{microtype}
\usepackage[margin=1in]{geometry}
\usepackage{setspace}
\usepackage{amsmath,amssymb,amsthm}
\usepackage{bm}
\numberwithin{equation}{section}

\usepackage{booktabs}
\usepackage{threeparttable}
\usepackage{graphicx}
\usepackage{caption}
\usepackage{subcaption}
\usepackage{float}
\graphicspath{{figures/}}
\usepackage{tabularx}
\usepackage{array}
\usepackage{adjustbox}
\usepackage{tikz}
\usepackage{pgfplotstable}
\pgfplotsset{compat=1.17}
\pgfplotstableset{exported/.style={col sep=comma, comment chars={\#},
  fixed, fixed zerofill, precision=2,
  every head row/.style={before row=\toprule, after row=\midrule},
  every last row/.style={after row=\bottomrule}}}

\usepackage[british]{babel}
\usepackage{csquotes}
\usepackage[style=apa,backend=biber,natbib=true]{biblatex}
\DeclareLanguageMapping{british}{british-apa}
\usepackage[dvipsnames]{xcolor}
\usepackage[colorlinks=true,linkcolor=blue!50!black,citecolor=blue!50!black,urlcolor=blue!50!black]{hyperref}
\usepackage[nameinlink,capitalise]{cleveref}

\usepackage[toc,page]{appendix}

\newcommand{\E}{\mathbb{E}}

\newcommand{\floatnote}[1]{\par\vspace{4pt}\noindent{\raggedright\scriptsize #1\par}}

\newcommand{\phiHeadline}{0.05}
\newcommand{\phiGridMin}{0.05}
\newcommand{\phiGridMax}{0.30}
\newcommand{\winsorPct}{1}
\newcommand{\interestRate}{0.08}
\newcommand{\deltaData}{0.25}
\newcommand{\nPortfolios}{10}
\newcommand{\maxLevelJump}{10}
\newcommand{\minCapitalSharePct}{0.1}
\newcommand{\minFragmentYears}{5}
\newcommand{\firstFitYear}{1995}
\newcommand{\baseYear}{2017}
\newcommand{\nCvFolds}{3}
\newcommand{\neweyWestLags}{3}
\newcommand{\dmWeightClipLow}{0.25}
\newcommand{\dmWeightClipHigh}{4}
\newcommand{\dmShareCap}{10.6}
\newcommand{\orgShareOfSga}{0.06}
\newcommand{\orgDepreciation}{0.20}
\newcommand{\intangibleRateCap}{3}
\newcommand{\cleanPowTenTol}{0.15}
\newcommand{\cleanPowTenFactor}{1.4}
\newcommand{\cleanNeighbourAgreement}{2}
\newcommand{\cleanReversalFactor}{3}
\newcommand{\imputeMaxGap}{2}
\newcommand{\nFirmsPanel}{6{,}911}
\newcommand{\nFirmYearsPanel}{97{,}639}
\newcommand{\yearMinPanel}{1992}
\newcommand{\yearMaxPanel}{2025}
\newcommand{\nFirmsFit}{3{,}541}
\newcommand{\nFirmYearsFit}{41{,}760}
\newcommand{\yearMinFit}{1995}
\newcommand{\yearMaxFit}{2025}
\newcommand{\aggPhysicalPct}{54.5}
\newcommand{\aggLabourPct}{6.0}
\newcommand{\aggDataPct}{1.6}
\newcommand{\aggRdPct}{36.6}
\newcommand{\aggOrgPct}{1.3}
\newcommand{\aggStockValuePct}{1.5}
\newcommand{\stockValueOverAverageCost}{3.17}
\newcommand{\stockValueOverFullCost}{1.57}
\newcommand{\dataTotalOverFullCost}{1.66}
\newcommand{\aggRentPct}{0.1}
\newcommand{\dataTermIntegrationPct}{63.2}
\newcommand{\thetaP}{13.79}
\newcommand{\thetaSeP}{3.18}
\newcommand{\thetaLdm}{0.00}
\newcommand{\thetaD}{10.46}
\newcommand{\thetaSeD}{11.14}
\newcommand{\thetaLo}{3.41}
\newcommand{\thetaSeLo}{1.54}
\newcommand{\thetaRd}{17.17}
\newcommand{\thetaSeRd}{1.65}
\newcommand{\fitXsRsq}{0.83}
\newcommand{\fitTsRsq}{0.54}
\newcommand{\fitMaeOverVr}{0.20}
\newcommand{\cvTrainPortfolioRsqCrossSection}{0.93}
\newcommand{\cvTrainPortfolioRsqTimeSeries}{0.63}
\newcommand{\cvTrainFirmRsqClipped}{0.05}
\newcommand{\cvTrainFirmRsqRaw}{\ensuremath{-}0.09}
\newcommand{\cvTimeTestPortfolioRsqCrossSection}{0.76}
\newcommand{\cvTimeTestPortfolioRsqTimeSeries}{0.55}
\newcommand{\cvTimeTestFirmRsqClipped}{0.03}
\newcommand{\cvTimeTestFirmRsqRaw}{\ensuremath{-}0.06}
\newcommand{\cvFirmTestPortfolioRsqCrossSection}{0.87}
\newcommand{\cvFirmTestPortfolioRsqTimeSeries}{0.53}
\newcommand{\cvFirmTestFirmRsqClipped}{0.05}
\newcommand{\cvFirmTestFirmRsqRaw}{\ensuremath{-}0.44}
\newcommand{\robPhiZeroFiveDataAggPct}{1.6}
\newcommand{\robPhiZeroFiveDataAvgPct}{2.9}
\newcommand{\robPhiZeroFivePremium}{3.36}
\newcommand{\robPhiZeroFiveStockValueOverAverageCost}{3.17}
\newcommand{\robPhiZeroFiveThetaD}{10.46}
\newcommand{\robPhiZeroFiveThetaP}{13.79}
\newcommand{\robPhiZeroFiveThetaLo}{3.41}
\newcommand{\robPhiZeroFiveXsRsq}{0.83}
\newcommand{\robPhiOneZeroValue}{0.10}
\newcommand{\robPhiOneZeroDataAggPct}{1.4}
\newcommand{\robPhiOneZeroDataAvgPct}{2.7}
\newcommand{\robPhiOneZeroPremium}{2.93}
\newcommand{\robPhiOneZeroStockValueOverAverageCost}{2.54}
\newcommand{\robPhiOneZeroThetaD}{9.92}
\newcommand{\robPhiOneZeroThetaP}{13.73}
\newcommand{\robPhiOneZeroThetaLo}{3.52}
\newcommand{\robPhiOneZeroXsRsq}{0.83}
\newcommand{\robPhiOneFiveValue}{0.15}
\newcommand{\robPhiOneFiveDataAggPct}{1.4}
\newcommand{\robPhiOneFiveDataAvgPct}{3.0}
\newcommand{\robPhiOneFivePremium}{2.98}
\newcommand{\robPhiOneFiveStockValueOverAverageCost}{2.36}
\newcommand{\robPhiOneFiveThetaD}{11.46}
\newcommand{\robPhiOneFiveThetaP}{13.62}
\newcommand{\robPhiOneFiveThetaLo}{3.53}
\newcommand{\robPhiOneFiveXsRsq}{0.83}
\newcommand{\robPhiTwoZeroValue}{0.20}
\newcommand{\robPhiTwoZeroDataAggPct}{1.3}
\newcommand{\robPhiTwoZeroDataAvgPct}{2.6}
\newcommand{\robPhiTwoZeroPremium}{2.74}
\newcommand{\robPhiTwoZeroStockValueOverAverageCost}{1.87}
\newcommand{\robPhiTwoZeroThetaD}{8.21}
\newcommand{\robPhiTwoZeroThetaP}{13.40}
\newcommand{\robPhiTwoZeroThetaLo}{3.71}
\newcommand{\robPhiTwoZeroXsRsq}{0.83}
\newcommand{\robPhiThreeZeroDataAggPct}{1.4}
\newcommand{\robPhiThreeZeroDataAvgPct}{2.3}
\newcommand{\robPhiThreeZeroPremium}{2.92}
\newcommand{\robPhiThreeZeroStockValueOverAverageCost}{1.43}
\newcommand{\robPhiThreeZeroThetaD}{0.00}
\newcommand{\robPhiThreeZeroThetaP}{13.43}
\newcommand{\robPhiThreeZeroThetaLo}{3.72}
\newcommand{\robPhiThreeZeroXsRsq}{0.83}
\newcommand{\robPhiThreeZeroObjectiveOverBest}{1.005}
\newcommand{\robThetaDZeroPhiZeroFiveDataAggPct}{0.6}
\newcommand{\robThetaDZeroPhiZeroFiveDataAggPctTwoDp}{0.59}
\newcommand{\robThetaDZeroPhiZeroFiveDataAvgPct}{1.0}
\newcommand{\robThetaDZeroPhiZeroFivePremium}{1.24}
\newcommand{\robThetaDZeroPhiZeroFiveStockValueOverAverageCost}{1.05}
\newcommand{\robThetaDZeroPhiZeroFiveThetaD}{0.00}
\newcommand{\robThetaDZeroPhiZeroFiveThetaP}{12.90}
\newcommand{\robThetaDZeroPhiZeroFiveThetaLo}{4.47}
\newcommand{\robThetaDZeroPhiZeroFiveXsRsq}{0.83}
\newcommand{\ciDataAggPctLow}{0.5}
\newcommand{\ciDataAggPctHigh}{3.8}
\newcommand{\ciPremiumLow}{1.24}
\newcommand{\ciPremiumHigh}{7.75}
\newcommand{\gridZeroFiveTermRentPct}{0.1}
\newcommand{\gridZeroFiveStockValueOverFullCost}{1.57}
\newcommand{\gridThreeZeroTermRentPct}{0.7}
\newcommand{\gridThreeZeroStockValueOverFullCost}{0.71}
\newcommand{\gridThreeZeroObjectiveOverBest}{1.005}
\newcommand{\beaFirstYear}{2002}
\newcommand{\beaLastYear}{2023}
\newcommand{\beaGrowthBeaNetStock}{1.74}
\newcommand{\beaGrowthFullCostPreTaxChained}{3.30}
\newcommand{\beaGrowthStockValueChained}{3.33}
\newcommand{\beaStockShareInOurIndustriesPct}{65.5}
\newcommand{\beaOurAverageCostShareInOurIndustriesPct}{93.4}
\newcommand{\negativeShadowPriceFirmYearsPct}{0.0}
\newcommand{\negativeShadowPriceStockValuePct}{0.0}
\newcommand{\negativeShadowPriceDataStockPct}{0.0}
\newcommand{\stepTwoAggPhysicalPct}{51.3}
\newcommand{\stepTwoAggLabourPct}{9.0}
\newcommand{\stepTwoAggRdPct}{38.3}
\newcommand{\stepTwoXsRsq}{0.83}
\newcommand{\stepTwoTsRsq}{0.53}
\newcommand{\stepThreeAggPhysicalPct}{54.5}
\newcommand{\stepThreeAggLabourPct}{6.0}
\newcommand{\stepThreeAggRdPct}{36.6}
\newcommand{\stepThreeXsRsq}{0.83}
\newcommand{\stepThreeTsRsq}{0.54}
\newcommand{\sizeQThreeDataPct}{2.7}
\newcommand{\sizeQFiveDataPct}{1.4}
\newcommand{\sizeWithinSectorQFiveDataPct}{1.4}
\newcommand{\sectorStockValueOverAverageCostMin}{2.99}
\newcommand{\sectorStockValueOverAverageCostMax}{3.45}
\newcommand{\sectorConsumerNonCyclicalsPredictionOverValue}{0.47}
\newcommand{\sectorEnergyPredictionOverValue}{1.63}
\newcommand{\nFirmsFitFirstYear}{993}
\newcommand{\dataBnFirstYear}{84}
\newcommand{\nFirmsFitLastYear}{1{,}041}
\newcommand{\dataBnLastYear}{345}
\newcommand{\dataAggPctLastYear}{1.4}
\newcommand{\dataGrowthFactor}{4.10}
\newcommand{\balancedFirms}{448}
\newcommand{\balancedFirstYear}{2005}
\newcommand{\valueChangeQuantityPct}{86.7}
\newcommand{\valueChangePricePct}{24.5}
\newcommand{\valueChangeRentPct}{6.2}
\newcommand{\valueChangeEntryPct}{49.0}
\newcommand{\valueChangeExitPct}{\ensuremath{-}66.5}
\newcommand{\beloPublishedThetaP}{1.50}
\newcommand{\beloPublishedThetaSeP}{1.00}
\newcommand{\beloPublishedThetaL}{11.26}
\newcommand{\beloPublishedThetaSeL}{0.69}
\newcommand{\beloPublishedThetaK}{12.47}
\newcommand{\beloPublishedThetaSeK}{0.77}
\newcommand{\cleanRescaledTotal}{2{,}040}
\newcommand{\cleanBlankedTotal}{1{,}538}
\newcommand{\cleanEvRowsDropped}{2{,}379}
\newcommand{\cleanPpeRescaled}{44}
\newcommand{\cleanPpePresent}{131{,}404}
\newcommand{\cleanPpeRescaledPctTwoDp}{0.03}
\newcommand{\cleanPpeReversals}{224}

\title{The Economic Value of Data Capital\\
       \large Evidence from an Investment-Based Decomposition of Firm Value\thanks{
We are especially grateful to Dr Alex Coleman and Scott Heather for supporting the
project that led to this paper, without whom this work would not have been
possible, and for their early contributions and discussions on the topic. We also thank Nicky Wonder
for helpful comments and reflections on the draft.\par The authors used Claude (Opus~5.5 and Sonnet~5.5) for exploring, coding and drafting; all outputs were reviewed. The views expressed in this paper are those of the authors and do not necessarily reflect those of their affiliated institutions. All
remaining errors are our own.\par
\emph{Data availability:} the firm data was obtained from Workspace and Datastream, provided by the London Stock Exchange Group (formerly Refinitiv). We are not permitted to share any raw data, and therefore cannot provide a replication package. All national data used is public.}}
\author{Yanik-Pascal F{\"o}rster\thanks{Corresponding author} \thanks{Anmut Consulting Ltd. Email: \href{mailto:yanik.foerster@anmut.co.uk}{yanik.foerster@anmut.co.uk}.}
   \and Luca Gamberi\thanks{Anmut Consulting Ltd and Bennett School of Public Policy, University of Cambridge. Email: \href{mailto:luca.gamberi@anmut.co.uk}{luca.gamberi@anmut.co.uk}.}
   \and Julia M.\ Schmidt\thanks{Universit\'e Paris Dauphine--PSL. Email: \href{mailto:julia.schmidt@dauphine.psl.eu}{julia.schmidt@dauphine.psl.eu}.}}
\date{December 2026}

\begin{document}
\maketitle

\emph{Working paper.} This is a preliminary version, circulated for discussion and comment. The results, estimates and interpretation are subject to change, and some analyses, robustness checks and extensions are omitted or only summarised here; they will follow in later versions.

\begin{abstract}
  \noindent
  How much of firm value is attributable to data capital,
  and how does its economic value relate to its production
  cost?
  We extend an investment-based decomposition of firm
  value to account for internally produced data capital.
  Using occupational information on data-producing labour,
  we construct data capital stocks for listed US firms
  over \yearMinFit--\yearMaxFit.
  In our baseline specification, total data-related value
  reaches \$\dataBnLastYear\ billion in \yearMaxFit\ (in \baseYear\
  dollars), accounting for \dataAggPctLastYear\ per cent of the combined
  predicted enterprise value of firms in our sample.
  Data accounts for particularly high shares of firm
  value in Industrials, Technology and Consumer
  Non-Cyclicals.
  Its total value grows by a factor of \dataGrowthFactor\
  over the sample period, primarily driven by capital accumulation
  rather than asset revaluation. Our framework further distinguishes the value of
  existing data assets from economic rents associated
  with future data production, whose relative importance
  depends on the degree of decreasing returns in
  data production. The estimated economic value of existing data assets
  is \stockValueOverAverageCost\ times their labour-cost
  valuation and \stockValueOverFullCost\ times their
  estimated full production cost.
  \medskip

  \end{abstract}

\clearpage

\section{Introduction}
\label{sec:intro}
Data allows firms to learn from past economic activity
and use that knowledge to improve future production.
A manufacturing firm, for instance, can use historical
machine data to train algorithms that predict equipment
failures and reduce production downtime.
The same data can be used repeatedly and generate
economic benefits over several years.
Yet, while considerable progress has been made in
measuring intangible assets such as software, R\&D
and organisational capital, firm-level evidence on
how much the data held by firms is worth remains scarce \citep{coyle2026}.

An important step towards measuring data capital is
its recognition as a distinct produced asset in the
2025 revision of the System of National Accounts
(SNA), the international framework for measuring
economic activity \citep{sna2025}.
Since firms often produce data for their own use,
market prices are rarely available.
The SNA therefore recommends valuing internally
produced data at the sum of its production costs.
However, knowing how much a firm spends on producing
data does not necessarily tell us how much value
this data generates for the firm.
We therefore ask how much of firm value is attributable to data capital, and how the economic value of data assets compares with their production cost.

To address these questions, we build on the idea that
the market value of a firm reflects, in part, the
value of its productive assets.
\citet{belo2022} develop a framework that uses firms'
investment decisions and market valuations to estimate
how much physical capital, labour and intangible
capital contribute to firm value.
We extend their approach to account for data capital.
We build data capital stocks in the same way statistical offices do and estimate their worth from the market value of firms. We use this framework to examine (i) how much of firm value data accounts for, (ii) how this data-related value varies across industries, (iii) how it changes over time, (iv) how it divides between existing data assets and rents from future data production, and (v) how the value of data assets compares with their production cost and with the experimental estimates of statistical offices.

Our starting point is the time employees devote
to producing data.
Since this information is not available at the firm
level, we combine occupational and industry-level
statistics with firm-level employment and accounting
data to estimate it.
We use these estimates to construct data capital
stocks and measure their production cost.
We then use our model to estimate the economic
value of these assets.
This allows us to compare the production cost
and economic value of the same data stock.
Our empirical analysis covers \nFirmYearsFit\ firm-year observations of \nFirmsFit\ listed US firms over the period \yearMinFit--\yearMaxFit.

In our baseline specification, total data-related
value across listed US firms in our sample reaches
\$\dataBnLastYear\ billion in \yearMaxFit, expressed in
constant \baseYear\ dollars. The firms in our sample account for about 71 per cent of the broadly comparable, publicly traded equity reported in the Financial Accounts
of the United States \citep{fedz1}.\footnote{Our sample adds up to a
market equity of \$42.6 trillion in \yearMaxFit\ in
current dollars. The figure used for reference is from Series
LM103164115, nonfinancial corporate business,
publicly traded corporate equities, \$60{,}315
billion.}
The data-related value corresponds to \dataAggPctLastYear\ per cent of their combined
predicted enterprise value.
Over the entire sample period, the corresponding
data share averages \aggDataPct\ per cent.
The value attributed to data as a distinct asset
should be distinguished from the broader economic
benefits of using data in combination with other
productive inputs, such as software, R\&D and
organisational capital.

The contribution of data to firm value varies
substantially across industries, with particularly
high shares in Industrials, Technology and Consumer
Non-Cyclicals.
These differences primarily reflect variation
in the amount of data capital valued at labour
cost relative to firm value.

Between \yearMinFit\ and \yearMaxFit, total
data-related value across firms in our sample
grows from \$\dataBnFirstYear\ billion to
\$\dataBnLastYear\ billion in constant \baseYear\
dollars, a factor of \dataGrowthFactor, while its
share of their combined predicted enterprise
value remains broadly unchanged.
This growth is primarily driven by firms
accumulating more data capital.

Firm value reflects both the data firms already hold and their capacity to produce data in the future.
Under decreasing returns in data production, the
average product of data-producing labour exceeds
its marginal product, giving rise to economic rents.
The present value of these rents contributes to
firm value but is not part of the value of existing
data assets.
Since we do not directly observe the quantity of data
produced by firms, we examine how our estimates vary
with the degree of decreasing returns in data production.
Across the specifications considered, data accounts
for \robPhiTwoZeroDataAggPct\ to
\robPhiZeroFiveDataAggPct\ per cent of aggregate
predicted firm value.
The share attributable to rents from future data
production increases with the degree of decreasing
returns, reaching approximately half of total
data-related value.
Although these specifications explain observed firm
valuations almost equally well, they imply substantially
different valuations of existing data assets.

In our baseline specification, the estimated economic value of existing data
assets is \stockValueOverAverageCost\ times their
labour-cost valuation.
Accounting for other production costs, using
estimates from the US Bureau of Economic Analysis
(BEA) \citep{santiagocalderon2026}, reduces this ratio to
\stockValueOverFullCost.
Within our model, much of the difference between
economic value and production cost is explained by
the costs of integrating newly produced data
into the existing data stock.
We also compare our results with the experimental
estimates of data assets published by BEA.
Our estimates are of the same broad order of magnitude
as BEA's, despite covering a more restricted
population of firms.
However, our estimates indicate faster growth in
data capital, even when both approaches value
data at production cost.
The industry distribution of data capital also
differs between the two approaches.
These findings highlight the importance of the
assumptions underlying the construction of data
capital stocks, including those used in cost-based
statistical measures.

Our framework provides a way to measure data assets at the firm level and to estimate their contribution to firm value.
In steady state, the economic value of data assets in our model equals the sum of their production costs only when data production has constant returns and the firm bears no costs of adjusting its workforce or integrating new data. Decreasing returns and these costs each raise economic value above production cost, so a sum-of-costs valuation is likely to lie below economic value, as it does in most of our specifications.
Additional evidence on how data output responds to
the resources firms devote to data production would improve the measurement of this
value.

\paragraph{Related literature.}
\label{sec:lit}

Our paper builds on three strands of literature:
the decomposition of firm value, the economics
and valuation of data, and the measurement of
intangible capital.

A longstanding literature uses market valuations
to estimate the economic importance of intangible
assets \citep{hall2001,brynjolfsson2002}.
Under suitable homogeneity conditions, firm value
can be expressed as the sum of its productive inputs
valued at their shadow prices
\citep{hayashi1982,hayashiinoue1991,MerzYashiv}.
\citet{belo2022} use this approach to estimate the
contribution of physical capital, labour, knowledge
capital and brand capital to firm value.
We extend their framework to account for internally
produced data capital, building on earlier work
on the internal production of intangible assets
\citep{hall2000,mcgrattanprescott2010}.
A related empirical contribution is \citet{tambe2020},
who use information on IT employment and market
valuations to estimate the quantity and price of
digital capital.
We focus specifically on data, distinguishing its
production from its accumulation as a capital stock.
Our framework also relates to \citet{crouzeteberly2023},
who distinguish the value of installed intangible
capital from economic rents.
In our model, these rents arise from decreasing
returns in data production.

The second strand of literature studies the economic
value of data. Unlike many other productive assets,
data is non-rival and can be used repeatedly
\citep{jonestonetti2020}.
Its value depends on the knowledge firms already
possess \citep{farboodi2021,veldkampchung2024,
baleyveldkamp2025,bajari2019} and on complementary
inputs such as computing, skills and organisational
capital \citep{tambe2014,demirer2024}.
The same dataset can therefore have different
economic values to different users
\citep{farboodi2025}.
Its production cost alone reveals little about
these differences in value. A growing empirical literature develops methods
to estimate the economic value of data
\citep{veldkamp2023,baleyveldkamp2025,coylemanley2024}.
These include estimates based on the cash flows
generated by networked customer data
\citep{bian2026}, the information contained in firms'
revenue forecasts \citep{bhutani2026}, and the option
value of future uses of individual datasets
\citep{coylegamberi2024}.

Our approach is inspired by
\citet{abisveldkamp2024}, who use hiring and wage
information to estimate data stocks and knowledge
production functions in investment management.
We integrate their mechanism into our investment framework,
accounting for the costs of adjusting the workforce
and integrating newly produced data into existing
information systems \citep{farboodi2021}.

Our work also relates to \citet{corhay2025data},
who study data, markups and expected returns within
an investment-based asset-pricing framework.
While they estimate the marginal value of data
scientists, we distinguish the value of these
workers from that of the accumulated data stock.
Our approach thus allows us to estimate the economic
value of data alongside other productive assets,
without directly observing the revenues generated
by data.

Finally, our paper contributes to the literature
on the measurement of intangible capital.
\citet{corrado2005,corrado2009} extend the asset
boundary to include a broader range of intangible
assets, establishing a framework for measuring
intangible investment and its contribution to
productivity growth
\citep{haskelwestlake2018,corrado2022jep}.
The recognition of data as a distinct produced
asset in SNA 2025 extends this framework
\citep{sna2025,handbook2025}. Measuring investment in data requires identifying
the resources firms devote to data production.
Early contributions use occupational employment
and estimates of the time workers spend producing
data \citep{statcan2019,rassier2019,goodridge2022},
while more recent work uses text analysis to
identify data-producing activities
\citep{santiagocalderonrassier2025,schmidt2026}.
These methods underpin experimental estimates of
data assets in the United States
\citep{santiagocalderon2026} and their incorporation
into growth accounting \citep{samuels2026}.
Related work examines the measurement of data
within the broader category of intangible capital
\citep{corradodata2025}.

\paragraph{Contribution.}

Our paper connects the statistical measurement of
data capital with its economic valuation.
Building on existing methods for measuring
data-producing labour, we construct firm-level
data capital stocks and estimate their economic
value.
By comparing the production cost and economic
value of the same stock, we establish a direct
link between statistical measures of data capital
and its contribution to firm value.

Our theoretical contribution is to extend the
investment-based decomposition of firm value
to internally produced data capital.
In accounting for decreasing returns in data
production, we distinguish the economic value
of existing data assets from rents associated
with future data production.
This distinction allows us to establish which
part of data-related firm value corresponds to
an existing productive asset.

The remainder of the paper is organised as follows.
\Cref{sec:framework} presents the theoretical framework, with further details in \cref{app:framework},
\cref{sec:data} describes the data, with further details in \cref{app:data}, and
\cref{sec:estimation} presents the estimation strategy.
\Cref{sec:results} discusses the results, and
\cref{sec:conclusion} concludes.
Some additional results and robustness exercises are
reported in \cref{app:empirical,app:robustness}, and more will be added in later versions of this paper.

\section{Theoretical framework}\label{sec:framework}

This section develops a model of firm value in which
data enters as a distinct form of intangible capital.
We extend the framework of \citet{belo2022} by modelling
how firms produce data using labour and accumulate data
capital over time. This allows us to derive its economic
value from the firm's optimal employment and investment
decisions. We describe the economic environment and the firm's
optimisation problem, characterise the optimal decisions,
and derive the resulting decomposition of firm value.
We then establish the relationship between the economic
value of data capital and its production cost.
\Cref{app:framework} provides the derivations.

\subsection{Economic environment}
\label{sec:fw:model}

\paragraph{Production.}

Time is discrete and indexed by $t$, with each
period corresponding to one year. We consider
a firm in partial equilibrium that takes wages,
separation rates, tax rates and discount factors
as given.

The firm holds four types of capital: physical
capital $K^p_t$, data capital $K^d_t$, R\&D capital
$S^{rd}_t$ and organisation capital $S^{org}_t$.
We distinguish between labour devoted to data
production, $L^{dw}_t$, and other labour, $L^O_t$.
The two are not necessarily separate occupational groups.
They split each worker's working time between data work and other activities,
so that $L^{dw}_t$ counts workers weighted by the share of their time spent on data work and $L^O_t$ counts the remainder.
Stocks are measured at the end of period $t$
and enter the firm's operating profit function
in period $t+1$:

\begin{equation}
    \Pi_{t+1}
    =\Pi(K^p_t,L^O_t,K^d_t,S^{rd}_t,S^{org}_t;X_{t+1}),
\end{equation}
where $\Pi_{t+1}$ denotes operating profits before
labour costs, adjustment costs and taxes, and
$X_t$ captures exogenous factors affecting
profitability, such as productivity and demand. We assume that the
operating profit function is homogeneous of
degree one in its productive inputs.
We further assume that labour devoted to data
production affects operating profits exclusively
through its contribution to the data capital stock.\footnote{Because $L^{dw}_t$ is a share of each worker's time rather than a group of workers,
the assumption concerns hours:
the hours a worker spends on data work raise profit only through the data they produce,
and the remaining hours are other labour.} Notice further that we include organisation capital in place of the
brand capital considered by \citet{belo2022}.
This allows us to account for organisational
investments separately from investments in data
and R\&D.

\paragraph{Capital accumulation.}

Physical, R\&D and organisation capital accumulate
according to
\begin{align}
    K^p_{t+1}
    &=(1-\delta^p)K^p_t+I^p_{t+1},\\
    S^j_{t+1}
    &=(1-\delta^j)S^j_t+I^j_{t+1},
    \qquad j\in\{rd,org\},
\end{align}
where $I^p_{t+1}$ and $I^j_{t+1}$ denote investments and
$\delta^p$ and $\delta^j$ the depreciation rates of the
physical and intangible stocks. We hold these rates
constant to keep the notation simple, although our
derivation does not depend on it. In the data, physical capital
depreciates at each firm's reported rate in each year
(\cref{sec:data:capital}). Following \citet{belo2022}, investment is subject
to quadratic adjustment costs:
\begin{equation}
    C^p_{t+1}=\frac{\theta_p}{2}
    \left(\frac{I^p_{t+1}}{K^p_t}\right)^2K^p_t,
    \qquad
    C^j_{t+1}=\frac{\theta_j}{2}
    \left(\frac{I^j_{t+1}}{S^j_t}\right)^2S^j_t,
\end{equation}
where $\theta_p$ and $\theta_j$ govern the magnitude
of adjustment costs for each type of capital. We set $\theta_{org}=0$, thereby valuing
organisation capital at its after-tax replacement
cost. \Cref{sec:est:equation} explains why.

\paragraph{Labour.}
Labour is a quasi-fixed input: firms can adjust
their workforce over time but incur costs when
hiring or laying off workers.
For each labour type $\ell\in\{dw,O\}$, employment
evolves according to
\begin{equation}
    L^\ell_{t+1}=(1-q^\ell_{t+1})L^\ell_t
    +H^\ell_{t+1},
    \label{eq:fw:labour_lom}
\end{equation}
where $q^\ell_{t+1}$ denotes the exogenous
separation rate: the share of workers who leave
without the firm choosing it, through quits and
other separations such as retirements, but excluding layoffs.
The firm chooses its gross hires or layoffs $H^\ell_{t+1}$ after
these separations. It sets $0<H^\ell_{t+1}<q^\ell_{t+1}L^\ell_t$
to replace some of the workers who left,
$H^\ell_{t+1}>q^\ell_{t+1}L^\ell_t$ to expand its workforce,
and $H^\ell_{t+1}<0$ to lay off workers.
Hiring and layoffs are subject to
adjustment costs:
\begin{equation}
    C^{L,\ell}_{t+1}
    =
    \frac{\theta_{L,\ell}}{2}(h^\ell_{t+1})^2
    W^\ell_{t+1}L^\ell_t ,
    \label{eq:fw:CL}
\end{equation}
where $h^\ell_{t+1}=H^\ell_{t+1}/L^\ell_t$
denotes the gross hiring rate, which is negative
during layoff periods.
The parameter $\theta_{L,\ell}$ governs the cost of
hiring and laying off workers and may differ
across labour types. The cost is expressed in units
of the wage bill, and wages are after tax,
$W^\ell_t=(1-\tau_t)w^\ell_t$, where $w^\ell_t$
is the pre-tax wage and $\tau_t$ the corporate
tax rate.

\paragraph{Data production and accumulation.}

Following \citet{abisveldkamp2024}, we model data
production as a function of the labour devoted
to this activity. The quantity of new data produced
during period $t+1$ is given by
\begin{equation}
    N_{t+1}=(L^{dw}_t)^{1-\phi},
    \qquad 0<\phi<1,
    \label{eq:bridge_technology}
\end{equation}
where $\phi$ governs the degree of decreasing
returns to labour in data production. This assumption concerns the production of data
rather than the returns to using data.
When $\phi=0$, data production is proportional
to the labour input. For $\phi>0$, increasing the labour input yields
a less than proportional increase in data output.

New data adds to the existing stock according to
\begin{equation}
    K^d_{t+1}=(1-\delta^d)K^d_t+N_{t+1},
    \label{eq:bridge_accumulation}
\end{equation}
where $\delta^d$ denotes the depreciation rate
of data capital, capturing the loss of economic
usefulness of existing data. Integrating new data into existing information
systems entails additional costs. Similarly to the adjustment cost functions above, we assume that these
are quadratic,
\begin{equation}
    C^d_{t+1}=\frac{\theta_d}{2}W^{dw}_{t+1}
    i_{t+1}^2K^d_t,
    \qquad i_{t+1}=\frac{N_{t+1}}{K^d_t},
    \label{eq:fw:Cd}
\end{equation}
where $i_{t+1}$ is the data investment rate and
$\theta_d$ governs the magnitude of integration
costs. Note that we measure data adjustment costs in units of the data worker wage rate.

\subsection{The firm's problem}
\label{sec:fw:problem}

The firm chooses investment, gross hires and
net debt to maximise its value to shareholders.
Following \citet{belo2022}, wages, adjustment costs
and intangible investment are immediately deductible
for tax purposes, whereas physical investment is
capitalised and depreciated over time.

The payout to shareholders in period $t+1$ is
\begin{equation}
\begin{aligned}
    D_{t+1}={}&(1-\tau_{t+1})(\Pi_{t+1}-C^p_{t+1})
    -\sum_\ell(W^\ell_{t+1}L^\ell_t+C^{L,\ell}_{t+1})\\
    &-C^d_{t+1}-I^p_{t+1}
    +\tau_{t+1}\delta^pK^p_t\\
    &-(1-\tau_{t+1})
    \sum_{j\in\{rd,org\}}(I^j_{t+1}+C^j_{t+1})
    +B_{t+1}-r^{Ba}_{t+1}B_t,
\end{aligned}
\label{eq:fw:payout}
\end{equation}
where $B_t$ denotes net debt,
$\tau_{t+1}\delta^pK^p_t$ the tax saving
associated with physical capital depreciation and
$r^B_{t+1}$ the gross interest factor
on debt. Its after-tax counterpart is
\begin{equation}
    r^{Ba}_{t+1}
    =r^B_{t+1}-\tau_{t+1}(r^B_{t+1}-1).
\end{equation}
The firm maximises the sum of its current payout
and the expected discounted value of future
payouts:
\begin{equation}
    \max_{\{I^p_s,\,H^\ell_s,\, I^j_s,\, B_s,\, K^p_{s+1},\, L^\ell_{s+1},\, S^j_{s+1},\, K^d_{s+2}\}_{s\geq t}}
    \left\{
        D_t+\mathbb{E}_t
        \sum_{s\geq1}M_{t,t+s}D_{t+s}
    \right\},
    \label{eq:fw:problem}
\end{equation}
subject to the laws of motion for capital and
labour.
Here, $\mathbb{E}_t$ denotes expectations
conditional on information available at date $t$,
and $M_{t,t+s}$ is the discount factor between
periods $t$ and $t+s$.
In our empirical implementation, we assume a
constant discount rate $r$, such that
$M_{t,t+s}=(1+r)^{-s}$. We constrain the optimisation
problem in \cref{eq:fw:problem} by associating a Lagrange multiplier $\lambda^a_t$
with the law of motion of each stock $Z^a_t$ in every period $t$, where
\[
    Z^a_t\in
    \{K^p_t,L^{dw}_t,L^O_t,K^d_t,S^{rd}_t,S^{org}_t\}.
\]
The multiplier $\lambda^a_t$ is the shadow price of $Z^a_t$ and
it measures the marginal value to the firm of
an additional unit of the corresponding stock.

\subsection{The valuation of productive inputs}
\label{sec:fw:valuation}

\paragraph{Physical capital, labour and other intangibles.}

The firm's optimal investment and employment decisions
determine the shadow prices of its productive inputs.
We show in \cref{app:framework}
that for physical capital, R\&D capital and organisation
capital, the marginal value of an additional unit of
capital equals its acquisition cost plus the marginal
adjustment cost.
For labour, the shadow price is determined by the
marginal cost of hiring or laying off workers:
\begin{equation}
\begin{gathered}
    \lambda^p_t=1+(1-\tau_t)\theta_p
    \frac{I^p_t}{K^p_{t-1}},
    \qquad
    \lambda^j_t=(1-\tau_t)(1+\theta_j i^j_t),
    \quad j\in\{rd,org\},\\
    \lambda^\ell_t=\theta_{L,\ell} W^\ell_t h^\ell_t,
    \quad \ell\in\{dw,O\},
\end{gathered}
\label{eq:fw:lambda_flow}
\end{equation}
where $i^j_t=I^j_t/S^j_{t-1}$ denotes the
investment rate of intangible capital $j$.
Because the gross hiring rate $h^\ell_t$ is negative
when the firm lays off workers, the same expression
holds in years of layoffs, and the shadow price of
labour is then negative.

\paragraph{The shadow price of data capital.}

Unlike physical capital, data capital is accumulated
by employing labour, which means that there is no flow condition from which to derive the data shadow price directly.
Instead, we derive its shadow price from the firm's
optimal employment of data-producing labour. Let
\begin{equation}
    \mu_t=\lambda^d_t-\theta_d W^{dw}_t i_t
    \label{eq:bridge_mu}
\end{equation}
denote the marginal value of newly produced data,
net of integration costs.
The optimality condition for data-producing labour is
\begin{equation}
\begin{aligned}
    &\lambda^{dw}_t+
    \mathbb{E}_t\left[M_{t,t+1}
    \left(W^{dw}_{t+1}
    +\frac{\partial C^{L,dw}_{t+1}}{\partial L^{dw}_t}
    -(1-q^{dw}_{t+1})\lambda^{dw}_{t+1}\right)\right]\\
    &\qquad=(1-\phi)(L^{dw}_t)^{-\phi}
    \mathbb{E}_t\left[M_{t,t+1}\mu_{t+1}\right].
\end{aligned}
\label{eq:fw:euler_dm}
\end{equation}
At the optimum, the marginal cost of employing
additional labour in data production equals the
expected marginal net value of the data it produces.
The left-hand side accounts for workforce adjustment
costs, wages and the value of workers retained in
the following period. The right-hand side values the marginal output of
data-producing labour net of integration costs. Evaluating \cref{eq:fw:euler_dm} at $t \to t-1$ and
replacing expectations with realised values gives,
under a constant discount rate $r$,
\begin{align}
    \lambda^d_t\approx{}&
    \theta_d W^{dw}_t i_t\\
    &+\frac{(L^{dw}_{t-1})^\phi}{1-\phi}
    \left[
    W^{dw}_t+(1+r)\lambda^{dw}_{t-1}
    -(1-q^{dw}_t)\lambda^{dw}_t
    +\frac{\partial C^{L,dw}_t}{\partial L^{dw}_{t-1}}
    \right]
    \ .
    \label{eq:bridge_L1}
\end{align}

The resulting forecast error enters the estimation
error (\cref{eq:app:L1,eq:est:value}). The shadow price of data capital thus reflects
the marginal costs of producing and integrating
new data, including the costs of adjusting the
workforce. This allows us to value data without
directly observing the profits it generates.

\subsection{Decomposition of firm value}
\label{sec:fw:decomp}

Under the homogeneity assumptions on the operating profit $\Pi$ and the adjustment cost function $C$,
we show in \cref{app:framework} how firm value can be expressed
as the sum of its productive inputs valued
at their shadow prices.
This approach follows \citet{belo2022} closely. However, introducing decreasing returns in data production
requires an extension of this decomposition.

Using the firm's optimality conditions, including
the condition for debt,\footnote{We assume that
firms choose their debt,
so debt is valued at par and the interest tax shield is reflected in the after-tax cost of capital $r$ rather than as a separate component of firm value.}
$\mathbb{E}_t[M_{t,t+1}r^{Ba}_{t+1}]=1$,
and imposing transversality conditions on the stocks and their shadow prices,
we obtain
\begin{equation}
\begin{aligned}
    V_t=\lambda^p_tK^p_t
    +\sum_{\ell\in\{dw,O\}}\lambda^\ell_tL^\ell_t
    +\lambda^d_tK^d_t
    +\sum_{j\in\{rd,org\}}\lambda^j_tS^j_t
    +R^d_t,
\end{aligned}
\label{eq:fw:value}
\end{equation}
where
\begin{equation}
    R^d_t=\phi\,\mathbb{E}_t
    \sum_{s\geq1}M_{t,t+s}N_{t+s}\mu_{t+s} \ ,
    \label{eq:bridge_data_rent}
\end{equation}
and $V_t=P_t+B_t$ is the firm value with equity value $P_t$.

The additional term $R^d_t$ arises from decreasing
returns in data production.
Since the marginal product of data-producing
labour is below its average product, valuing
labour at its marginal contribution does not
account for the entire value of newly produced
data.
The difference gives rise to a surplus, which
we refer to as the data-production rent.
Its expected discounted value, $R^d_t$, enters
firm value but is not part of the value of
the existing data stock.
When data production is linear in labour
($\phi=0$), this term vanishes and we recover
the standard decomposition. Using the Euler equation for data-producing
labour (\cref{eq:fw:euler_dm}), we can express
the rent as
\begin{equation}
\begin{aligned}
    R^d_t=\frac{\phi}{1-\phi}\Bigg[
    \lambda^{dw}_tL^{dw}_t
    +\mathbb{E}_t\sum_{s\geq1}M_{t,t+s}
    (W^{dw}_{t+s}L^{dw}_{t+s-1}+C^{L,dw}_{t+s})
    \Bigg]\ .
\end{aligned}
\label{eq:fw:rent_exact}
\end{equation}
The rent therefore depends on the value of the
existing data-producing workforce and the
expected costs of employing and adjusting
this workforce in the future. For estimation, we approximate future labour
expenditure and workforce adjustment costs
by a constant flow:
\begin{equation}
    R^d_t\approx\frac{\phi}{1-\phi}
    \left[
    \lambda^{dw}_tL^{dw}_t+
    \frac{\widehat W^{dw}_{t+1}L^{dw}_t
    +\widehat C^{L,dw}_{t+1}}{r}\right],
    \label{eq:fw:rent}
\end{equation}
where expected wages and adjustment costs are
constructed using information available in
period $t$.\footnote{$r$ is a real after-tax cost of capital.
The perpetuity assumes no growth in the data-worker wage bill.
Preliminary estimates over a grid of $r$, which also covers growth in the closure, are summarised in \cref{fig:rob:overview}; the full grid will be added in a later version of the paper.}
The derivation and the assumptions underlying
this approximation are detailed in
\cref{app:framework}. Our decomposition thus distinguishes two
components of data-related firm value:
the value of existing data capital,
$\lambda^d_tK^d_t$, and the rent associated
with future data production, $R^d_t$.
We define their sum as total data-related
firm value:
\begin{equation} \label{eq:fw:tdrfv}
    V^d_t=\lambda^d_tK^d_t+R^d_t.
\end{equation}
This distinction is important for economic
measurement: only $\lambda^d_t K^d_t$ values the data
assets already held by the firm.
Decreasing returns in data production imply a
factor that is fixed in the short run and lies
outside the model, such as management capacity,
infrastructure or know-how; the rent is its return.
Because this factor earns a return only through
data production, we attribute the rent to data.
The distinction relates our framework to
\citet{crouzeteberly2023}, who separate the value of
installed intangible capital from economic rents.
In our model, these rents arise from decreasing returns in data production.

The following subsection compares the value of installed data capital with
the production cost at which the national accounts value data.

\subsection{Economic valuation and production cost}
\label{sec:data_valuation_measurement}

In the absence of market prices, the national accounts
value internally produced data at its production
cost \citep{sna2025,handbook2025}.
Our model instead values data capital at the marginal
cost of accumulating it, as implied by the firm's
optimality conditions.
This subsection shows when the two valuations differ.

The average labour cost per unit of newly produced
data is given by
\begin{equation}
    AC^d_t=\frac{W^{dw}_tL^{dw}_{t-1}}{N_t}
    =W^{dw}_t(L^{dw}_{t-1})^\phi.
    \label{eq:bridge_ac}
\end{equation}
Holding wages constant, the marginal labour cost
of producing an additional unit of data is
\begin{equation}
    MC^d_t=\frac{AC^d_t}{1-\phi}.
    \label{eq:bridge_mc}
\end{equation}
Under decreasing returns in data production,
marginal labour cost exceeds average labour cost.

The economic value of data capital also reflects
the costs of adjusting the workforce and integrating
new data.
To illustrate their contribution, consider a
deterministic steady state in which firms hire
only to replace departing workers and produce
data only to replace depreciated data
($h=q$, $i=\delta^d$).
From \cref{eq:bridge_L1}, we obtain
\begin{equation}
    \frac{\lambda^d}{AC^d}
    =1
    +\frac{\phi}{1-\phi}
    +\frac{\Omega}{1-\phi}
    +\frac{\theta_d\delta^d}{(L^{dw})^\phi},
    \label{eq:bridge_wedges}
\end{equation}
where
\begin{equation}
    \Omega=\theta_{L,dw} q\left(r+\frac{q}{2}\right),
    \label{eq:bridge_omega}
\end{equation}
and the labour parameters refer to data-producing
labour.
The shadow price exceeds average labour cost by
three wedges. The first, $\phi/(1-\phi)$, comes from
decreasing returns in data production; the second,
$\Omega/(1-\phi)$, from the cost of adjusting the
workforce; and the third from the cost of
integrating new data. When data production has constant returns and the firm bears no costs of adjusting its workforce or integrating new data ($\phi=\theta_{L,dw}=\theta_d=0$),
the shadow price equals average labour cost, which is how a sum of costs
values data when labour is the only input.

Labour expenditure, however, is only part of the
production cost that the national accounts measure.
Following \citet{santiagocalderon2026}, we approximate
the full production cost by scaling average labour
cost by a factor $g^{\mathrm{BEA}}_t$:
\begin{equation}
    p^{\mathrm{SoC}}_t
    =g^{\mathrm{BEA}}_t AC^d_t.
    \label{eq:bridge_soc_price}
\end{equation}
This factor accounts for capital and intermediate
inputs using the cost structure of industries
specialising in data processing and computer
programming. It is the ratio of gross output to
labour compensation in NAICS industries 518--519
and 5415, varies by year only, and includes
the industries' operating surplus as well as their
costs.

Both valuations are expressed after tax.
The shadow price is after tax because wages enter
it at $W^{dw}_t=(1-\tau_t)w^{dw}_t$.
$AC^d_t$ is built from the same after-tax wage,
and $g^{\mathrm{BEA}}_t$ is a ratio of two pre-tax
magnitudes, so $p^{\mathrm{SoC}}_t$ is after tax too.
This assumes that the non-labour costs and the
surplus in $g^{\mathrm{BEA}}_t$ are deductible at
the same rate as wages. When we compare our
measures with BEA's pre-tax estimates, we divide
both by $(1-\tau_t)$.
Combining \cref{eq:bridge_wedges,eq:bridge_soc_price}
gives the ratio of the shadow price
of data capital to its imputed full production
cost in steady state:
\begin{equation}
    \frac{\lambda^d}{p^{\mathrm{SoC}}}
    =
    \frac{1}{g^{\mathrm{BEA}}}
    \left[
        \frac{1+\Omega}{1-\phi}
        +
        \frac{\theta_d\delta^d}{(L^{dw})^\phi}
    \right].
    \label{eq:bridge_soc_ratio}
\end{equation}

In our empirical analysis, we distinguish between
the effects of alternative valuation methods and
those of the underlying model assumptions.
For a given specification, we compare the labour-cost,
full-cost and shadow valuations of the same data
capital stock.
We then examine how these valuation differences
vary with the assumed data-production technology
and adjustment costs.

\Cref{tab:fw:terms} summarises the valuation
concepts used throughout the empirical analysis.

\begin{table}[htbp]
    \centering
    \caption{Valuation concepts}
    \label{tab:fw:terms}
    \begin{tabular}{ll}
    \toprule
    Valuation object & Definition\\
    \midrule
    Labour-cost valuation & $AC^d_tK^d_t$\\
    Imputed full-cost valuation & $p^{\mathrm{SoC}}_tK^d_t$\\
    Shadow value of installed data capital & $\lambda^d_tK^d_t$\\
    Data-production rent & $R^d_t$\\
    Total data-related firm value & $\lambda^d_tK^d_t+R^d_t$\\
    \bottomrule
    \end{tabular}
\end{table}

For comparison with national-accounts measures
of data assets, the relevant object is the
shadow value of installed data capital,
$\lambda^d_tK^d_t$, rather than total data-related
firm value in \cref{eq:fw:tdrfv}, as the rent term is not associated with any currently productive assets.

\section{Data}\label{sec:data}

We combine firm-level accounting and financial data
from Worldscope, supplied by LSEG (formerly Refinitiv), with
national statistics on employment, occupations and
labour compensation.
The firm-level data provides information on enterprise
value, employment, capital stocks and investment.
We use occupational and industry-level information
to estimate the labour devoted to data production
within each firm.
Where possible, we follow the data construction
and sample selection of \citet{belo2022} to maintain
comparability with their estimates.

\subsection{Firm-level data}
\label{sec:data:firms}

Our initial sample covers firms with ordinary shares
listed on a US stock exchange at any point between
\yearMinPanel\ and \yearMaxPanel, including firms
that are no longer listed.
We obtain accounting and financial information
from Worldscope and Datastream.

Following \citet{belo2022}, we exclude utilities,
financial firms and real estate firms from the
estimation sample, given their distinct balance
sheet structures and regulatory environments.
We also restrict the estimation sample to firms
that report positive R\&D expenditure in at least
one year.
This restriction addresses the difficulty of
distinguishing firms that undertake no R\&D from
those that do not report their R\&D expenditures.

We measure enterprise value as the market value of
equity at the end of the fiscal year plus net debt.
The other firm-level variables include employment,
net property, plant and equipment (PPE),
depreciation, sales, R\&D expenditure and selling,
general and administrative (SG\&A) expenses. We use the North American Industry Classification
System (NAICS) to match firms to national statistics
on employment and wages.
For the sectoral analysis, we group firms according
to the Refinitiv Business Classification (TRBC). All monetary variables are expressed in constant
\baseYear\ US dollars using the GDP deflator.
Physical and R\&D capital stocks are additionally
valued at current replacement cost using
asset-specific price indices.

The detailed construction of the firm population,
industry classifications and data cleaning
procedures is documented in \cref{app:data}.

\subsection{Measuring data-producing labour}
\label{sec:data:national}
\label{sec:data:staffing}

Our model distinguishes between labour devoted
to producing data and other labour.
Since firms do not generally report the time
their employees devote to data production, we
estimate this input by combining occupational
information with firm-level employment and
accounting data.

\paragraph{Data production across occupations
and industries.}

We draw on the occupational estimates of
\citet{santiagocalderon2026}, which assign to each
occupation a share of working time devoted to
data production.
These estimates form the basis of BEA's
experimental measures of own-account data
investment. We combine these time shares with industry-level
occupational employment from the Occupational
Employment and Wage Statistics (OEWS) of the
US Bureau of Labor Statistics (BLS).

Let $\omega_o$ denote the share of working time
devoted to data production in occupation $o$,
and $E_{ost}$ employment in occupation $o$,
industry $s$ and year $t$.
The share of labour devoted to data production
in industry $s$ is given by

\begin{equation}
    \alpha^d_{st}
    =
    \frac{\sum_o \omega_o E_{ost}}
         {\sum_o E_{ost}}.
    \label{eq:data:industryshare}
\end{equation}
Industries differ in their data-producing labour
shares according to their occupational composition.
By drawing on the same occupational time shares
as BEA, we establish a common starting point for
our measurement of data capital and existing
statistical estimates.

\paragraph{Allocation across firms.}

We first estimate the labour devoted to data
production in each firm by applying its industry's
data-producing labour share to its total employment:

\begin{equation}
    \widetilde L^{dw}_{it}
    =
    \alpha^d_{s(i)t}L_{it},
    \label{eq:data:initialstaffing}
\end{equation}

where $s(i)$ denotes the industry of firm $i$ and
$L_{it}$ its total employment.

This initial allocation does not capture differences
in data-producing labour intensity between firms
within the same industry.
To introduce such differences, we use each firm's
overhead expenditure relative to sales as a proxy
for its data-producing activities.
Specifically, we measure overhead intensity as
SG\&A expenditure net of R\&D, divided by sales.

Within each sector and year, we reallocate
data-producing labour across firms according
to their relative overhead intensity, preserving
the sector total before applying an upper bound
to individual firms' data-producing labour shares.
The weights are constructed from each firm's
median relative overhead intensity over time
and bounded between \dmWeightClipLow\ and
\dmWeightClipHigh.
The share of labour devoted to data production
is subsequently capped at \dmShareCap\ per cent
of firm employment.\footnote{Given that these are only estimates for each firm's data-producing labour figures, we will include a more detailed assessment of the role of these assumptions in a later version of this paper.}

The resulting measure, $L^{dw}_{it}$, represents
the time devoted to data production, expressed
in units of labour, rather than the number of
employees in a particular occupation.
Other labour is given by

\begin{equation}
    L^O_{it}=L_{it}-L^{dw}_{it}.
    \label{eq:data:otherlabour}
\end{equation}

\paragraph{Labour compensation.}

Since firm-level wage information is unavailable,
we estimate labour compensation using industry-level
wage and employment statistics.

OEWS provides detailed information on wages across
occupations and industries, but excludes non-wage
compensation such as employer contributions and
benefits. BEA provides broader measures of employee
compensation that include these components.
We therefore combine the relative wages across
industries from OEWS with the level of compensation
per employee from BEA's National Income and
Product Accounts (NIPA).\footnote{
Compensation per worker in a NAICS industry is the industry's OEWS mean wage relative to the private-sector mean, multiplied by NIPA private-sector compensation per employee. For data-producing labour, we scale this by the ratio of the mean data-worker wage in the industry to its mean wage across all workers. The data-worker wage is the average OEWS occupational wage, weighting each occupation by its employment and by the share of its working time spent on data production (from BEA). This assumes benefits are the same proportion of pay for data workers as for other workers.
}
The earliest OEWS observations used in our analysis
are from 2003.
For earlier years, we hold industry-level
data-producing labour shares and relative
wages constant at their 2003 values, while
allowing compensation levels to evolve according
to national statistics. This implies that changes in estimated
data-producing labour before 2003 do not capture
changes in the occupational composition of
individual industries.

\subsection{Construction of capital stocks}
\label{sec:data:capital}

\paragraph{Physical capital.}

Following \citet{belo2022}, we construct physical
capital using the perpetual inventory method. Investment is recovered from changes in net PPE
and reported depreciation:

\begin{equation}
    I^p_{it}
    =
    \text{PPE}_{it}
    -\text{PPE}_{i,t-1}
    +\text{DEP}_{it}.
    \label{eq:data:investment}
\end{equation}
Unlike reported capital expenditures, this measure
also captures additions to physical capital
through acquisitions. The depreciation rate is obtained from reported
depreciation relative to the previous year's
physical capital stock and is bounded between
zero and one.
The stock accumulates according to

\begin{equation}
    K^p_{it}
    =
    (1-\delta^p_{it})K^p_{i,t-1}
    \frac{p_t}{p_{t-1}}
    +I^p_{it},
    \label{eq:data:kp}
\end{equation}
where $p_t$ denotes the price index for investment
in structures and equipment relative to the
GDP deflator.

\paragraph{R\&D and organisation capital.}
\label{sec:data:intangibles}

We construct R\&D and organisation capital using
the perpetual inventory method.
R\&D investment is measured by reported R\&D
expenditure, using the industry-specific
depreciation rates of \citet{li2012} and BEA's
R\&D price index. We construct organisation capital from a fixed
fraction, \orgShareOfSga, of SG\&A expenditure,
net of R\&D expenditure and the wage bill
associated with data-producing labour.
Subtracting these expenditures reduces the
overlap between the different intangible
assets in our model.

The fraction of net SG\&A capitalised as
organisation capital is calibrated so that
the median stock relative to sales corresponds
to that of brand capital in \citet{belo2022}.
Organisation capital depreciates at an annual
rate of \orgDepreciation. As discussed in \cref{sec:framework}, we include
organisation capital to account for other
intangible assets that might otherwise be
attributed to data capital or labour.
Organisation capital is valued at cost.

\paragraph{Data capital.}

Unlike physical and R\&D investment, investment
in data capital is not directly observed in
firms' accounts.
We therefore construct the data stock using
our estimates of data-producing labour and
the production and accumulation technology
introduced in \cref{eq:bridge_technology,eq:bridge_accumulation}:
\begin{equation}
    K^d_{it}
    =
    (1-\delta^d)K^d_{i,t-1}
    +(L^{dw}_{i,t-1})^{1-\phi}.
    \label{eq:data:datastock}
\end{equation}
The resulting stock depends on the estimated
labour devoted to data production, the elasticity
of data production with respect to labour,
$1-\phi$, and the depreciation rate $\delta^d$.
The calibration of these parameters and the
initialisation of the stock are discussed in
\cref{sec:est:inputs}.

\subsection{Additional model inputs}

\paragraph{Labour separations and employment adjustment.}
\label{sec:data:labour}

We obtain industry-level labour separation rates
from the BLS Job Openings and Labor Turnover
Survey (JOLTS).
We measure exogenous separations as total
separations net of layoffs and discharges.
The measure therefore primarily captures
voluntary departures, but also includes other
separations such as retirements. We assume that data-producing and other labour
face the same industry-level separation rate.
For each labour type $\ell\in\{dw,O\}$, we infer
the firm's employment adjustment from

\begin{equation}
   H^\ell_{it} = L^\ell_{it}
    -
    (1-q_{s(i)t})L^\ell_{i,t-1}.
    \label{eq:data:employmentadjustment}
\end{equation}
Positive values correspond to implied hiring,
while negative values correspond to layoffs
beyond exogenous separations.
These estimates enter the labour adjustment
costs in \cref{eq:fw:CL}. For years preceding the availability of JOLTS,
we estimate industry-level separation rates
using their relationship with the national
unemployment rate.

\paragraph{Taxes and prices.}

We use the top statutory corporate income tax
rate to account for the taxation of operating
profits and the deductibility of expenditures
in the firm's optimisation problem. Industry wages, separation rates, tax rates
and price indices are measured annually.
We match each firm's fiscal year to the
calendar year in which it ends.

\subsection{Estimation sample}
\label{sec:data:sample}

After applying the sample restrictions and
cleaning procedures described above, our panel
contains \nFirmYearsPanel\ firm-year observations
for \nFirmsPanel\ firms. The estimation requires consecutive observations
on employment, investment and firm value.
We therefore divide each firm's time series
into blocks of consecutive observations and
exclude blocks shorter than \minFragmentYears\
years.
The first two years of each block provide the
lagged variables required by the value equation \cref{eq:fw:value}. We further exclude observations with missing
model inputs, implausibly large changes in
employment or physical capital, and firms
without estimated data-producing labour.
The detailed sample selection and the number
of observations excluded at each stage are
reported in \cref{tab:attrition}.

The final estimation sample consists of
\nFirmYearsFit\ firm-year observations for
\nFirmsFit\ firms over
\yearMinFit--\yearMaxFit.
To reduce the influence of extreme observations,
we winsorise the firm-level ratios entering
the estimation and portfolio construction
at the \winsorPct\ per cent tails.

\begin{table}[htbp]
    \centering
    \caption{Descriptive statistics}
    \label{tab:descriptives}
    \begin{adjustbox}{max width=\linewidth}
        \begin{tabular}{llrrrrrr}
\toprule
Variable & Unit & N & Mean & 25th pct. & Median & 75th pct. & SD \\
\midrule
Enterprise value, V & \$m & 41760 & 9,693.0 & 110.3 & 585.9 & 3,136.0 & 61,410.9 \\
Physical capital, K & \$m & 41760 & 1,294.9 & 8.1 & 52.1 & 351.2 & 8,423.0 \\
R\&D capital at cost, after tax & \$m & 41760 & 573.4 & 12.0 & 53.9 & 201.0 & 3,771.6 \\
Organisation capital at cost, after tax & \$m & 41760 & 107.0 & 3.3 & 11.9 & 51.5 & 454.1 \\
Capital sum, A = K + R\&D + organisation & \$m & 41760 & 2,459.3 & 55.2 & 213.9 & 906.6 & 13,066.9 \\
Employees & persons & 41760 & 9,273.6 & 242.0 & 1,130.5 & 5,600.0 & 33,940.5 \\
Data workers (data-time weighted) & persons & 41760 & 163.9 & 6.6 & 22.3 & 89.5 & 851.6 \\
Wage rate & \$ & 41760 & 86,141.0 & 66,109.2 & 82,511.9 & 101,931.4 & 27,524.2 \\
Data-worker wage rate & \$ & 41760 & 93,832.6 & 79,012.4 & 91,928.8 & 104,801.9 & 23,249.2 \\
\bottomrule
\end{tabular}
    \end{adjustbox}
    \floatnote{\emph{Notes:} Estimation sample.
    Monetary values are expressed in millions of
    constant \baseYear\ US dollars, except wages,
    which are expressed in dollars per worker.
    R\&D and organisation capital are valued at
    after-tax cost.}
\end{table}

\Cref{tab:descriptives} reports the descriptive
statistics for the estimation sample.
The distribution of firm size is highly skewed,
with mean enterprise value and capital stocks
substantially exceeding their medians.
There is also considerable variation in the
estimated labour devoted to data production. \Cref{tab:sample_sector} reports the distribution
of firms and firm-year observations across sectors.

\begin{table}[H]
    \centering
    \caption{Estimation sample by sector}
    \label{tab:sample_sector}
    \begin{adjustbox}{max width=\linewidth}
        \begin{tabular}{lrr}
\toprule
Sector & Firms & Firm-years \\
\midrule
Basic Materials & 210 & 3066 \\
Consumer Cyclicals & 340 & 4600 \\
Consumer Non-Cyclicals & 149 & 2161 \\
Energy & 85 & 1220 \\
Healthcare & 970 & 10047 \\
Industrials & 561 & 7487 \\
Technology & 1213 & 13023 \\
Total & 3541 & 41760 \\
\bottomrule
\end{tabular}
    \end{adjustbox}
    \floatnote{\emph{Notes:} Estimation sample.
    Sectors follow the Refinitiv Business
    Classification (TRBC).}
\end{table}
\section{Estimation}\label{sec:estimation}

This section turns the value identity of \cref{sec:framework} into an equation we can estimate,
describes how its coefficients are fitted, and sets out how we judge the fit.
Like \citet{belo2022}, we fit the adjustment-cost coefficients on portfolio means rather than on single firms,
and normalise the objective function by dividing every term by the firm's installed capital.

\subsection{The estimable value equation}\label{sec:est:equation}

Let $V_t$ be enterprise value (equity plus net debt) at the end of year $t$.
Writing out the shadow prices of \cref{eq:fw:value} with observed flows, and including organisation capital at cost only, gives
\begin{equation}
\begin{aligned}
  V_t - K^p_t - (1-\tau_t) S^{org}_t - (1-\tau_t) S^{rd}_t - \frac{\phi}{(1-\phi)r} W^{dw}_t L^{dw}_t - \frac{\left(L^{dw}_{t-1} \right)^\phi}{1-\phi}W^{dw}_t K^d_t \\
  = \theta_p X^p_t
   + \theta_d X^d_t
   + \theta_{L,dw} X^{L,dw}_t
   + \theta_{L,O} X^{L,O}_t
   + \theta_{rd}\,(1-\tau_t)\,i^{rd}_t S^{rd}_t
   + \varepsilon_t .
\end{aligned}
\label{eq:est:value}
\end{equation}
The left-hand side collects every term whose coefficient is fixed at one.
The right-hand side collects terms by coefficient: $X^a_t$ contains all terms of \cref{eq:fw:value} that are multiplied by $\theta_a$. Block by block:
\begin{itemize}
  \item \emph{Physical capital} enters at cost, $K^p_t$ on the left in \cref{eq:est:value},
    plus its after-tax adjustment term $X^p_t = (1-\tau_t)(I^p_t/K^p_{t-1})K^p_t$,
    with $K^p$ and $I^p$ built as in \cref{sec:data:capital}.
  \item \emph{Labour} has two stocks, data workers ($dw$) and other workers ($O$). $\theta_O$ only enters the corresponding labour shadow price, hence $X_t^O = W^O_t h^O_t L^O_t$.
  $X^{L,dw}_t$ collects every term that is multiplied by $\theta_{L,dw}$:
    the shadow value of data workers themselves,
    their contribution $\mu_t$ to the data shadow price $\lambda^d_t$ in \cref{eq:bridge_L1},
    and their part of the data-production rent $R^d_t$ in \cref{eq:bridge_data_rent}. Writing out these terms gives
    \begin{align}
        X^{L,dw}_t &= \frac{\left( L^{dw}_{t-1} \right)^\phi K^d_{t}}{1-\phi} \left[ (1+r)W^{dw}_{t-1}h^{dw}_{t-1} - (1-q_t)W^{dw}_th^{dw}_t - W^{dw}_{t}(h^{dw}_t)^2/2 \right] \\ \nonumber
        & + \frac{W^{dw}_t h^{dw}_t L^{dw}_t}{(1-\phi)} + \frac{\phi}{2(1-\phi)r}W^{dw}_t (h^{dw}_t)^2 L^{dw}_t\ .
    \end{align}
    The final summand comes from the data-production rent, from the term involving $\widehat{C}^{L,dw}_{t+1}$, which we estimate using the corresponding period-$t$ figures.
  \item \emph{Installed data capital.} $X^d_t = W^{dw}_t i_t K^d_t$ carries the integration cost of new data.
  The part $\frac{\left(L^{dw}_{t-1} \right)^\phi}{1-\phi}W^{dw}_t K^d_t$ of $\lambda^d_t$ has no free coefficient, and therefore sits on the left-hand side of \cref{eq:est:value}. It values $K^d$ at the marginal cost of data-producing labour, and is therefore analogous to the at-cost term of $\lambda^p K^p$.
  \item \emph{Data production rent.}
  The wage part $\frac{\phi}{(1-\phi)r}\widehat{W}^{dw}_{t+1}L^{dw}_t$ of the data-production rent has no free coefficient and sits on the left in \cref{eq:est:value}. For the purpose of estimation without look-ahead bias, we use the period-$t$ value for the data worker wage rate to estimate $W^{dw}_{t+1}$.
  \item \emph{Organisation capital.}
  The expenditure measure underlying organisation capital also contains labour-related expenses, as well as the data worker weights (\cref{sec:data:staffing}). Consequently, separately estimating adjustment-cost parameters for organisation capital, labour and data makes their respective contributions to firm value difficult to distinguish.
  We therefore add organisation capital in the decomposition but restrict its valuation to its after-tax replacement cost.
\end{itemize}
For the interpretation of these expressions, recall that the wage flows are taken after tax, $W_t = (1-\tau_t)w_t$, at the statutory top corporate rate. Wages and adjustment costs are expensed and physical investment is capitalised.

\subsection{Model inputs and calibration}\label{sec:est:inputs}

The variables of \cref{eq:est:value} are built as described in \cref{sec:data}:
physical capital in \cref{sec:data:capital},
R\&D and organisation capital in \cref{sec:data:intangibles},
data workers, wages, separations and gross hires in \cref{sec:data:labour}.
The data stock is a constructed rather than observed input, so we give a brief description of how it is built here.

\paragraph{The data stock.}
New data follows \cref{eq:bridge_technology} and accumulates by \cref{eq:bridge_accumulation} with $\delta^d = \deltaData$.
A firm's data stock starts at the steady state implied by its average data-worker employment
\begin{align}
    K^d_0 = \frac{ \langle {L^{dw}_0 \rangle}^{1-\phi}}{\delta^d}
\end{align}
where $\langle L^{dw}_0 \rangle$ is the average of the firm's data-worker employment over the first three years of its series.
Where a firm's series is split by missing data, the data stock is carried across the gap with depreciation and production, taking the last estimated figure for data worker headcount as a basis for the production term over the gap years.

\paragraph{Calibrated parameters.}
We fix three parameters as calibrated.
Firstly, we discount at an after-tax cost of capital of $r=\interestRate$.
As the firm chooses its debt, $r$ prices both equity and after-tax debt.
The depreciation rate of data is $\delta^d=\deltaData$.
The curvature of data production is fixed at $\phi=\phiHeadline$ in the headline estimates,
the value at which the objective is lowest,
and the estimates are repeated over a grid of $\phi$ from \phiGridMin\ to \phiGridMax\ as a sensitivity analysis.

\paragraph{Sample.}
The fit uses the \nFirmYearsFit\ firm-years of \nFirmsFit\ firms, \yearMinFit--\yearMaxFit,
that pass the sample rules of \cref{app:data:sample}.

\subsection{Estimator}\label{sec:est:estimator}

Given $\phi$, $r$ and $\delta^d$,
\cref{eq:est:value} is linear in $\theta=(\theta_p,\theta_{L,dw},\theta_{L,O},\theta_d,\theta_{rd})$.
We fit $\theta$ on portfolio moments, following \citet{belo2022}.
\begin{enumerate}
  \item \emph{Normalise.} Every term of \cref{eq:est:value} is divided by $A_t = K^p_t + S^{rd}_t + S^{org}_t$,
    the firm's installed capital.
  This turns the equation into one for valuation ratios $V/A$,
  and keeps the largest firms from dominating the fit.
  \item \emph{Sort.} Each year,
    firms are sorted into \nPortfolios\ portfolios on last year's value of each input block's characteristic:
    the block's columns in dollars over $A$.
  There is one set of portfolios for each block: physical capital, other labour, data, and R\&D.
  \item \emph{Average.} For each portfolio and year we take the equal-weighted mean of $V/A$ and of every column divided by $A$.
  \item \emph{Fit.} $\theta$ minimises the sum of squared errors across portfolio-years, subject to $\theta\geq 0$.
\end{enumerate}
Standard errors are Newey--West with \neweyWestLags\ lags on the yearly scores
\citep{neweywest1987}.
The fitted $\theta$s are then applied to every firm-year to give its predicted value and its decomposition.
To allow for omitted variables, we have run preliminary fits with firm effects in the portfolio fit, summarised in \cref{fig:rob:overview}; the full check will be added in a later version of the paper.

Because we use portfolio means, large errors on single firms have less influence, which means that the coefficients are those that fit the typical firm in each portfolio. They do not fit single firms well (\cref{sec:est:fit}).
For this reason we report the decomposition at portfolio and aggregate level only.

\paragraph{Decomposition and shares.}
At the fitted $\theta$,
each firm-year's predicted value splits into the terms of \cref{eq:fw:value}, namely physical capital,
labour (for both labour stocks),
R\&D, organisation capital at cost,
and data ($\lambda^d_tK^d_t$ plus the data-production rent). The predicted firm value is the sum of these components (the left-hand side of \cref{eq:fw:value}).
A component's share is its value over predicted value.
We summarise these firm-level shares in \cref{sec:res:decomp}.

\subsection{Identification}\label{sec:est:identification}

The adjustment-cost coefficients, the $\theta$s, are identified by regressing portfolio valuation ratios on investment, hiring and data-production rates across portfolios. This procedure yields only weak information on the parameters $\phi$, $\theta_d$, $\delta^d$ and $r$ of the data value channel, which we discuss now.

The objective is lowest at $\phi=\phiHeadline$,
and at the top of the grid ($\phi = \phiGridMax$) it is \gridThreeZeroObjectiveOverBest\ times that value.
The difference is too small to estimate $\phi$,
so we fix it at the value with the lowest objective and report the grid as a sensitivity analysis. Note that at that value data production is close to linear in data-worker labour, which means that the data-production rent is small as well. When inspecting the grid, note that $\theta_d$ is measured per person raised to the power $\phi$, so
it is not comparable across the grid; however, the data shares are comparable.

$r$ and $\phi$ enter the data-production rent only through $\phi/((1-\phi)r)$, so the data cannot separate them.
Changing $\delta^d$ or $r$ moves the integration-cost coefficient $\theta_d$ and leaves the objective almost unchanged.
We therefore treat both as calibrations. Preliminary grids over each are summarised in \cref{fig:rob:overview}; the full grids will be added in a later version of the paper.

The integration-cost coefficient $\theta_d$ is also imprecisely estimated (\cref{tab:params}).
\Cref{sec:res:cost} reports the estimates with a fixed $\theta_d=0$.
\Cref{sec:res:params} compares the other coefficients with those of \citet{belo2022}.

\subsection{Parameter estimates}\label{sec:res:params}

\Cref{tab:params} reports the fitted coefficients with Newey--West standard errors. The physical-capital adjustment cost is $\theta_p=\thetaP$, with a standard error of \thetaSeP. The other-labour adjustment cost is $\theta_{L,O}=\thetaLo$, with a standard error of \thetaSeLo. The data-worker adjustment cost is at its bound, $\theta_{L,dw}=\thetaLdm$. The integration cost of data is $\theta_d=\thetaD$, with a standard error of \thetaSeD. The R\&D adjustment cost is $\theta_{rd}=\thetaRd$, with a standard error of \thetaSeRd.

\Cref{tab:params} sets these estimates beside those of the full model of \citet{belo2022} (their Tables 3 and 4, column 1). Their physical capital, labour and knowledge capital correspond to our physical capital, other labour and R\&D. A more detailed comparison between our sub-models and those in \citet{belo2022} will follow in a later version of this paper.

\begin{table}[H]
  \centering
  \caption{Parameters}
  \label{tab:params}
  \begin{tabular}{lrrrr}
    \toprule
     & \multicolumn{2}{c}{This paper} & \multicolumn{2}{c}{\citet{belo2022}} \\
    \cmidrule(lr){2-3}\cmidrule(lr){4-5}
     & Value & s.e. & $\theta$ & s.e. \\
    \midrule

    \multicolumn{5}{l}{\emph{Estimated}} \\

    Physical capital, $\theta_p$ & \thetaP & \thetaSeP & \beloPublishedThetaP & \beloPublishedThetaSeP \\
    Other labour, $\theta_{L,O}$ & \thetaLo & \thetaSeLo & \beloPublishedThetaL & \beloPublishedThetaSeL \\
    Data workers, $\theta_{L,dw}$ & \thetaLdm & -- & & \\
    Data integration, $\theta_d$ & \thetaD & \thetaSeD & & \\
    R\&D, $\theta_{rd}$ & \thetaRd & \thetaSeRd & \beloPublishedThetaK & \beloPublishedThetaSeK \\

    \midrule
    \multicolumn{5}{l}{\emph{Calibrated}} \\
    Discount rate, $r$ & \interestRate & -- & & \\
    Data depreciation, $\delta^d$ & \deltaData & -- & & \\
    Curvature of data production, $\phi$ & \phiHeadline & -- & & \\

    \bottomrule
  \end{tabular}
  \floatnote{\emph{Notes:} $\phi=\phiHeadline$. Newey--West standard errors on the yearly scores (\cref{sec:est:estimator}); none for a coefficient at its bound. \citet{belo2022}: full model, Tables 3 and 4, column 1; their single labour class is set against our other labour, and their knowledge capital against our R\&D.}
\end{table}

\subsection{Fit and validation}\label{sec:est:fit}

We judge the fit on portfolio $V/A$ with three measures:
the cross-sectional $R^2$ (the squared correlation of actual and predicted time-averaged portfolio means),
the time-series $R^2$ (the squared correlation of actual and predicted $V/A$, pooled over all portfolio-years),
and the mean absolute error relative to the mean valuation ratio.
In sample, the cross-sectional $R^2$ is \fitXsRsq, the time-series $R^2$ is \fitTsRsq,
and the mean absolute error is \fitMaeOverVr\ of the mean valuation ratio.

Out of sample, we compute the same two portfolio $R^2$s under two cross-validation schemes of \nCvFolds\ folds each:
one fits on earlier years and scores later ones, the other holds out whole firms.
In both, portfolios are formed from the scored rows and sorted as in the fit.
The out-of-sample cross-sectional $R^2$ is \cvTimeTestPortfolioRsqCrossSection\ on held-out years
and \cvFirmTestPortfolioRsqCrossSection\ on held-out firms;
the time-series $R^2$ is \cvTimeTestPortfolioRsqTimeSeries\ and \cvFirmTestPortfolioRsqTimeSeries\ (\cref{tab:est:cv}).

\begin{table}[H]
  \centering
  \caption{Cross-validation}
  \label{tab:est:cv}
  \begin{tabular}{lrr}
    \toprule
     & \multicolumn{2}{c}{Portfolio $R^2$} \\
    \cmidrule(l){2-3}
     & Cross-section & Time series \\
    \midrule
    Training rows & \cvTrainPortfolioRsqCrossSection & \cvTrainPortfolioRsqTimeSeries \\
    Held-out years & \cvTimeTestPortfolioRsqCrossSection & \cvTimeTestPortfolioRsqTimeSeries \\
    Held-out firms & \cvFirmTestPortfolioRsqCrossSection & \cvFirmTestPortfolioRsqTimeSeries \\
    \bottomrule
  \end{tabular}
  \floatnote{\emph{Notes:} Means over \nCvFolds\ folds per scheme, $\phi=\phiHeadline$. $R^2$ on portfolio $V/A$, squared correlations as defined in \cref{sec:est:fit}.}
\end{table}
\section{Results}\label{sec:results}

We first examine the contribution of data to firm
value, its variation across industries and firms,
and its evolution over time.
We then compare the economic value of existing data
assets with their production cost and examine the
role of integration costs and the data-production
technology in determining their valuation.
Finally, we compare our estimates with existing
national-accounts measures.
Unless otherwise stated, we report results for the
baseline calibration of $\phi=\phiHeadline$.

\subsection{The contribution of data to firm value}
\label{sec:res:decomp}

Following \citet{belo2022}, we measure the
contribution of each productive input to the
combined predicted value of firms in our sample.
We calculate these shares annually and average
them over the sample period.
Let $v^j_{it}$ denote the contribution of input $j$
to predicted firm value for firm $i$ in year $t$.
The aggregate share of firm value attributable
to input $j$ is given by

\begin{equation}
 s^{\mathrm{agg}}_j
 =
 \frac{1}{T}\sum_{t=1}^{T}
 \frac{\sum_i v^j_{it}}{\sum_k\sum_i v^k_{it}},
 \label{eq:res:shares}
\end{equation}

where $T$ denotes the number of years in the sample
and $k$ indexes all components of predicted firm
value.

In \yearMaxFit, total data-related value across
the \nFirmsFitLastYear\ firms in our sample reaches
\$\dataBnLastYear\ billion, expressed in constant
\baseYear\ dollars.
This corresponds to \dataAggPctLastYear\ per cent of
their combined predicted enterprise value.
Over the entire sample period, the corresponding
share averages \aggDataPct\ per cent, with a
95 per cent confidence interval of
\ciDataAggPctLow--\ciDataAggPctHigh\ per cent,
conditional on the calibrated parameters.

\Cref{tab:shares} reports the estimated contribution
of each productive input to firm value over the
sample period.

\begin{table}[H]
  \centering
  \caption{Shares of aggregate firm value by component}
  \label{tab:shares}
  \begin{tabular}{lr}
    \toprule
    & Share (\%) \\
    \midrule
    Physical capital
      & \aggPhysicalPct \\
    Labour
      & \aggLabourPct \\
    \textbf{Data-related value}
      & \textbf{\aggDataPct} \\
    \quad of which: value of installed data capital
      & \aggStockValuePct \\
    \quad of which: data-production rent
      & \aggRentPct \\
    R\&D capital
      & \aggRdPct \\
    Organisation capital
      & \aggOrgPct \\
    \bottomrule
  \end{tabular}
  \floatnote{\emph{Notes:} Percent of aggregate
  predicted firm value, $\phi=\phiHeadline$.
  Shares are defined in \cref{eq:res:shares}.
  Organisation capital is valued at cost.}
\end{table}

Physical capital and R\&D capital account for
the largest shares of aggregate firm value.
At the baseline calibration, most of the value
attributed to data corresponds to existing data
assets rather than to rents associated with
future data production.

Our decomposition distinguishes the value of data
assets from that of other productive inputs.
Firms use data in combination with software,
physical capital and organisational capabilities.
The estimated contribution of data to firm value
should therefore be distinguished from the broader
economic benefits of data-intensive activities.

\subsection{Data value across industries and firms}
\label{sec:res:heterogeneity}

\begin{figure}[H]
  \centering
  \includegraphics[width=\textwidth]{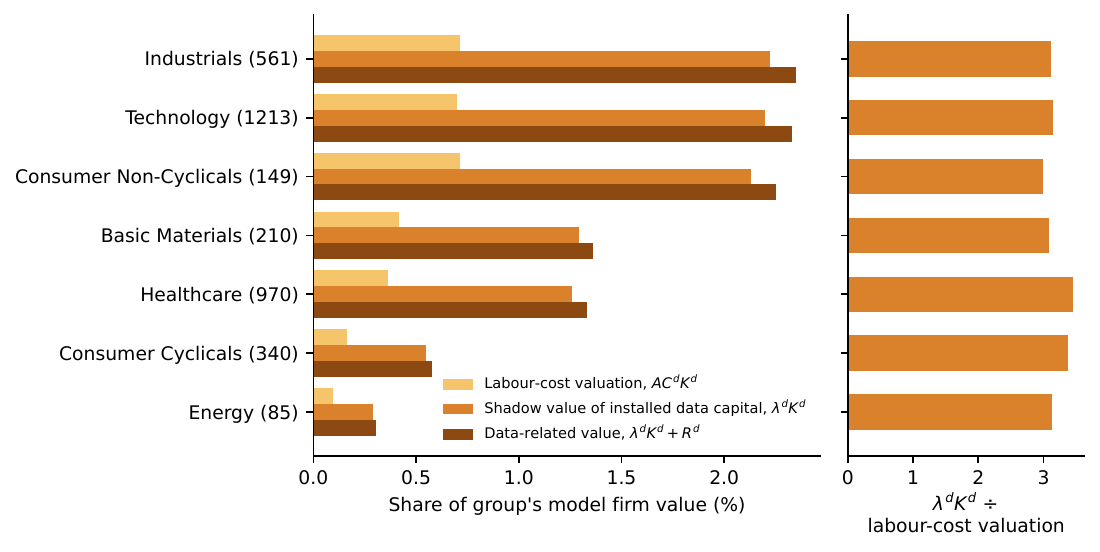}
  \caption{Data valuation by sector}
  \label{fig:sector}
  \floatnote{\emph{Notes:} Left: alternative valuations
  of data as percentages of predicted firm value within
  each sector. Right: economic value of existing data
  assets relative to their labour-cost valuation.
  Number of firms in brackets. $\phi=\phiHeadline$.
  Detailed results are reported in \cref{app:emp:sector}.}
\end{figure}

Data capital is considerably more important in
some industries than in others.
Data accounts for a relatively large share of
predicted firm value in Industrials, Technology
and Consumer Non-Cyclicals, and a smaller share
in Consumer Cyclicals and Energy
(\cref{fig:sector}, left panel).

Yet the estimated economic value of existing data
assets relative to their labour-cost valuation
varies little across industries, with ratios
ranging from \sectorStockValueOverAverageCostMin\
to \sectorStockValueOverAverageCostMax\
(\cref{fig:sector}, right panel).
Within our framework, sectoral differences in
the contribution of data to firm value thus
primarily reflect differences in the size of
data capital valued at labour cost, relative
to firm value.

The relative importance of data does not increase
systematically with firm size.
Data accounts for \sizeQThreeDataPct\ per cent of
predicted firm value in the middle employment
quintile, compared with \sizeQFiveDataPct\ per cent
among the largest firms.
This pattern persists when comparing firms of
different sizes within the same industry
(\cref{app:emp:size}).

\subsection{The evolution of data-related value}
\label{sec:res:dynamics}

\begin{figure}[H]
  \centering
  \includegraphics[width=0.85\textwidth]{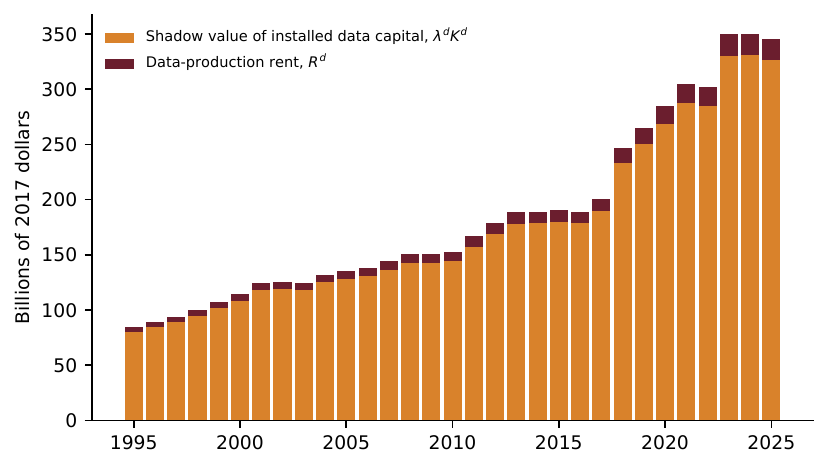}
  \caption{Data-related value over time}
  \label{fig:datayear}
  \floatnote{\emph{Notes:} Aggregate data-related
  value, split into the shadow value of installed
  data capital and the data-production rent, in
  billions of constant \baseYear\ dollars.
  $\phi=\phiHeadline$.}
\end{figure}

\Cref{fig:datayear} shows the evolution of
data-related firm value between \yearMinFit\ and
\yearMaxFit.
Over this period, the combined value attributed
to data across firms in our sample rises from
\$\dataBnFirstYear\ billion to \$\dataBnLastYear\
billion in constant \baseYear\ dollars, a factor of
\dataGrowthFactor.
The sample grows from \nFirmsFitFirstYear\ to
\nFirmsFitLastYear\ firms over the same period.

While the value attributed to data increases
substantially over the sample period
(\cref{fig:datayear}), its share of the
combined predicted enterprise value of firms
in our sample remains broadly unchanged between
the beginning and the end of the period
(\cref{fig:shareyear} in \cref{app:emp:balanced}).
The growth in data-related value is thus accompanied
by substantial growth in the value of other
productive assets.

To understand what drives the increase in
data-related firm value, we distinguish between
capital accumulation and changes in the economic
value of data per unit.
Capital accumulation among firms observed in
consecutive years accounts for
\valueChangeQuantityPct\ per cent of the net increase
in data-related firm value, compared with
\valueChangePricePct\ per cent attributable to
changes in its economic value per unit. The full decomposition, including changes in
data-production rents and firms entering or leaving
the sample, is reported in \cref{app:emp:changes}.

Additional results on the evolution of firm value,
including alternative aggregation measures and
comparisons with observed enterprise value, are
reported in \cref{fig:valueyear,fig:shareyear,tab:emp:balanced,tab:emp:year}.

\subsection{Economic value versus production cost}
\label{sec:res:cost}

Having examined the contribution of data to firm
value across industries and over time, we now
compare the economic value of existing data assets
with their production cost.
Following \cref{sec:data_valuation_measurement},
we value the same data stock in three ways:
at average labour cost, at estimated full production
cost and at its shadow price, which measures the
economic value of an additional unit of data to
the firm.
Since labour remuneration captures only part of
the cost of producing data, we approximate full
production costs using the adjustment factor
developed by \citet{santiagocalderon2026}, here restated for convenience from \cref{eq:bridge_soc_price}:
\begin{equation}\nonumber
 p^{\mathrm{SoC}}_{it}
 =
 g^{\mathrm{BEA}}_t AC^d_{it}.
\end{equation}

BEA calculates this factor from the ratio of
gross output to labour compensation in two
representative industries: data processing
and hosting, and computer programming and
consultancy.
The factor accounts for capital and intermediate
inputs in addition to labour.
It is calculated as a ten-year moving average
and applied uniformly across industries.
For consistency with our model, we apply this
factor to after-tax labour costs.
We use the factor of the current year to value
the entire data stock, rather than applying
separate factors to investments made in
different years.

\paragraph{The value of existing data assets.}

\begin{figure}[htbp]
  \centering
  \includegraphics[width=\textwidth]{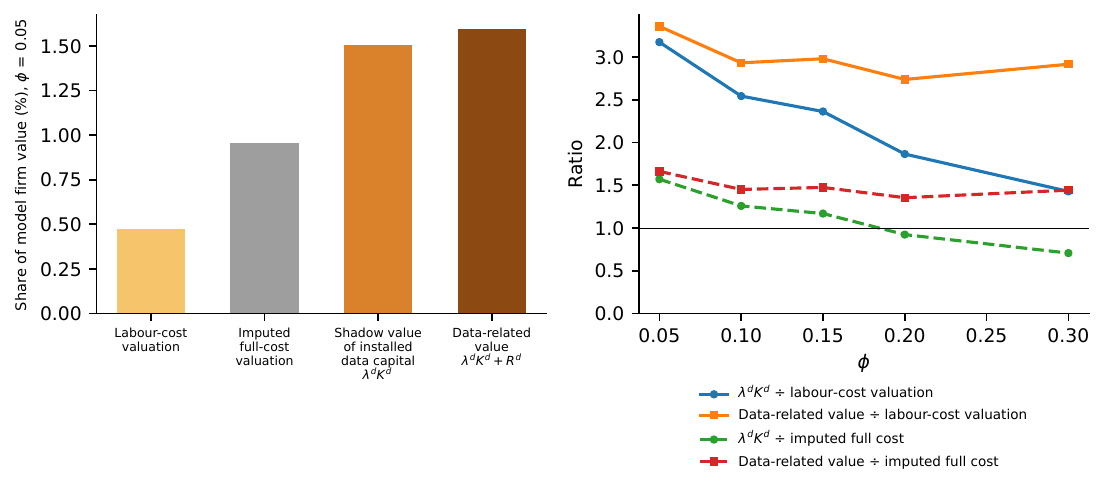}
  \caption{Economic value of data relative to production cost}
  \label{fig:costbenchmark}
  \floatnote{\emph{Notes:} Left: alternative valuations
  as percentages of predicted firm value at
  $\phi=\phiHeadline$. Right: ratios of the value of
  installed data capital and total data-related firm
  value to the two cost-based valuations across
  alternative values of $\phi$.
  Shares are computed from pooled firm-year observations
  and therefore differ slightly from those in
  \cref{tab:shares}.}
\end{figure}

At the baseline calibration, the estimated economic
value of existing data assets is
\stockValueOverAverageCost\ times their labour-cost
valuation (\cref{fig:costbenchmark}, left panel).
When we account for production costs beyond labour,
their economic value is
\stockValueOverFullCost\ times their estimated
full production cost.
The contribution of data to firm value is slightly
higher when we also account for the rents associated
with future data production.
Including these rents raises the ratio of
data-related firm value to full production cost
to \dataTotalOverFullCost.
Thus, at the baseline calibration, the difference
between total data-related firm value and production
cost primarily reflects the valuation of existing
data assets rather than rents from future data
production.

Within our model, much of the estimated difference
between economic value and production cost is
attributable to the costs of integrating newly
produced data into existing information systems.
These costs make it more expensive to accumulate
additional data, increasing the economic value
of the existing stock (\cref{eq:bridge_L1}).
At the baseline calibration, the integration-cost
component accounts for \dataTermIntegrationPct\
per cent of total data-related firm value.

\subsection{Determinants of the economic valuation of data}
\label{sec:res:valuationdeterminants}

\paragraph{The role of integration costs.}
\label{sec:res:valuationmechanisms}

To quantify the importance of integration costs
for the economic valuation of data, we re-estimate
the model without integration costs.
The aggregate share of firm value attributable
to data falls from \aggDataPct\ to
\robThetaDZeroPhiZeroFiveDataAggPctTwoDp\ per cent.
The estimated economic value of existing data assets
falls to \robThetaDZeroPhiZeroFiveStockValueOverAverageCost\
times their labour-cost valuation.

The estimated integration-cost parameter is
$\theta_d=\thetaD$, with a Newey--West standard
error of \thetaSeD.
The 95 per cent confidence interval for the ratio
of total data-related firm value to its labour-cost
valuation is \ciPremiumLow--\ciPremiumHigh,
conditional on the calibrated parameters.
Since both specifications explain observed firm
values almost equally well, independent evidence
on data integration costs would help establish
the magnitude of this valuation difference.

\paragraph{The role of the data-production technology.}

The degree of decreasing returns in data production
affects how much of data-related firm value is
attributable to existing data assets and how much
to rents from future data production.
Since data output is not directly observed,
we re-estimate the model for alternative values
of $\phi$.

Across these specifications, the aggregate
contribution of data to firm value remains
relatively stable, ranging from
\robPhiTwoZeroDataAggPct\ to
\robPhiZeroFiveDataAggPct\ per cent.
However, stronger decreasing returns increase the
share attributable to rents from future data
production.
At $\phi=\phiGridMax$, these rents account for
approximately half of total data-related firm value.

This has important implications for the valuation
of existing data assets.
Their estimated economic value ranges from
\gridThreeZeroStockValueOverFullCost\ to
\gridZeroFiveStockValueOverFullCost\ times their
estimated full production cost
(\cref{fig:costbenchmark}, right panel).
Whether a production-cost valuation understates
or overstates the economic value of existing
data assets thus depends on the assumed
data-production technology.

The alternative specifications explain observed
firm values almost equally well
(\cref{sec:rob:grids}).
Direct evidence on how data output responds to
additional inputs would therefore help distinguish
the value of existing data assets from rents
associated with future data production.

\subsection{Comparison with national-accounts estimates}
\label{sec:res:bea}

We now compare our estimates with the experimental
estimates of own-account data assets published by
the US Bureau of Economic Analysis (BEA)
\citep{santiagocalderon2026}.
Although both approaches draw on the same estimates
of the time workers devote to data production,
they differ in how the data stock is constructed,
how it is valued and which firms are covered.

For comparability with BEA, we express our cost-based
valuations before tax and exclude the rents associated
with future data production.

\begin{figure}[htbp]
  \centering
  \includegraphics[width=\textwidth]{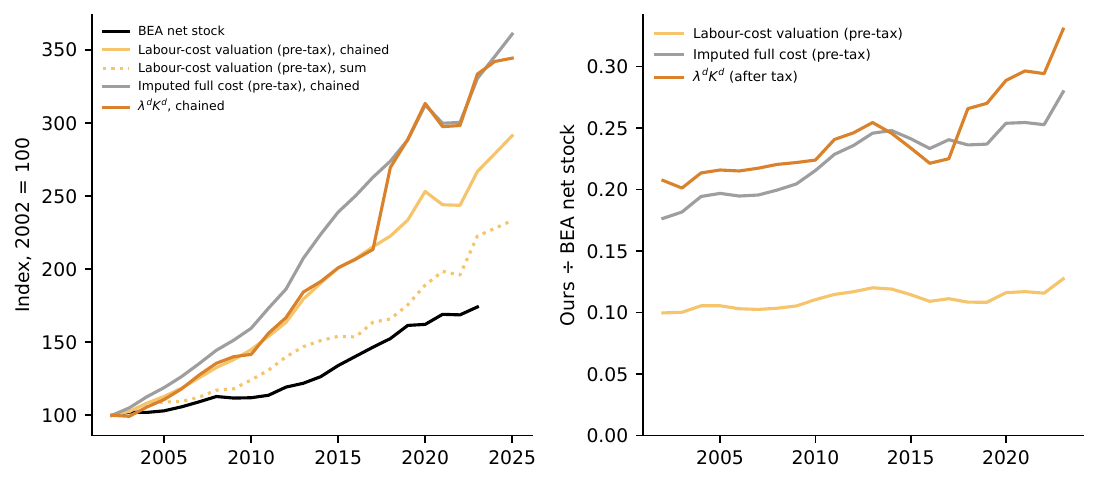}
  \caption{Comparison with BEA estimates of data capital}
  \label{fig:beayear}
  \floatnote{\emph{Notes:} Left: indices,
  \beaFirstYear\ $=100$. Chained indices measure
  growth among firms observed in consecutive years;
  unchained indices use all firms in the sample.
  Right: our estimates relative to BEA's net stock.
  Cost valuations are before tax and shadow values
  after tax. $\phi=\phiHeadline$.
  BEA excludes NAICS 22, 52 and 53.}
\end{figure}

Our estimates of data capital are of the same order
of magnitude as BEA's aggregate net stock, although
they remain below it under all three valuations
(\cref{fig:beayear}, right panel).
This is consistent with the more restricted
population of listed firms covered by our analysis.

To compare the evolution of data capital, we construct
growth indices based on firms observed in consecutive
years.
Between \beaFirstYear\ and \beaLastYear,
BEA's data capital stock grows by a factor of
\beaGrowthBeaNetStock.
Over the same period, our data stock valued at
estimated full production cost grows by a factor
of \beaGrowthFullCostPreTaxChained, and its economic
value by a factor of \beaGrowthStockValueChained~(\cref{fig:beayear}, left panel).

Our estimates thus indicate faster growth in data
capital, even when both approaches value data
at production cost.
The industry distribution of data capital also
differs between the two approaches, with our
estimates placing relatively greater weight on
computer-related and manufacturing industries
(\cref{app:emp:bea}).

The comparison highlights the importance of the
assumptions underlying the construction of data
capital stocks.
Even within the sum-of-costs approach, assumptions
about the allocation of labour to data production,
non-labour production costs and depreciation
shape the estimated magnitude, growth and industry
distribution of data capital.

\section{Conclusion}\label{sec:conclusion}
\label{sec:concl:measurement}

This paper develops an approach to measuring the
economic value of internally produced data assets.
We extend the investment-based decomposition of
firm value of \citet{belo2022} to account for data
capital alongside physical capital, labour, R\&D
and organisation capital.

In our baseline specification, total data-related
value across listed US firms in our sample reaches
\$\dataBnLastYear\ billion in \yearMaxFit, expressed
in constant \baseYear\ dollars.
This corresponds to \dataAggPctLastYear\ per cent of
their combined predicted enterprise value.
Over the sample period, the corresponding share
averages \aggDataPct\ per cent.

Data accounts for particularly high shares of firm
value in Industrials, Technology and Consumer
Non-Cyclicals.
Within our framework, sectoral differences primarily
reflect differences in the amount of data capital
valued at labour cost relative to firm value,
rather than differences in its economic valuation
relative to labour cost.
Between \yearMinFit\ and \yearMaxFit, total
data-related value grows by a factor of
\dataGrowthFactor\ in real terms, while its share of combined predicted
enterprise value remains broadly unchanged.
This growth is primarily driven by capital
accumulation rather than asset revaluation.

Our framework further establishes that the economic
value of existing data assets differs from the total
contribution of data to firm value.
Under decreasing returns in data production, part
of firm value reflects economic rents associated
with future data production. Across alternative assumptions about the degree of
decreasing returns, the contribution of data to
aggregate predicted firm value remains relatively
stable, but the share attributable to these rents
varies substantially. This distinction is important for national accounting:
market valuations reflect not only the value of
existing data assets but also the economic rents
associated with future data production.
Evidence on the technology of data production is
therefore important for assessing whether cost-based
measures undervalue or overvalue existing data assets.

Our framework connects the economic valuation of
data capital with the cost-based approach adopted
in SNA 2025.
By constructing data capital stocks from occupational
information on data production, we compare the
production cost and economic value of the same
assets.
In our baseline specification, the estimated economic
value of existing data assets is
\stockValueOverAverageCost\ times their labour-cost
valuation and \stockValueOverFullCost\ times their
estimated full production cost.
Within our model, much of this difference is
attributable to the costs of integrating newly
produced data into existing information systems,
although the magnitude of these costs remains
uncertain.

Our estimates of data capital are comparable to BEA's, despite covering a more restricted population of firms. Our estimates grow faster than BEA's even when both
approaches value data capital at production cost.
The comparison highlights the importance of the
assumptions underlying the construction of data
capital stocks, including those used in cost-based
statistical measures.

The development of methods that complement cost-based
measurement with evidence on economic value has
been identified as a priority for the measurement
of data assets \citep{coyle2026}.
Our findings point to several areas in which
additional evidence would support this development.

Firm-level information on the resources devoted
to data production, including labour, software
and computing infrastructure, combined with measures
of data output, would help identify the technology
of data production.
Information on the resources required to integrate
new data into existing information systems would
allow for more direct estimates of integration costs.
Evidence on the use, replacement and obsolescence
of data assets would improve estimates of their
depreciation rates across industries.
Finally, independent estimates of the contribution
of data capital to firm productivity and profitability
would provide an additional benchmark for its
economic valuation.

The recognition of data as a produced asset in
SNA 2025 provides a foundation for measuring data
capital as part of the productive wealth of an
economy.
Our framework extends this measurement approach
by linking the resources firms devote to producing
data with the economic value of the resulting
assets.

\clearpage
\printbibliography

\clearpage
\begin{appendices}
\section{Theoretical derivations}\label{app:framework}

This appendix derives the results of \cref{sec:framework}: the first-order conditions, the shadow prices, the firm-value identity with tax and debt, the closed form of the data-production rent, the cost-side data shadow price and its steady state. \Cref{app:fw:regimes} sets out the labour flows and the adjustment-cost identity. \Cref{app:fw:soc} states the national-accounts sum-of-costs measurement equation.

\subsection{Timing and assumptions}\label{app:fw:assumptions}

Stocks are dated at the end of the year and flows over the year. $M_{t,t+s}$ is the cumulative discount factor, with $M_{t,t}=1$ and $M_{t+1}\equiv M_{t,t+1}$. The stocks are $Z^j\in\{K^p,L^{dw},L^O,K^d,S^{rd},S^{org}\}$, with shadow prices $\lambda^j$. \Crefrange{app:fw:problem}{app:fw:rent} are exact. \Cref{app:fw:L1,app:fw:estimable} add a timing convention for the discount factor (A6) and one approximation (A7).
\begin{description}
  \item[A1] Operating profit $\Pi_{t+1}=\Pi(K^p_t,L^O_t,K^d_t,S^{rd}_t,S^{org}_t;X_t)$ is homogeneous of degree one in the stocks, and $\partial\Pi/\partial L^{dw}=0$: data workers raise profit only through data.
  \item[A2] The physical, labour, R\&D and organisation adjustment costs are homogeneous of degree one in their stock and flows. The integration cost $C^d$ is as in \cref{eq:fw:Cd}.
  \item[A3] Wages, separation rates, tax rates, $X_t$ and $M$ are exogenous to the firm.
  \item[A4] Transversality holds for every stock: $\lim_{S\to\infty}\E_t[M_{t,t+S}\lambda^j_{t+S}Z^j_{t+S}]=0$.
  \item[A5] Gross hires $H^\ell$ are chosen after separations and may be negative, in which case the firm lays workers off.
  \item[A6] The one-period discount factor is known one period ahead, $M_{t}=1/(1+r)$, so it factors out of conditional expectations. Valuation therefore discounts expected flows at a single constant rate $r$, with no separate adjustment for risk. We interpret $r$ as the firm's cost of capital, which includes a risk premium, rather than as a risk-free rate.
  \item[A7] Expectations are replaced by realised values, with mean-zero forecast errors, and forward sums are closed as perpetuities at $r$.
  \item[A8] Net debt $B_t$ is chosen by the firm and repaid in $t+1$ at the gross rate $r^B_{t+1}$; $\lim_{S\to\infty}\E_t[M_{t,t+S}B_{t+S}]=0$.
  \item[A9] The tax rate $\tau_{t+1}$ applies to all flows dated $t+1$. The tax is linear, so losses are refunded. Tax depreciation is $\delta^pK^p$ on the economic stock.
\end{description}

\subsection{The firm's problem}\label{app:fw:problem}

The laws of motion are
\begin{equation}
\begin{aligned}
  K^p_{t+1}&=(1-\delta^p)K^p_t+I^p_{t+1}, \\
  L^\ell_{t+1}&=(1-q^\ell_{t+1})L^\ell_t+H^\ell_{t+1}, && \ell\in\{dw,O\}, \\
  K^d_{t+1}&=(1-\delta^d)K^d_t+N_{t+1}, && N_{t+1}=(L^{dw}_t)^{1-\phi}, \\
  S^j_{t+1}&=(1-\delta^j)S^j_t+I^j_{t+1}, && j\in\{rd,org\}.
\end{aligned}
\label{eq:app:lom}
\end{equation}
With the gross hire rate $h_{t+1}=H_{t+1}/L_t$, $i_{t+1}=N_{t+1}/K^d_t$ and $i^j_{t+1}=I^j_{t+1}/S^j_t$, the adjustment costs are
\begin{equation}
\begin{aligned}
  C^p_{t+1}&=\frac{\theta_p}{2}\Bigl(\frac{I^p_{t+1}}{K^p_t}\Bigr)^2K^p_t,
  \qquad
  C^j_{t+1}=\frac{\theta_j}{2}\bigl(i^j_{t+1}\bigr)^2S^j_t, \\
  C^{L,\ell}_{t+1}&=\frac{\theta_{L,\ell}}{2}\bigl(h^\ell_{t+1}\bigr)^2W^\ell_{t+1}L^\ell_t, \\
  C^d_{t+1}&=\frac{\theta_d}{2}\,W^{dw}_{t+1}\,i_{t+1}^2\,K^d_t .
\end{aligned}
\label{eq:app:costs}
\end{equation}
$C^{L,\ell}$ and $C^d$ are priced at the after-tax wage $W=(1-\tau)w$, so they are after-tax costs; $C^p$ and $C^j$ are pre-tax. The payout is \cref{eq:fw:payout}. Writing $\mathcal F_{t+1}$ for the unlevered after-tax free cash flow, it is
\begin{equation}
\begin{aligned}
  D_{t+1}&=\mathcal F_{t+1}+B_{t+1}-r^{Ba}_{t+1}B_t,
  \qquad r^{Ba}_{t+1}\equiv r^B_{t+1}-\tau_{t+1}\bigl(r^B_{t+1}-1\bigr), \\
  \mathcal F_{t+1}&=(1-\tau_{t+1})\Bigl[\Pi_{t+1}-C^p_{t+1}-\sum_j\bigl(I^j_{t+1}+C^j_{t+1}\bigr)\Bigr]
     -\sum_\ell\bigl(W^\ell_{t+1}L^\ell_t+C^{L,\ell}_{t+1}\bigr)-C^d_{t+1}
     -I^p_{t+1}+\tau_{t+1}\delta^pK^p_t ,
\end{aligned}
\label{eq:app:payout}
\end{equation}
and equity is $P_t=\E_t\sum_{s\ge1}M_{t,t+s}D_{t+s}$. Physical investment is capitalised: its price is untaxed and only the depreciation shield $\tau\delta^pK^p$ enters. Data has no purchase price; its cost is the wage bill and $C^d$, both expensed.

The firm maximises $D_t+P_t$ over $\{I^p,H^\ell,I^j,B\}$ subject to \cref{eq:app:lom}. Only the terms that contain data-worker labour $L^{dw}_t$ are needed below:
\begin{equation}
\begin{aligned}
  \mathcal L\supset{}&-\lambda^{dw}_t\bigl[L^{dw}_t-(1-q^{dw}_t)L^{dw}_{t-1}-H^{dw}_t\bigr] \\
  &+\E_t\Bigl[M_{t+1}\Bigl(-W^{dw}_{t+1}L^{dw}_t-C^{L,dw}_{t+1}-C^d_{t+1}
     +(1-q^{dw}_{t+1})\lambda^{dw}_{t+1}L^{dw}_t+\lambda^d_{t+1}(L^{dw}_t)^{1-\phi}\Bigr)\Bigr].
\end{aligned}
\label{eq:app:lagrangian}
\end{equation}
The last two terms come from the labour and data laws of motion dated $t+1$.

\paragraph{Derivatives and identities.}
Holding the flows fixed,
\begin{equation}
\begin{aligned}
  \frac{\partial C^d_{t+1}}{\partial K^d_t}&=-\frac{\theta_d}{2}W^{dw}_{t+1}i_{t+1}^2,
  &\qquad
  \frac{\partial C^d_{t+1}}{\partial L^{dw}_t}&=(1-\phi)(L^{dw}_t)^{-\phi}\,\theta_dW^{dw}_{t+1}i_{t+1}, \\
  \frac{\partial C^{L,\ell}_{t+1}}{\partial H^\ell_{t+1}}&=\theta_{L,\ell}W^\ell_{t+1}h^\ell_{t+1},
\end{aligned}
\label{eq:app:derivs}
\end{equation}
\begin{equation}
  \frac{\partial C^{L,\ell}_{t+1}}{\partial L^\ell_t}
  =-\frac{\theta_{L,\ell}}{2}\bigl(h^\ell_{t+1}\bigr)^2W^\ell_{t+1}.
  \label{eq:app:dCdL}
\end{equation}
Three identities follow:
\begin{equation}
\begin{aligned}
  &\text{(I1)}\quad 2C^d_{t+1}=\theta_dW^{dw}_{t+1}i_{t+1}N_{t+1}, \\
  &\text{(I2)}\quad K^d_t\frac{\partial C^d_{t+1}}{\partial K^d_t}+L^{dw}_t\frac{\partial C^d_{t+1}}{\partial L^{dw}_t}=(1-2\phi)\,C^d_{t+1}, \\
  &\text{(I3)}\quad H\frac{\partial C^L}{\partial H}+L\frac{\partial C^L}{\partial L}=C^L .
\end{aligned}
\label{eq:app:identities}
\end{equation}
(I1) is used to write $\lambda^dN-2C^d=N\mu$. (I2) says that $C^d$ is homogeneous of degree one in $(N,K^d)$ but of degree $1-2\phi$ in $(L^{dw},K^d)$; this, with the curvature of $N$, is why the data block does not aggregate as the others do. (I3) is Euler's theorem for $C^L$, which is homogeneous of degree one in $(H,L)$.

\subsection{First-order conditions}\label{app:fw:foc}

\paragraph{Flow conditions.}
For physical capital, labour and the two intangible stocks,
\begin{equation}
\begin{aligned}
  \lambda^p_t&=1+(1-\tau_t)\frac{\partial C^p_t}{\partial I^p_t}=1+(1-\tau_t)\,\theta_p\frac{I^p_t}{K^p_{t-1}},
  \qquad
  \lambda^j_t=(1-\tau_t)\Bigl(1+\frac{\partial C^j_t}{\partial I^j_t}\Bigr)=(1-\tau_t)\bigl(1+\theta_j\,i^j_t\bigr), \\
  \lambda^\ell_t&=\frac{\partial C^{L,\ell}_t}{\partial H^\ell_t}=\theta_{L,\ell}W^\ell_th^\ell_t .
\end{aligned}
\label{eq:app:flow}
\end{equation}
Since $W$ is after tax, $\lambda^\ell$ carries the tax factor through the wage. It has the sign of $h^\ell_t$, so it is negative in years of layoffs.
New data has no flow condition: it is not a separate control. Separations are not chosen, so they have none either.

\paragraph{Debt.}
$B_t$ enters $D_t$ as $+B_t$ and $D_{t+1}$ as $-r^{Ba}_{t+1}B_t$, so
\begin{equation}
  1=\E_t\bigl[M_{t+1}\,r^{Ba}_{t+1}\bigr],
  \label{eq:app:debt}
\end{equation}
which is eq.~(A.9) of \citet{belo2022}. Under A6 it reads $\E_t[r^{Ba}_{t+1}]=1+r$: $r$ prices after-tax debt as well as equity.

\paragraph{Euler equations.}
Differentiating the Lagrangian with respect to each stock at $t$:
\begin{equation}
\begin{aligned}
  \lambda^p_t&=\E_t\Bigl[M_{t+1}\Bigl((1-\tau_{t+1})\Bigl(\frac{\partial\Pi_{t+1}}{\partial K^p_t}-\frac{\partial C^p_{t+1}}{\partial K^p_t}\Bigr)+\tau_{t+1}\delta^p+(1-\delta^p)\lambda^p_{t+1}\Bigr)\Bigr], \\
  \lambda^j_t&=\E_t\Bigl[M_{t+1}\Bigl((1-\tau_{t+1})\Bigl(\frac{\partial\Pi_{t+1}}{\partial S^j_t}-\frac{\partial C^j_{t+1}}{\partial S^j_t}\Bigr)+(1-\delta^j)\lambda^j_{t+1}\Bigr)\Bigr], \\
  \lambda^O_t&=\E_t\Bigl[M_{t+1}\Bigl((1-\tau_{t+1})\frac{\partial\Pi_{t+1}}{\partial L^O_t}-\frac{\partial C^{L,O}_{t+1}}{\partial L^O_t}-W^O_{t+1}+(1-q^O_{t+1})\lambda^O_{t+1}\Bigr)\Bigr], \\
  \lambda^{dw}_t&=\E_t\Bigl[M_{t+1}\Bigl(-\frac{\partial C^{L,dw}_{t+1}}{\partial L^{dw}_t}-W^{dw}_{t+1}+(1-q^{dw}_{t+1})\lambda^{dw}_{t+1}+(1-\phi)(L^{dw}_t)^{-\phi}\mu_{t+1}\Bigr)\Bigr], \\
  \lambda^d_t&=\E_t\Bigl[M_{t+1}\Bigl((1-\tau_{t+1})\frac{\partial\Pi_{t+1}}{\partial K^d_t}+\frac{\theta_d}{2}W^{dw}_{t+1}i_{t+1}^2+(1-\delta^d)\lambda^d_{t+1}\Bigr)\Bigr].
\end{aligned}
\label{eq:app:euler}
\end{equation}
The last line represents the marginal benefits of an additional unit of data. Its first term is the after-tax marginal profit; its middle term, $-\partial C^d/\partial K^d$, is the saving in integration cost from a larger existing stock, the analogue of $(\theta_p/2)(I/K)^2$ for physical capital.

\paragraph{The net value of new data.}
In the data workers' equation, $L^{dw}_t$ enters next year's data law of motion through $\lambda^d_{t+1}(L^{dw}_t)^{1-\phi}$ and the integration cost through $N_{t+1}$. By \cref{eq:app:derivs} both share the factor $\partial N_{t+1}/\partial L^{dw}_t=(1-\phi)(L^{dw}_t)^{-\phi}$:
\begin{equation}
  \lambda^d_{t+1}(1-\phi)(L^{dw}_t)^{-\phi}-\frac{\partial C^d_{t+1}}{\partial L^{dw}_t}
  =(1-\phi)(L^{dw}_t)^{-\phi}\bigl(\lambda^d_{t+1}-\theta_dW^{dw}_{t+1}i_{t+1}\bigr)
  =(1-\phi)(L^{dw}_t)^{-\phi}\mu_{t+1},
  \label{eq:app:mu}
\end{equation}
which defines $\mu$ as in \cref{eq:bridge_mu}. Only the integration cost is a cash flow; $\lambda^d$ is a stock value and carries no tax factor of its own. There is no $\partial\Pi/\partial L^{dw}$ term, by A1. If new data could be bought at a price $p^N$, its flow condition would be $\lambda^d=p^N+\theta_dW^{dw}i$; here $\mu$ plays the role of $p^N$, the marginal labour cost of a unit of data, and is positive as long as data workers are costly at the margin.

\subsection{Labour flows and the adjustment-cost identity}\label{app:fw:regimes}

Separations occur at the industry rate $q^\ell$. The chosen flow is recovered from the change in employment,
\begin{equation}
  H^\ell_t=L^\ell_t-(1-q^\ell_t)L^\ell_{t-1},
  \label{eq:app:flows}
\end{equation}
so the gross hire rate $h^\ell_t=H^\ell_t/L^\ell_{t-1}$ is positive when the firm hires and negative when it lays workers off, and $\lambda^\ell_t=\theta_{L,\ell}W^\ell_th^\ell_t$ has the same sign.

\paragraph{The adjustment-cost identity.}
Combining (I3) with the flow condition \cref{eq:app:flow},
\begin{equation}
  \lambda^\ell_tH^\ell_t+L^\ell_{t-1}\frac{\partial C^{L,\ell}_t}{\partial L^\ell_{t-1}}=C^{L,\ell}_t .
  \label{eq:app:adj_identity}
\end{equation}
Directly: $\lambda H=\theta_{L,\ell}Wh^2L$ and $L\,\partial C/\partial L=-\theta_{L,\ell}Wh^2L/2$, which sum to $C=\theta_{L,\ell}Wh^2L/2$. Because $\lambda$ and $C$ are priced at the same after-tax wage, the identity holds with tax.

\subsection{Aggregation and the firm-value identity}\label{app:fw:value}

Let $g_t\equiv\sum_j\lambda^j_tZ^j_t$. Multiply each Euler equation in \cref{eq:app:euler} by its own stock and sum. Each block below sits inside $\E_t[M_{t+1}(\cdot)]$; primes denote $t+1$.
\begin{equation}
\begin{aligned}
  &\text{(i) Profit:}&& (1-\tau')\Bigl(K^p_t\tfrac{\partial\Pi'}{\partial K^p_t}+L^O_t\tfrac{\partial\Pi'}{\partial L^O_t}+K^d_t\tfrac{\partial\Pi'}{\partial K^d_t}+\textstyle\sum_jS^j_t\tfrac{\partial\Pi'}{\partial S^j_t}\Bigr)=(1-\tau')\,\Pi', \\
  &\text{(ii) Physical:}&& \lambda^{p\prime}K^p_{t+1}-I^{p\prime}-(1-\tau')C^{p\prime}+\tau'\delta^pK^p_t, \\
  &\text{(iii) Intangibles:}&& \lambda^{j\prime}S^j_{t+1}-(1-\tau')\bigl(I^{j\prime}+C^{j\prime}\bigr), \\
  &\text{(iv) Labour:}&& \lambda^{\ell\prime}L^\ell_{t+1}-W^{\ell\prime}L^\ell_t-C^{L,\ell\prime}, \\
  &\text{(v) Data stock:}&& C^{d\prime}+\lambda^{d\prime}K^d_{t+1}-\lambda^{d\prime}N', \\
  &\text{(vi) Data workers' }\mu\text{ term:}&& (1-\phi)N'\mu'=(1-\phi)\bigl(\lambda^{d\prime}N'-2C^{d\prime}\bigr).
\end{aligned}
\label{eq:app:blocks}
\end{equation}
Line (i) is A1. Line (ii) uses $(1-\delta^p)K^p_t=K^p_{t+1}-I^{p\prime}$, the flow condition $\lambda^{p\prime}I^{p\prime}=I^{p\prime}+(1-\tau')I^{p\prime}\partial C^{p\prime}/\partial I^{p\prime}$ and the homogeneity of $C^p$; the depreciation shield passes straight through. Line (iii) is the same argument with the purchase price expensed. Line (iv) uses $(1-q')L_t=L_{t+1}-H'$ and \cref{eq:app:adj_identity}. Line (v) uses $-K^d_t\,\partial C^{d\prime}/\partial K^d_t=C^{d\prime}$ and $(1-\delta^d)K^d_t=K^d_{t+1}-N'$. Line (vi) multiplies the $\mu$ term of the data workers' equation by $L^{dw}_t$ and uses (I1). Lines (v) and (vi) together give
\begin{equation}
  \lambda^{d\prime}K^d_{t+1}-C^{d\prime}-\phi\,N'\mu'.
  \label{eq:app:data_blocks}
\end{equation}
Summing all blocks, the flows add up to the unlevered free cash flow of \cref{eq:app:payout}:
\begin{equation}
  g_t=\E_t\bigl[M_{t+1}\bigl(\mathcal F_{t+1}+g_{t+1}-\phi N_{t+1}\mu_{t+1}\bigr)\bigr].
  \label{eq:app:g}
\end{equation}
Substituting $\mathcal F_{t+1}=D_{t+1}-B_{t+1}+r^{Ba}_{t+1}B_t$,
\begin{equation}
  g_t-B_t=\E_t\bigl[M_{t+1}\bigl(D_{t+1}+(g_{t+1}-B_{t+1})-\phi N_{t+1}\mu_{t+1}\bigr)\bigr]
  +\bigl(\E_t[M_{t+1}r^{Ba}_{t+1}]-1\bigr)B_t .
  \label{eq:app:g_debt}
\end{equation}
The debt condition \cref{eq:app:debt} sets the last term to zero. Iterating forward under A4 and A8,
\begin{equation}
  V_t\equiv P_t+B_t=\sum_j\lambda^j_tZ^j_t+\phi\,\E_t\sum_{s\ge1}M_{t,t+s}N_{t+s}\mu_{t+s},
  \label{eq:app:V1}
\end{equation}
which is \cref{eq:fw:value}. It is exact. Without the data block it is \citeauthor{hayashi1982}'s result that average $q$ equals marginal $q$, stated for enterprise value.

\paragraph{The rent's two parts.}
Using (I1), the rent can also be written as
\begin{equation}
  \phi\,\E_t\sum_{s\ge1}M_{t,t+s}\lambda^d_{t+s}N_{t+s}-2\phi\,\E_t\sum_{s\ge1}M_{t,t+s}C^d_{t+s}.
  \label{eq:app:rent_two_parts}
\end{equation}
The first part is the gross rent from diminishing returns in data production. The second is negative: since $C^d$ has degree $1-2\phi$ in $(L^{dw},K^d)$, its marginal cost is below its average cost, and valuing stocks at the margin understates the integration cost by $2\phi C^d$.

\paragraph{A one-factor check.}
Consider one period, no stocks carried over and no adjustment costs. A firm hires $L$ data workers at after-tax wage $W$ to produce $N=L^{1-\phi}$ units worth $\mu$ each. Profit $\mu L^{1-\phi}-WL$ is maximised at $(1-\phi)\mu L^{-\phi}=W$, where the shadow value of $L$ is zero. Profit at the optimum is $\mu N-(1-\phi)\mu N=\phi\mu N$, the rent. In the dynamic model $\lambda^{dw}\ne0$ because headcount is a stock, but \cref{eq:app:V1} holds along any path, so the split of $N\mu$ into $1-\phi$ and $\phi$ holds every year, not only in steady state.

\subsection{The data-production rent in closed form}\label{app:fw:rent}

Multiply the data workers' Euler equation at any date $u$ by $L^{dw}_u$. By the labour law of motion, $(1-q_{u+1})\lambda_{u+1}L_u=\lambda_{u+1}L_{u+1}-\lambda_{u+1}H_{u+1}$, and by \cref{eq:app:adj_identity},
\begin{equation}
  -L_u\frac{\partial C^L_{u+1}}{\partial L_u}+(1-q_{u+1})\lambda_{u+1}L_u=\lambda_{u+1}L_{u+1}-C^L_{u+1},
  \label{eq:app:stock_effect}
\end{equation}
where all quantities refer to data workers. The chosen flow enters through the law of motion as $\lambda H$, and the flow condition turns it into the flow part of the cost, which cancels; the whole cost $C^{L,dw}$ is left, with a positive sign. Since $N_{u+1}$ is known at $u$,
\begin{equation}
  (1-\phi)\,\E_u\bigl[M_{u+1}N_{u+1}\mu_{u+1}\bigr]
  =\lambda^{dw}_uL^{dw}_u-\E_u\bigl[M_{u+1}\lambda^{dw}_{u+1}L^{dw}_{u+1}\bigr]
  +\E_u\bigl[M_{u+1}\bigl(W^{dw}_{u+1}L^{dw}_u+C^{L,dw}_{u+1}\bigr)\bigr].
  \label{eq:app:rent_period}
\end{equation}
Summing over $u\ge t$ with weights $M_{t,u}$ and the law of iterated expectations, the $\lambda^{dw}L^{dw}$ terms telescope and the tail vanishes by A4:
\begin{equation}
  R^d_t=\phi\,\E_t\sum_{s\ge1}M_{t,t+s}N_{t+s}\mu_{t+s}
  =\frac{\phi}{1-\phi}\Bigl[\lambda^{dw}_tL^{dw}_t+\E_t\sum_{s\ge1}M_{t,t+s}\bigl(W^{dw}_{t+s}L^{dw}_{t+s-1}+C^{L,dw}_{t+s}\bigr)\Bigr],
  \label{eq:app:rent_exact}
\end{equation}
which is \cref{eq:fw:rent_exact}. Substituting into \cref{eq:app:V1} and combining $\lambda^{dw}_tL^{dw}_t$ from $g_t$ with the first term,
\begin{equation}
  V_t=\lambda^p_tK^p_t+\lambda^O_tL^O_t+\frac{\lambda^{dw}_tL^{dw}_t}{1-\phi}+\lambda^d_tK^d_t+\sum_j\lambda^j_tS^j_t
  +\frac{\phi}{1-\phi}\,\E_t\sum_{s\ge1}M_{t,t+s}\bigl(W^{dw}_{t+s}L^{dw}_{t+s-1}+C^{L,dw}_{t+s}\bigr).
  \label{eq:app:V2}
\end{equation}
This is still exact. The rent contains only data-worker labour quantities: neither $\lambda^d$ nor $\theta_d$ appears in it. In the one-factor check of \cref{app:fw:value}, $\phi\mu N=\tfrac{\phi}{1-\phi}WL$, the static form of \cref{eq:app:rent_exact}.

\subsection{The data shadow price}\label{app:fw:L1}

By \cref{eq:bridge_mu}, $\lambda^d_t=\theta_dW^{dw}_ti_t+\mu_t$. The data workers' Euler equation at $t-1$ gives, exactly,
\begin{equation}
  \E_{t-1}[M_t\mu_t]=\frac{(L^{dw}_{t-1})^{\phi}}{1-\phi}\Bigl\{\lambda^{dw}_{t-1}+\E_{t-1}\Bigl[M_t\Bigl(W^{dw}_t+\frac{\partial C^{L,dw}_t}{\partial L^{dw}_{t-1}}-(1-q^{dw}_t)\lambda^{dw}_t\Bigr)\Bigr]\Bigr\}.
  \label{eq:app:L1_exact}
\end{equation}
Under A6, $M_t=1/(1+r)$ leaves the expectation. Define the forecast error
\begin{equation}
  \eta_t\equiv\mu_t-\frac{(L^{dw}_{t-1})^{\phi}}{1-\phi}\Bigl[(1+r)\lambda^{dw}_{t-1}+W^{dw}_t+\frac{\partial C^{L,dw}_t}{\partial L^{dw}_{t-1}}-(1-q^{dw}_t)\lambda^{dw}_t\Bigr],
  \qquad \E_{t-1}[\eta_t]=0 .
  \label{eq:app:eta}
\end{equation}
Then
\begin{equation}
  \lambda^d_t=\theta_dW^{dw}_ti_t+\frac{(L^{dw}_{t-1})^{\phi}}{1-\phi}\Bigl[W^{dw}_t+(1+r)\lambda^{dw}_{t-1}-(1-q^{dw}_t)\lambda^{dw}_t+\frac{\partial C^{L,dw}_t}{\partial L^{dw}_{t-1}}\Bigr]+\eta_t ,
  \label{eq:app:L1}
\end{equation}
with $\partial C^{L,dw}_t/\partial L^{dw}_{t-1}$ from \cref{eq:app:dCdL}. Without $\eta_t$ (A7) this is \cref{eq:bridge_L1}, the form we estimate. Every term is dated $t$ or $t-1$, so \cref{eq:bridge_L1} has no look-ahead; because it needs $\lambda^{dw}_{t-1}$, and so $L^{dw}_{t-2}$, each block of consecutive years (\cref{app:data:sample}) loses its first two years (\cref{sec:data:sample}). Each $\lambda^{dw}$ is priced at its own year's after-tax wage, so across a change in the tax rate $\lambda^{dw}_{t-1}$ carries $\tau_{t-1}$ and the other terms $\tau_t$: hires made under the old rate were deducted at the old rate.

With $\lambda^d$ from \cref{eq:app:L1}, the data Euler equation in \cref{eq:app:euler} is no longer needed to value data. It becomes an over-identifying restriction: with a functional form for marginal profit, such as $\partial\Pi/\partial K^d=\nu\,\Pi/K^d$, it could estimate $\nu$ or test the model. The estimation does not use it, because it would require a projection of future profits.

\subsection{Steady state}\label{app:fw:ss}

Take a firm with constant $L^{dw}$, wage and tax rate, whose hires replace separations: $h=q$ and $\lambda^{dw}=\theta_{L,dw}W^{dw}q$. Its data stock is at its steady state, $K^d=N/\delta^d$, so $i=\delta^d$. Then $(1+r)\lambda^{dw}-(1-q)\lambda^{dw}=(r+q)\theta_{L,dw}W^{dw}q$ and, by \cref{eq:app:dCdL}, $\partial C^{L,dw}/\partial L^{dw}=-\theta_{L,dw}q^2W^{dw}/2$. The bracket of \cref{eq:bridge_L1} is
\begin{equation*}
  W^{dw}\Bigl[1+\theta_{L,dw}q(r+q)-\frac{\theta_{L,dw}}{2}q^2\Bigr]
  =W^{dw}\Bigl[1+\theta_{L,dw}q\Bigl(r+\frac{q}{2}\Bigr)\Bigr],
\end{equation*}
so that
\begin{equation}
  \lambda^d=\theta_dW^{dw}\delta^d+\frac{W^{dw}(L^{dw})^{\phi}}{1-\phi}\Bigl[1+\theta_{L,dw}q\Bigl(r+\frac{q}{2}\Bigr)\Bigr],
  \label{eq:app:ss}
\end{equation}
which is the steady-state form of \cref{eq:bridge_L1}. In pre-tax wages, $W=(1-\tau)w$, every term carries $(1-\tau)$: data is valued at its after-tax replacement cost, the counterpart of $(1-\tau)(1+\theta i)$ for the expensed intangibles of \citet{belo2022}. With no adjustment costs, $\theta_{L,dw}=\theta_d=0$, it reduces to $\lambda^d=(1-\tau)w(L^{dw})^{\phi}/(1-\phi)$: their book-value benchmark of $(1-\tau)$ per unit of expensed spending, at marginal rather than average labour cost.

Dividing \cref{eq:app:ss} by average labour cost $AC^d=W^{dw}(L^{dw})^{\phi}$ (\cref{eq:bridge_ac}) and writing $\Omega=\theta_{L,dw}q(r+q/2)$ (\cref{eq:bridge_omega}) gives
\begin{equation*}
  \frac{\lambda^d}{AC^d}=\frac{1+\Omega}{1-\phi}+\frac{\theta_d\delta^d}{(L^{dw})^{\phi}}
  =1+\frac{\phi}{1-\phi}+\frac{\Omega}{1-\phi}+\frac{\theta_d\delta^d}{(L^{dw})^{\phi}},
\end{equation*}
which is \cref{eq:bridge_wedges}: the shadow price exceeds average labour cost by the curvature of data production, workforce adjustment frictions and the marginal cost of integrating new data.

\subsection{The estimable form}\label{app:fw:estimable}

Under A7, with forecasts formed at $t$ and the forward sum in \cref{eq:app:V2} closed as a perpetuity at $r$, the identity becomes
\begin{equation}
\begin{aligned}
  V_t={}&K^p_t+\theta_p(1-\tau_t)\frac{I^p_t}{K^p_{t-1}}K^p_t+\lambda^O_tL^O_t+\frac{\lambda^{dw}_tL^{dw}_t}{1-\phi}+\lambda^d_tK^d_t
   +\sum_j(1-\tau_t)\bigl(1+\theta_j\,i^j_t\bigr)S^j_t \\
  &+\frac{\phi}{(1-\phi)\,r}\Bigl(\widehat W^{dw}_{t+1}L^{dw}_t+\widehat C^{L,dw}_{t+1}\Bigr)+\varepsilon_t ,
\end{aligned}
\label{eq:app:estimable}
\end{equation}
with $\lambda^\ell$ from \cref{eq:app:flow} and $\lambda^d$ from \cref{eq:bridge_L1}. Given $\phi$, $\delta^d$, $r$ and $\tau$, it is linear in the adjustment-cost coefficients. Three terms have no free coefficient: $K^p_t$, the wage part of $\lambda^d_tK^d_t$ and the wage part of the rent; with the intangibles at cost they form the offset on the left-hand side of \cref{eq:est:value}. Collecting the remaining terms by coefficient gives \cref{eq:est:value}. The data workers' coefficient $\theta_{L,dw}$ appears in $\lambda^{dw}$, in $\lambda^d$ and in $\widehat C^{L,dw}$: one coefficient prices all three, which is the model's cross-equation restriction.

The error $\varepsilon_t$ collects: (a) $K^d_t\eta_t$, mean zero given information at $t-1$ but heteroscedastic in $K^d$; (b) the forecast errors in $\widehat W$, $\widehat C$ and the forecast tax rate, and the error from closing a multi-year present value with a constant $r$; (c) financing value outside the model, such as interest tax shields or distress costs; (d) measurement error in $V$, $K^p$, $K^d$ and $L^{dw}$.

\subsection{National-accounts sum-of-costs measurement}\label{app:fw:soc}

This subsection gives the measurement equation of the national accounts and its mapping to the model. The model's average and marginal labour cost per unit of data, $AC^d$ and $MC^d$, are in \cref{eq:bridge_ac,eq:bridge_mc}.
Statistical offices measure nominal own-account data production in industry $i$ and year $t$ as
\begin{equation}
    C_{i,t}^{\mathrm{SoC}}
    =
    \alpha_t
    \sum_{\omega}
        s_{\omega}
        W_{\omega,i,t}E_{\omega,i,t}.
    \label{eq:bridge_soc}
\end{equation}
Here, $\omega$ indexes occupations,
$s_\omega$ denotes the share of
working time devoted to data production,
$W_{\omega,i,t}$ average remuneration,
and $E_{\omega,i,t}$ employment.
The factor $\alpha_t$ is a statistical
gross-up for non-labour production costs, including capital consumption and the operating surplus, and it varies by year only, not by firm or industry \citep{handbook2025,santiagocalderon2026}.

\Cref{eq:bridge_soc} is a
statistical measurement equation, not
a behavioural condition derived from
our firm's optimisation problem.

Comparing it with our model requires
a mapping between the labour input
identified by statistical offices and
the data-worker labour.
Since we build data workers from BEA's data-time shares, effective data-worker employment and compensation satisfy
\begin{equation}
    \underbrace{W^{dw}L^{dw}}_{
        \text{our model labour expenditure}}
    =
    \underbrace{
        \sum_\omega
        s_\omega W_\omega E_\omega
    }_{\text{statistical labour expenditure}}.
    \label{eq:bridge_mapping}
\end{equation}
The equality holds up to the reallocation of data workers between firms (\cref{app:data:staffing}).

To relate the model to statistical
sum-of-costs valuation, we define an
implied unit price using the same
model-defined data volume (\cref{eq:bridge_soc_price} with $g^{\mathrm{BEA}}_t=\alpha_t$):
\begin{equation*}
    p^{\mathrm{SoC,model}}
    \equiv
    \frac{C^{\mathrm{SoC}}}{N}
    =
    \alpha AC^d.
\end{equation*}
The price $p^{\mathrm{SoC,model}}$
is a constructed comparison measure.
Statistical offices estimate nominal
own-account data production but do
not observe the
data units $N$ of our model.
Combining this definition with the steady-state shadow price gives the ratio in \cref{eq:bridge_soc_ratio}, with $p^{\mathrm{SoC}}=p^{\mathrm{SoC,model}}$.

The sum-of-costs method values
own-account data output
at its production cost.
Our model derives a marginal shadow
valuation from the firm's optimal
investment decision.
The two measures may also differ in their
coverage of production costs.
In particular, the statistical gross-up
includes non-labour costs, capital consumption and the whole gross operating surplus,
which need not correspond to the
workforce frictions and integration costs of our model.
Since $\alpha>1$, the shadow price can
fall below the sum-of-costs price even when it exceeds average labour cost.

Moreover, the comparison concerns
prices per unit of newly produced
data. Translating it into a comparison
of aggregate stock values requires
consistent investment volumes,
depreciation, and valuation conventions.
Two features of the implementation matter for this comparison. First, the gross-up is applied to the after-tax average cost $AC^d$ (\cref{eq:bridge_soc_price}), so $p^{\mathrm{SoC,model}}$ is an after-tax price, as is $\lambda^d$. BEA defines the factor on pre-tax compensation. Second, the current year's factor is applied to the whole stock, whereas BEA applies each year's factor to that year's investment. This approximation may affect comparability with BEA's series. We make no claim about the direction of the resulting difference.
\section{Additional data and estimation details}\label{app:data}

This appendix documents the construction of the data set summarised in \cref{sec:data}.

\subsection{Firm universe, identifiers and exclusions}\label{app:data:universe}

\paragraph{Universe.}
The sample covers every firm with ordinary shares listed on a US exchange at any time from \yearMinPanel\ to \yearMaxPanel,
whether still listed or not.
Over-the-counter listings, depositary receipts, preferred shares, units, funds, trusts,
partnerships and blank-check companies are excluded.
Each firm is identified by its Datastream code, which, unlike a ticker,
is never reused for another firm and never splices two securities into one series.

Firms are classified by their Refinitiv Business Classification (TRBC) economic sector.
We use TRBC rather than the Global Industry Classification Standard (GICS) because GICS codes are missing for many firms that are no longer listed.
Both systems give a firm's current code for its whole history,
so a firm that was acquired takes the sector of its acquirer.

\paragraph{Exclusions.}
We drop firms whose ISIN is not from the United States or Puerto Rico,
which matches the share codes of US firms in CRSP.
Of the firms without an ISIN, only two pass the other filters described in this appendix;
we have verified that they are US firms and kept them.
We also drop instruments not quoted in US dollars, banks and insurance companies (by TRBC industry),
and firms in sectors that cannot be matched to the BEA and JOLTS industries of \cref{app:data:wages,app:data:staffing}.
Where a firm's series continues on over-the-counter markets after leaving its exchange, we cut the series at its delisting date.
Within a firm, years without a fiscal-year end are dropped,
and where a fiscal year appears twice we keep the later record.

We then apply the sample rules of \citet{belo2022}.
First, we exclude utilities, financial firms and real estate firms,
whose balance sheets and regulated returns the model of \cref{sec:framework} does not describe.
We do this by excluding NAICS sectors 22 (utilities),
52 (finance and insurance) and 53 (real estate) instead of SIC codes, and, for firms without a NAICS code,
the TRBC economic sectors Utilities, Financials and Real Estate.\footnote{\citet{belo2022} exclude SIC codes 4900--4999 and 6000--6999. However, our dataset does not reliably cover SIC codes.}
Second, we keep only firms that report a positive R\&D flow in at least one year of the panel.
The reason is that Worldscope may leave R\&D blank or fill it with zeros both for firms that have none and for firms that do not break it out.
These two rules remove firm-years from the estimation sample, not from the panel.
The firms they exclude therefore still count in the sector totals from which data workers are allocated to firms (\cref{app:data:staffing}).
The remaining sample rules are listed below in \cref{app:data:sample}.

\subsection{Variables and industry matching}\label{app:data:variables}

\paragraph{Variables.}
The model needs, for each firm and year:
\begin{itemize}
  \item enterprise value $V$: the market value of equity at fiscal year end plus net debt.
  The market value of equity is Worldscope's market capitalisation at fiscal period end,
  which covers every class of common share\footnote{With this field, a few subsidiaries in the universe report their parent's market value.}
  \item net property, plant and equipment, excluding right-of-use assets,
    and reported depreciation and depletion,
    from which physical capital $K^p$ and investment $I^p$ are built as described in \cref{app:data:capital};
  \item headcount, from which data workers and other labour are built (\cref{app:data:staffing});
  \item sales, R\&D expense and selling, general and administrative expenses (SG\&A, which includes R\&D),
    from which the R\&D and organisation stocks are built (\cref{app:data:capital});
  \item the firm's NAICS industry, which links it to the national tables of \cref{app:data:wages,app:data:staffing}.
\end{itemize}
All money values are deflated by the GDP deflator (BEA NIPA Table 1.1.9;
\citealp{bea_nipa}) and stated in US dollars of \baseYear.
The capital stocks are in addition repriced to current cost:
physical capital with BEA's price index for private investment in structures and equipment (NIPA Tables 5.3.4 and 5.3.5),
and the R\&D stock with BEA's R\&D price index (Table 5.3.4), each relative to the GDP deflator.

\subsection{Cleaning, interpolation and gaps}\label{app:data:cleaning}

\paragraph{Cleaning.}
Before the sample rules of \cref{app:data:sample} are applied, a cleaning step repairs implausible values in the firm series.
Non-positive net PPE is set to missing,
and the \cleanEvRowsDropped\ firm-years with non-positive enterprise value are dropped.

The step then looks for one-year reversals.
A reversal is a value whose two neighbouring years agree with each other to within a factor of \cleanNeighbourAgreement\ and share its sign,
but which differs from their geometric mean by a ratio $r$.
If $\log_{10} r$ lies within \cleanPowTenTol\ of a non-zero integer $k$,
so that the value is off by a factor of about $10^k$ to within a factor of \cleanPowTenFactor,
the value is divided by $10^k$.
Any other reversal larger than a factor of \cleanReversalFactor\ in net PPE or headcount is set to missing.

The corrections are rare.
In net PPE, \cleanPpeReversals\ of \cleanPpePresent\ values are one-year reversals larger than a factor of \cleanReversalFactor.
Of these, \cleanPpeRescaled\ lie near a power of ten and are rescaled,
which is \cleanPpeRescaledPctTwoDp\ per cent of all values;
the rest are set to missing.
Across all series, \cleanRescaledTotal\ values are rescaled and \cleanBlankedTotal\ set to missing.
\Cref{tab:data:reversals} counts the reversals by size.

Interior gaps of up to \imputeMaxGap\ years in headcount and net PPE are filled.
Headcount is interpolated log-linearly.
Net PPE in a gap year follows its law of motion,
$\text{PPE}_t = \text{PPE}_{t-1} + \text{CAPEX}_t - \text{DEP}_t$,
where capital expenditure and depreciation are reported,
and is interpolated log-linearly otherwise.
Longer gaps split the firm's series into blocks (\cref{app:data:sample}).
Reported depreciation is not filled,
so a year missing it has no investment and leaves the estimation sample.

\subsection{One-year reversals}\label{app:data:reversals}
\Cref{tab:data:reversals} counts the one-year reversals larger than a factor of \cleanReversalFactor\ that the cleaning step of \cref{app:data:cleaning} finds,
by their size $\lvert\log_{10} r\rvert$.
The counts fall smoothly with size.

\begin{table}[htbp]
  \centering
  \caption{One-year reversals by size}
  \label{tab:data:reversals}
  \footnotesize
  \begin{filecontents*}{tables/cleaning_reversals_by_size.csv}
log10_ratio_low,log10_ratio_high,accumulated_depreciation,capital_depreciation,ebit,equity,goodwill,headcount,net_debt,number_of_shares_adjusted,operating_profit,physical_capital,physical_capital_investment,total_assets
0.45,0.5,13,198,165,210,1,9,161,1,165,17,355,33
0.5,0.55,21,363,347,377,1,23,254,4,347,36,528,39
0.55,0.6,15,308,264,276,1,11,193,0,264,19,383,27
0.6,0.65,9,254,188,185,0,17,165,4,188,16,312,29
0.65,0.7,10,244,183,120,0,7,113,2,183,21,211,16
0.7,0.75,13,147,148,97,1,8,113,1,148,16,204,9
0.75,0.8,4,133,122,94,0,11,89,0,122,9,161,10
0.8,0.85,4,122,113,66,0,1,71,0,113,12,114,3
0.85,0.9,4,94,80,43,0,3,58,1,80,11,98,6
0.9,0.95,2,71,81,26,0,4,44,0,81,9,70,2
0.95,1.0,2,57,53,18,0,6,36,1,53,10,71,2
1.0,1.05,3,63,62,27,0,5,38,1,62,3,55,4
1.05,1.1,1,46,39,11,0,4,21,1,39,1,48,2
1.1,1.15,0,41,42,8,0,3,24,0,42,5,41,2
1.15,1.2,2,42,26,7,1,2,27,0,26,3,22,1
1.2,1.25,3,50,34,8,0,1,18,1,34,3,31,1
1.25,1.3,1,20,32,7,0,2,15,0,32,4,17,1
1.3,1.35,0,29,26,8,0,1,7,0,26,1,24,2
1.35,1.4,2,21,24,1,0,0,15,0,24,3,18,0
1.4,1.45,4,19,17,5,0,0,9,0,17,0,14,2
1.45,1.5,1,15,15,4,0,0,16,0,15,2,9,0
1.5,1.55,0,22,8,1,0,0,12,0,8,2,10,0
1.55,1.6,0,18,10,3,0,0,6,1,10,2,7,2
1.6,1.65,0,19,9,2,0,0,6,0,9,3,2,0
1.65,1.7,1,19,10,1,0,2,9,0,10,2,5,0
1.7,1.75,1,15,7,1,0,0,3,0,7,1,4,1
1.75,1.8,0,9,4,2,0,0,4,0,4,1,4,0
1.8,1.85,0,10,5,1,0,0,6,1,5,1,5,0
1.85,1.9,1,6,1,1,0,0,3,0,1,2,5,0
1.9,1.95,0,10,6,1,0,0,3,0,6,0,5,0
1.95,2.0,0,7,5,1,0,2,1,0,5,0,1,0
2.0,2.05,0,3,4,0,0,0,2,0,4,1,2,0
2.05,2.1,0,2,1,0,0,0,1,0,1,2,1,0
2.1,2.15,0,2,0,1,0,0,2,0,0,0,0,0
2.15,2.2,0,1,1,1,0,0,1,0,1,0,1,1
2.2,2.25,0,4,2,0,0,0,0,0,2,0,2,0
2.25,2.3,0,3,2,0,0,0,0,0,2,1,1,0
2.3,2.35,1,1,1,1,0,0,1,0,1,1,2,1
2.35,2.4,0,0,2,0,0,0,2,0,2,1,0,0
2.4,2.45,0,5,0,0,0,0,2,0,0,0,1,0
2.45,2.5,0,4,2,0,0,0,1,0,2,0,1,0
2.5,2.55,1,0,0,0,0,0,1,0,0,0,1,0
2.55,2.6,1,2,0,0,0,0,0,0,0,1,1,0
2.6,2.65,0,1,0,0,0,0,3,0,0,0,0,0
2.65,2.7,0,5,1,0,0,0,0,0,1,0,0,0
2.7,2.75,0,0,2,0,0,0,0,0,2,0,0,0
2.75,2.8,0,1,1,0,0,0,1,0,1,0,0,0
2.8,2.85,0,0,0,0,0,0,0,0,0,0,1,0
2.85,2.9,0,0,1,1,1,0,1,0,1,0,0,0
2.9,2.95,1,1,0,0,0,1,0,0,0,0,0,0
2.95,3.0,2,1,1,0,0,0,0,0,1,0,0,0
3.0,3.05,1,0,0,0,0,0,0,0,0,0,1,0
3.05,3.1,0,1,0,0,0,0,0,0,0,0,0,0
3.1,3.15,0,1,0,0,0,0,0,0,0,0,0,0
3.15,3.2,0,0,0,0,0,0,0,0,0,1,0,0
3.2,3.25,0,0,0,0,0,0,1,0,0,0,0,0
3.25,3.3,0,0,0,0,0,0,0,0,0,0,0,0
3.3,3.35,0,1,0,0,0,0,0,0,0,0,0,0
3.35,3.4,0,0,0,1,0,0,0,0,0,0,0,0
3.4,3.45,0,0,0,0,0,0,0,0,0,0,0,0
3.45,3.5,0,0,0,0,0,0,0,0,0,1,0,0
3.5,3.55,0,0,0,0,0,0,0,0,0,0,0,0
3.55,3.6,0,0,0,0,0,0,0,0,0,0,0,0
3.6,3.65,0,0,0,0,0,0,0,0,0,0,0,0
3.65,3.7,0,0,0,0,0,0,0,0,0,0,0,0
3.7,3.75,0,0,0,0,0,0,0,0,0,0,0,0
3.75,3.8,0,0,0,0,0,0,0,0,0,0,0,0
3.8,3.85,0,0,0,0,0,0,0,0,0,0,0,0
3.85,3.9,0,0,0,0,0,0,0,0,0,0,0,0
3.9,3.95,0,0,0,0,0,0,0,0,0,0,0,0
3.95,4.0,0,0,0,0,0,0,0,0,0,0,0,0
4.0,4.05,0,0,0,0,0,0,0,0,0,0,0,0
4.05,4.1,0,0,0,0,0,0,0,0,0,0,0,0
4.1,4.15,0,0,0,0,0,0,0,0,0,0,0,0
4.15,4.2,0,0,1,0,0,0,0,0,1,0,0,0
\end{filecontents*}
\pgfplotstabletypeset[exported,
    skip rows between index={32}{1000},
    columns={log10_ratio_low,log10_ratio_high,physical_capital,headcount,net_debt,equity},
    columns/log10_ratio_low/.style={column name={$\lvert\log_{10} r\rvert$ from}},
    columns/log10_ratio_high/.style={column name={to}},
    columns/physical_capital/.style={column name={Net $PPE$}, precision=0},
    columns/headcount/.style={column name={Headcount}, precision=0},
    columns/net_debt/.style={column name={Net debt}, precision=0},
    columns/equity/.style={column name={Market cap.}, precision=0},
  ]{tables/cleaning_reversals_by_size.csv}
  \floatnote{\emph{Notes:} Counts of firm-year values whose two neighbouring years agree with each other to within a factor of \cleanNeighbourAgreement\ and share its sign,
  and which differ from their geometric mean by a ratio $r$ of more than a factor of \cleanReversalFactor.
  Raw panel before the sample rules.
  Values within \cleanPowTenTol\ of a power of ten in $\log_{10} r$ are rescaled by the cleaning step; the rest are set to missing in net $PPE$ and headcount.
  Market cap.: market capitalisation at fiscal period end.
  Larger reversals are few and not shown.}
\end{table}

\subsection{Capital stocks}\label{app:data:capital}

\paragraph{Physical capital.}
Physical capital is built by perpetual inventory at current cost.
Investment comes from the book law of motion of net property, plant and equipment, PPE,
with reported depreciation DEP (\cref{eq:data:investment}),
differenced in nominal dollars and then deflated.
Because the law of motion counts every addition to the stock, capital bought through acquisitions counts as investment;
the capital expenditure line item would leave it out.
The depreciation rate is $\delta^p_t = \text{DEP}_t/K^p_{t-1}$, clipped to $[0,1]$,
and the stock follows \cref{eq:data:kp},
where $p_t$ is the structures-and-equipment price index relative to the GDP deflator.
The stock starts at net PPE in a firm's first year, and restarts there after a gap in the series,
after a year with depreciation missing, and wherever \cref{eq:data:kp} would make it non-positive.

\paragraph{R\&D and organisation capital.}
Both stocks are built by perpetual inventory.
R\&D uses the industry depreciation rates of \citet{li2012} and the BEA R\&D price index.
Gaps in a firm's R\&D series are interpolated, and the stock is seeded from the sector's R\&D growth.
Organisation capital is built from a fixed fraction, \orgShareOfSga,
of SG\&A net of R\&D and of the data-worker wage bill, which the data terms already price.
Worldscope's SG\&A includes R\&D, which is why R\&D is netted out.
The net flow is floored at zero,
gaps in SG\&A are filled as for R\&D,
and a firm that never reports SG\&A has no organisation capital.
The fraction is set so that the median stock relative to sales matches the brand capital of \citet{belo2022}.
It is smaller than the conventional 0.3 of SG\&A \citep{peterstaylor2017}, because at that fraction, organisation
capital becomes the largest intangible and moves with headcount.
Since SG\&A is largely wages, it would partly price labour a second time.
Organisation capital depreciates at \orgDepreciation\ a year.
The R\&D and organisation investment rates are capped at \intangibleRateCap\
to keep the adjustment terms finite after a restart from a near-zero stock.

\subsection{Data-producing labour}\label{app:data:staffing}

\paragraph{Data workers.}
We take the definition of data work from \citet{santiagocalderon2026},
which assigns each occupation the share of its working time spent on data.
National statistics give occupations by industry, not by firm, so we build each firm's data workers in three steps.
\begin{enumerate}
  \item \emph{Industry share.} For each NAICS industry and year,
    we weight the employment of each occupation in the BLS Occupational Employment and Wage Statistics (OEWS) by its data-time share,
    sum over occupations and divide by the industry's total employment.
  Each occupation thus counts in proportion to its time on data.
  Because the definition is BEA's,
  our labour input compares directly to the one in BEA's sum-of-costs estimates of own-account data.
  Firms with no NAICS code, or with one that OEWS does not cover, take their sector's average share.
  \item \emph{Firm headcount.} A firm's data workers are its headcount times its industry's share.
  At this step, firms in the same industry differ only in their headcount.
  \item \emph{Reallocation within sector and year.} Within each sector and year,
    data workers are reallocated between firms in proportion to a firm weight,
    keeping the sector total unchanged.
  The weight is the firm's overhead intensity, (SG\&A $-$ R\&D)/sales, relative to the sector-year median;
  we take the median of this ratio over the firm's years and clip it to $[\dmWeightClipLow,\dmWeightClipHigh]$.
  A firm's data workers are capped at \dmShareCap\ per cent of its headcount,
  the largest industry share in OEWS, and data workers above the cap are not reallocated.
  Firms excluded from the estimation sample by the rules of \cref{app:data:universe} take part in this step.
\end{enumerate}
The weights of the third step are the only firm-specific information on data staffing in our model,
constructed specifically to introduce firm-level variation.
Data workers are $L^{dw}$ of \cref{sec:framework}; other labour, $L^O$, is the rest of the firm's headcount.

\subsection{Wages, separations, taxes and prices}\label{app:data:wages}

\paragraph{Wages.}
Firms do not report what they pay their workers,
so we impute each firm's labour cost per worker, the wage $w$ of \cref{sec:framework}, from two national data sets at the industry level.

OEWS reports wages for detailed industries, but its wages exclude benefits and employer contributions.
BEA's compensation includes them, but only for broad industries.
We therefore take relative pay across industries from OEWS and the level of compensation from BEA,
and impute the wage as the product of the two:
\begin{itemize}
  \item \emph{Relative pay.} The mean annual wage of the firm's NAICS industry in OEWS,
    divided by the OEWS mean across all private industries in the same year.
  We use the most detailed industry that OEWS reports for the firm: four digits where available, otherwise three or two.
  \item \emph{Compensation level.} BEA's compensation per employee in private industries:
    compensation over full- and part-time employees (NIPA Tables 6.2D and 6.4D;
  \citealp{bea_nipa}).
  These tables start in 1998.
  For earlier years we extend the series backwards with the growth of private wages and salaries per private employee (NIPA,
  and the BLS Current Employment Statistics).
\end{itemize}
The data-worker wage is the three-digit industry wage times the ratio of the mean wage of the industry's data workers,
weighted by data time, to the mean wage of all its workers.

The BEA series also reaches further back than OEWS, whose first vintage we use is May 2003.
For earlier years, each industry's relative pay,
data-worker share and data-worker wage ratio are held at their 2003 values,
while the compensation level still follows BEA.
Wages are deflated by the GDP deflator like every other money series.

\paragraph{Separations and gross hires.}
The separation rate $q$ of \cref{sec:framework} covers the workers who leave a firm without the firm choosing it.
We measure it as the total separation rate less the layoffs-and-discharges rate,
both from the BLS Job Openings and Labor Turnover Survey (JOLTS;
\citealp{bls_jolts}), summed over months to annual rates, for twelve JOLTS industries.
It therefore counts quits and the small category of other separations, such as retirements and transfers.
For years before JOLTS begins,
each industry's two rates are predicted from a regression on the national unemployment rate.

A firm takes its industry's separation rate as given, and data workers and other workers share it.
Gross hires are the change in headcount plus separations.
Layoffs are therefore not a separate input:
a firm that cuts more staff than it loses through separations has negative gross hires,
and the same adjustment cost prices hires and cuts (\cref{eq:fw:CL}).

\paragraph{Tax and prices.}
The corporate tax rate is the top statutory rate.
Wages, JOLTS rates, tax rates and price indices are calendar-year series;
we apply each to the fiscal year that ends in that calendar year.

\subsection{Sample construction}\label{app:data:sample}

\Cref{tab:attrition} follows the sample from the panel to the estimation sample.
Its starting point is every firm-year that survives the exclusions and the cleaning of \cref{app:data:universe,app:data:cleaning}.

\paragraph{Rows removed from the panel.}
We drop firm-years still missing an input of the value equation, and firms with no data workers in any year.
We drop firm-years in which book net PPE or headcount rises more than \maxLevelJump-fold in one year,
which are acquisitions or unit errors,
and firm-years in which physical capital is below \minCapitalSharePct\ per cent of enterprise value,
where the model has no physical operations to price.
After these drops, a firm's years need no longer be consecutive.
We split each firm at every missing year into blocks of consecutive years,
and the estimation treats each block as a separate firm.
The data stock is carried across such gaps following its law of motion (\cref{sec:est:inputs}).
Blocks shorter than \minFragmentYears\ consecutive years are dropped,
so that each remaining block has at least three years left once its first two years have served as lags.
The largest losses come from missing inputs and from these short blocks.
The panel then holds \nFirmYearsPanel\ firm-years of \nFirmsPanel\ firms.

\paragraph{Rows kept in the panel but not fitted.}
The following firm-years stay in the panel,
and still count in the sector totals of \cref{app:data:staffing}, but are not fitted:
\begin{itemize}
  \item firm-years outside the sample of \citet{belo2022} (\cref{app:data:universe});
  \item firm-years before \firstFitYear;
  \item firm-years with non-positive headcount or a non-positive other-labour wage bill;
  \item firm-years with an input, or one of its lags, missing;
  \item the first two years of each block, because the value equation needs two lagged years of data-worker employment.
\end{itemize} The estimation sample has \nFirmYearsFit\ firm-years of \nFirmsFit\ firms, \yearMinFit--\yearMaxFit.

\paragraph{Winsorisation.}
Every firm-level ratio that enters the estimation or the portfolio sorts,
including the gross hire rates and the data investment rate,
is winsorised each year at the \winsorPct\ per cent tails: the upper tail always,
and the lower tail where the ratio can be negative.
Each year's bounds are taken from the estimation sample, after all the rules above, so winsorisation removes no rows.

\begin{table}[H]
  \centering
  \caption{Sample construction}
  \label{tab:attrition}
  \begin{adjustbox}{max width=\linewidth}\begin{tabular}{llrr}
\toprule
Step & Effect & Firm-years & Firms \\
\midrule
Missing a value-equation input & Rows dropped & 17618 & 782 \\
No data workers & Rows dropped & 116 & 22 \\
One-year jump in capital or headcount & Rows dropped & 526 & 0 \\
Asset-light: K below the floor share of EV & Rows dropped & 1346 & 75 \\
Block too short after splitting on gaps & Rows dropped & 14305 & 4093 \\
Panel after filters & Remaining & 97639 & 6911 \\
Flagged: an input missing & Rows flagged, kept in panel & 7867 & 14 \\
Flagged: headcount not positive & Rows flagged, kept in panel & 62 & 0 \\
Flagged: other-labour wage bill not positive & Rows flagged, kept in panel & 82 & 5 \\
Flagged: before the first fit year & Rows flagged, kept in panel & 6028 & 0 \\
Flagged: utilities, finance or real estate (Belo et al.'s sample) & Rows flagged, kept in panel & 12994 & 880 \\
Flagged: never reports positive R\&D (Belo et al.'s sample) & Rows flagged, kept in panel & 45258 & 3224 \\
Not fitted: flagged, or no two lag years in the block & Not fitted & 55879 & 3370 \\
\bottomrule
\end{tabular}\end{adjustbox}
  \floatnote{\emph{Notes:} Steps in the order applied.
  Effect: what a step does to its rows.
  \emph{Rows dropped}: the firm-years are removed from the panel.
  \emph{Remaining}: the panel after these removals.
  \emph{Rows flagged, kept in panel}: the firm-years break one of the sample rules but stay in the panel,
  where they still count in sector totals;
  a firm-year can break several rules, so these rows overlap and do not add up.
  \emph{Not fitted}: panel firm-years outside the estimation sample, because they are flagged or lack two lagged years.
  Firms: firms with no firm-year left after that step (for flags, firms with every firm-year flagged).
  Cleaning and other exclusions (foreign firms, non-dollar instruments, banks and insurers,
  unmatched sectors, firm-years after delisting) are not counted;
  \cref{app:data:cleaning} summarises the cleaning.}
\end{table}
\section{Additional empirical results}\label{app:empirical}

\subsection{Alternative decompositions of firm value}
\label{app:emp:stepwise}

\begin{figure}[H]
  \centering
  \includegraphics[width=\textwidth]{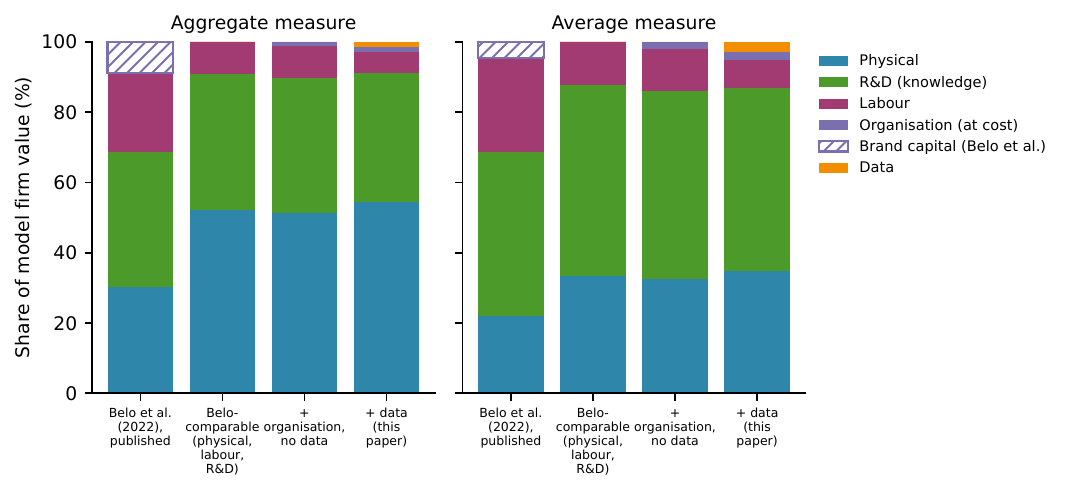}
  \caption{Decomposition of firm value with and without data}
  \label{fig:stepwise}
  \floatnote{\emph{Notes:} Published estimates of
  \citet{belo2022} and alternative specifications
  estimated on our sample, using a common labour block
  and set of portfolio moments.
  Data enters the final specification with
  $\phi=\phiHeadline$. The category labelled organisation
  is brand capital in the published estimates.}
\end{figure}

\Cref{fig:stepwise} compares the published decomposition
of \citet{belo2022} with alternative specifications
estimated on our sample.
While differences relative to their published results
reflect differences in sample composition, asset coverage
and implementation, the comparison between our own
specifications isolates the effect of introducing data
within a common empirical framework.

Introducing data reduces the aggregate contribution of
labour from \stepTwoAggLabourPct\ to
\stepThreeAggLabourPct\ per cent and that of R\&D capital
from \stepTwoAggRdPct\ to \stepThreeAggRdPct\ per cent,
while increasing the contribution of physical capital
from \stepTwoAggPhysicalPct\ to
\stepThreeAggPhysicalPct\ per cent.
The cross-sectional $R^2$ is \stepTwoXsRsq\ without data
and \stepThreeXsRsq\ with data, and the time-series
$R^2$ \stepTwoTsRsq\ and \stepThreeTsRsq.

\subsection{Sectors}\label{app:emp:sector}

\Cref{tab:emp:sector} reports the results behind
\cref{fig:sector}. The fit differs substantially across
sectors, as the ratio of predicted to observed enterprise
value shows, and sectoral shares of model value should be
read with this in mind. The ratio ranges from
\sectorConsumerNonCyclicalsPredictionOverValue\ in Consumer
Non-Cyclicals to \sectorEnergyPredictionOverValue\ in Energy.

\begin{table}[H]
  \centering
  \caption{Data valuation by sector}
  \label{tab:emp:sector}
  \begin{adjustbox}{max width=\linewidth}
  \begin{filecontents*}{tables/sector.csv}
group,n_firms,n_firm_years,dm_share_of_employment_pct,data_stock,average_cost_bn,average_cost_pct_of_value,stock_value_bn,stock_value_pct_of_value,data_bn,data_pct_of_value,rent_bn,rent_pct_of_value,premium,stock_value_over_average_cost,physical_pct_of_value,labour_pct_of_value,rd_capital_pct_of_value,org_capital_pct_of_value,prediction_over_value,data_pct_of_observed_value
Basic Materials,210,3066,1.2919789641102066,931798.8235219918,77.89668191462638,0.4182991505226214,240.4742854437751,1.291328293468403,253.56575809284612,1.361628487951633,13.09147264907103,0.07030019448323,3.255154800698064,3.087092794367434,76.65670766151878,4.748707419173358,16.014218267740613,1.2187381636156267,1.1501691980625923,1.5661031460465102
Consumer Cyclicals,340,4600,0.5126945408607783,1094580.2815004438,90.23471992470076,0.1621541902094072,305.02981511154564,0.5481466856705812,322.0676732806341,0.5787641696791396,17.037858169088427,0.0306174840085583,3.5692211772740436,3.3804040769017454,55.98270290535135,8.993630575700456,33.32620712588827,1.1186952233807876,1.2722903142932676,0.7363560473427545
Consumer Non-Cyclicals,149,2161,1.2520158649547668,1652654.7948650944,142.37929457507423,0.7126196049549844,425.74342880036625,2.130879457925137,450.00250697040167,2.25229805852782,24.259078170035416,0.1214186006026832,3.1605895247157787,2.990206055388755,62.027339523322574,8.036178893224655,23.84476484415764,3.839418680767305,0.4714181791140638,1.0617742495733262
Energy,85,1220,1.1682150895007863,444354.1753638995,43.207920862521384,0.0932070993617062,135.12159196254098,0.2914810848695288,142.37208398956713,0.3071216738470576,7.250492027026155,0.0156405889775287,3.295045934808238,3.1272412387642947,93.89846919668824,1.757162180170709,3.670877176431483,0.3663697728625008,1.6333984561904875,0.5016520679244223
Healthcare,970,10047,2.224807530072938,1951066.178667194,185.51000621084057,0.3639672841318571,640.8964780679004,1.2574273231759228,678.3027156830759,1.3308176862753271,37.406237615175435,0.0733903630994042,3.6564211793090777,3.454781179509489,26.287525424794648,5.45222129563634,65.53844631014783,1.3909892831458497,0.7866101573331448,1.0468347095827668
Industrials,561,7487,1.228325517500234,2790327.834591354,251.28316123503993,0.7152557762588179,781.4702334008933,2.2243874029087674,825.6908727694664,2.350257626694457,44.22063936857312,0.1258702237856896,3.2858981426023575,3.109918824484774,51.01310429780644,9.367125308239556,35.503566175160174,1.7659465920993809,0.679952866187653,1.598064409550287
Technology,1213,13023,3.5352472462536135,8548688.608406559,910.5221717242646,0.6972761082441328,2870.469130231968,2.1981996771948884,3041.3569663395274,2.329065249728607,170.88783610755954,0.1308655725337181,3.340233835909872,3.1525526992891706,43.049965053474835,5.054452071605015,48.539105040566255,1.0274125846252906,0.8347262142985772,1.9441318187603305
\end{filecontents*}
\pgfplotstabletypeset[exported,
    columns={group,dm_share_of_employment_pct,average_cost_pct_of_value,stock_value_pct_of_value,data_pct_of_value,data_pct_of_observed_value,stock_value_over_average_cost,premium,prediction_over_value},
    columns/group/.style={column name=Sector, string type, column type=l},
    columns/dm_share_of_employment_pct/.style={column name={Data workers}},
    columns/average_cost_pct_of_value/.style={column name={Labour cost}},
    columns/stock_value_pct_of_value/.style={column name={Stock}},
    columns/data_pct_of_value/.style={column name={Data}},
    columns/data_pct_of_observed_value/.style={column name={Data / obs.}},
    columns/stock_value_over_average_cost/.style={column name={Stock / cost}},
    columns/premium/.style={column name={Premium}},
    columns/prediction_over_value/.style={column name={Pred. / obs.}},
  ]{tables/sector.csv}
  \end{adjustbox}
  \floatnote{\emph{Notes:} $\phi=\phiHeadline$. Ratios of group sums. Data workers: per cent of employment. Labour cost, stock, data: labour-cost valuation, shadow value of installed data capital and total data-related value, per cent of model firm value. Pred./obs.: predicted over observed enterprise value. Data / obs.: total data-related value, per cent of observed enterprise value.}
\end{table}

\subsection{Firm size}\label{app:emp:size}

\begin{figure}[H]
  \centering
  \includegraphics[width=\textwidth]{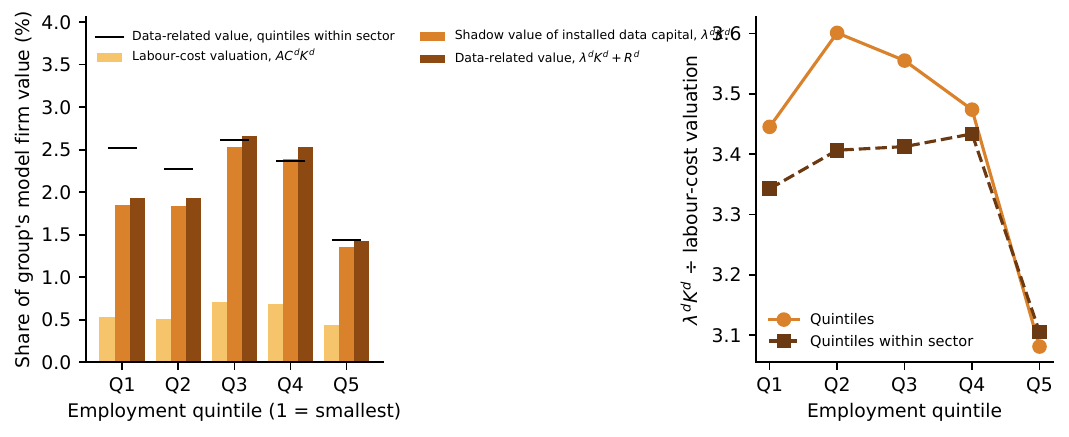}
  \caption{Data valuation by employment quintile}
  \label{fig:emp:size}
  \floatnote{\emph{Notes:} $\phi=\phiHeadline$. Shares of each group\textquotesingle s model firm value.}
\end{figure}

Firms are grouped each year into quintiles of employment,
either across the whole sample or within sectors
(\cref{fig:emp:size,tab:emp:size,tab:emp:sizewithin}).
The largest quintile has the lowest data share both across
sectors (\sizeQFiveDataPct\ per cent) and within them
(\sizeWithinSectorQFiveDataPct\ per cent). The lower share
of the largest firms is therefore not only a matter of
their sectors.

\begin{table}[H]
  \centering
  \caption{Data valuation by employment quintile}
  \label{tab:emp:size}
  \begin{adjustbox}{max width=\linewidth}
  \begin{filecontents*}{tables/size_quintile.csv}
group,n_firms,n_firm_years,dm_share_of_employment_pct,data_stock,average_cost_bn,average_cost_pct_of_value,stock_value_bn,stock_value_pct_of_value,data_bn,data_pct_of_value,rent_bn,rent_pct_of_value,premium,stock_value_over_average_cost,physical_pct_of_value,labour_pct_of_value,rd_capital_pct_of_value,org_capital_pct_of_value,prediction_over_value,data_pct_of_observed_value
1,1416,8339,5.358914930168539,162110.764799261,11.731296193295634,0.5356252859581229,40.415474443986184,1.8452820301787929,42.245077709171674,1.9288177073927864,1.8296032651854952,0.0835356772139936,3.601057974592312,3.4450988005130574,15.980155273991862,2.3815910519774204,78.7307074378292,0.9787285288087452,1.820530859478096,3.51147215861636
2,1644,8353,3.9535676261467194,406565.7679515392,33.814828605495336,0.5091178480188491,121.7625807918688,1.8332638566709485,128.0316802645325,1.927651749916693,6.26909947266369,0.0943878932457444,3.786258441769116,3.6008634617796305,33.73457701530253,3.4924952681978567,59.803407583864626,1.0418683827182909,1.4161097671466023,2.729766470714269
3,1453,8351,3.196959591937483,994772.8607470936,92.95758974464418,0.7108616450736435,330.45939358775314,2.527076151620674,348.5331771147592,2.66528928221072,18.07378352700612,0.1382131305900466,3.7493783785937738,3.554947955250666,37.54160575245769,5.6716071286999625,52.881807175082194,1.2396906615494374,1.0199368320651154,2.7184267070351074
4,1057,8353,2.5249754187661364,2447233.190057108,237.03376786586227,0.689693996569464,823.3714253596573,2.3957528673246213,869.8934174610113,2.531117287970853,46.521992101353945,0.1353644206462317,3.66991346968456,3.473646108623664,46.48386466488138,6.466633108550744,43.14878441876296,1.369600519834067,0.8978768397379522,2.2726315915293656
5,648,8364,1.6041398981664263,13423065.252558416,1326.7791139593803,0.4385839636811273,4087.6349200758937,1.3512204906348555,4329.3267909517635,1.4311148585842532,241.6918708758703,0.0798943679493975,3.2630350790133904,3.080870716963243,55.08018115055316,5.874026609352965,36.37666620922142,1.238011172288212,0.8698208744007532,1.2448135776616651
\end{filecontents*}
\pgfplotstabletypeset[exported,
    columns={group,dm_share_of_employment_pct,average_cost_pct_of_value,stock_value_pct_of_value,data_pct_of_value,stock_value_over_average_cost,premium,prediction_over_value},
    columns/group/.style={column name=Quintile, string type, column type=l},
    columns/dm_share_of_employment_pct/.style={column name={Data workers}},
    columns/average_cost_pct_of_value/.style={column name={Labour cost}},
    columns/stock_value_pct_of_value/.style={column name={Stock}},
    columns/data_pct_of_value/.style={column name={Data}},
    columns/stock_value_over_average_cost/.style={column name={Stock / cost}},
    columns/premium/.style={column name={Premium}},
    columns/prediction_over_value/.style={column name={Pred. / obs.}},
  ]{tables/size_quintile.csv}
  \end{adjustbox}
  \floatnote{\emph{Notes:} $\phi=\phiHeadline$. Ratios of group sums. Data workers: per cent of employment. Labour cost, stock, data: labour-cost valuation, shadow value of installed data capital and total data-related value, per cent of model firm value. Pred./obs.: predicted over observed enterprise value.}
\end{table}

\begin{table}[H]
  \centering
  \caption{Data valuation by employment quintile within sector}
  \label{tab:emp:sizewithin}
  \begin{adjustbox}{max width=\linewidth}
  \begin{filecontents*}{tables/size_quintile_within_sector.csv}
group,n_firms,n_firm_years,dm_share_of_employment_pct,data_stock,average_cost_bn,average_cost_pct_of_value,stock_value_bn,stock_value_pct_of_value,data_bn,data_pct_of_value,rent_bn,rent_pct_of_value,premium,stock_value_over_average_cost,physical_pct_of_value,labour_pct_of_value,rd_capital_pct_of_value,org_capital_pct_of_value,prediction_over_value,data_pct_of_observed_value
1,1411,8233,3.6377169746108784,178652.0066455641,13.72832742770766,0.7208242530357387,45.88582649332669,2.4092968922218256,47.97416816449502,2.5189480739211447,2.0883416711683247,0.1096511816993187,3.4945384583171824,3.342419295792441,39.87210622766606,3.4324117252734374,52.65852829150217,1.5180056816371943,1.4407094411621852,3.629072271895496
2,1663,8349,2.6951426308579194,501848.3197043441,42.69310190573828,0.6341546161694167,145.42697726483328,2.160142618629061,152.84391166691066,2.2703122474203323,7.416934402077376,0.1101696287912716,3.580061060083509,3.4063342969531756,46.89699411130496,4.69348643256717,44.64352512284216,1.4956820858653732,1.0250315352570407,2.327141648486126
3,1576,8350,2.377516077792798,1084338.4234061537,101.78198145118914,0.7278503362209906,347.3136487351854,2.483665108517007,366.02658302232373,2.617482659702201,18.712934287138363,0.1338175511851939,3.59618252468249,3.4123294102084674,46.30020931653754,5.985978024145335,43.46467697481425,1.6316530248006726,0.9752607294911696,2.552728048131655
4,1211,8349,2.096537960999661,2312700.4035625453,215.01825405264825,0.65138306333268,738.2484677747047,2.236473133681004,779.7333690936435,2.362148798857635,41.48490131893892,0.1256756651766308,3.626358945797793,3.4334222972247788,52.87928815685302,6.760693545294968,36.450579454947686,1.5472900440466857,0.9363293711627346,2.2117492994271784
5,692,8479,1.67155404857088,13356208.682794811,1329.0949315313949,0.4384125099565437,4126.768873991109,1.3612474603092304,4371.4521115538655,1.441958167858601,244.68323756275657,0.0807107075493707,3.2890443021380276,3.1049466641455097,53.52090250228155,5.794915759180738,38.054706983102214,1.1875165875768958,0.8729129463111861,1.2587039527629311
\end{filecontents*}
\pgfplotstabletypeset[exported,
    columns={group,dm_share_of_employment_pct,average_cost_pct_of_value,stock_value_pct_of_value,data_pct_of_value,stock_value_over_average_cost,premium,prediction_over_value},
    columns/group/.style={column name=Quintile, string type, column type=l},
    columns/dm_share_of_employment_pct/.style={column name={Data workers}},
    columns/average_cost_pct_of_value/.style={column name={Labour cost}},
    columns/stock_value_pct_of_value/.style={column name={Stock}},
    columns/data_pct_of_value/.style={column name={Data}},
    columns/stock_value_over_average_cost/.style={column name={Stock / cost}},
    columns/premium/.style={column name={Premium}},
    columns/prediction_over_value/.style={column name={Pred. / obs.}},
  ]{tables/size_quintile_within_sector.csv}
  \end{adjustbox}
  \floatnote{\emph{Notes:} $\phi=\phiHeadline$. Ratios of group sums. Data workers: per cent of employment. Labour cost, stock, data: labour-cost valuation, shadow value of installed data capital and total data-related value, per cent of model firm value. Pred./obs.: predicted over observed enterprise value.}
\end{table}

\subsection{Annual results and the balanced panel}\label{app:emp:balanced}

\begin{figure}[H]
  \centering
  \includegraphics[width=0.9\textwidth]{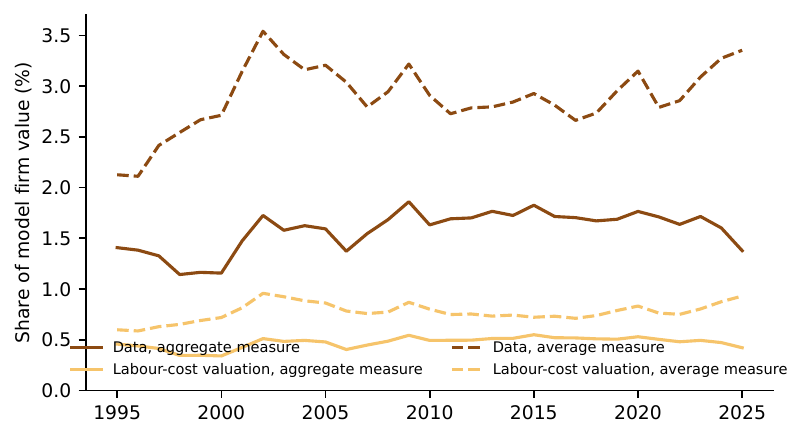}
  \caption{Data share of firm value over time}
  \label{fig:shareyear}
  \floatnote{\emph{Notes:} Per cent of model firm value, $\phi=\phiHeadline$, on both measures of \citet{belo2022}, with the corresponding shares of the labour-cost valuation.}
\end{figure}

\Cref{tab:emp:year} reports the annual results behind
\cref{fig:shareyear}.
\Cref{tab:emp:balanced} repeats them for the
\balancedFirms\ firms present in the estimation sample in every year from
\balancedFirstYear, which holds the composition of the
sample fixed. The parameters are those of the full sample;
the model is not re-estimated.

\begin{table}[H]
  \centering
  \caption{Data valuation by year}
  \label{tab:emp:year}
  \footnotesize
  \begin{adjustbox}{max width=\linewidth}
  \begin{filecontents*}{tables/by_year.csv}
year,aggregate_average_cost_pct,aggregate_stock_value_pct,aggregate_data_pct,aggregate_rent_pct,average_average_cost_pct,average_stock_value_pct,average_data_pct,average_rent_pct,stock_value_over_average_cost,premium,physical_bn,labour_bn,data_bn,rd_capital_bn,org_capital_bn,data_average_cost_bn,data_curvature_bn,data_integration_term_bn,data_dm_adjustment_bn,data_rent_bn,data_stock_value_bn,prediction_bn,value_bn,prediction_over_value,data_pct_of_observed_value
1995,0.4566932236837296,1.331198853405963,1.407349406710933,0.0761505533049698,0.5979654608710948,2.014519278481033,2.125963115284566,0.1086906611305214,2.914864474380394,3.081607814013798,3608.4550466797527,364.63593283628126,84.29225699754568,1845.038326132396,87.01194942990482,27.35333698669297,1.4396493150891037,50.938283936483856,6.807938596464381e-13,4.560986759279074,79.7312702382666,5989.433512075881,4978.36553277323,1.2030923548394865,1.69317131180181
1996,0.4383287836891923,1.3088788523028532,1.382745449165783,0.0738665968629297,0.5861964745483471,2.002279363007367,2.1112708918131604,0.1076739091881186,2.98606639811942,3.154585098263253,3979.12930939052,391.9554552969479,89.5872199563905,1926.3485907760537,91.91739616689893,28.399050006833697,1.4946868424649316,54.907712114615926,4.6356310635300595e-12,4.785770992471307,84.80144896391919,6478.937971586811,5722.404580356589,1.1322055056762657,1.5655520104943004
1997,0.4135152705364057,1.254340632754411,1.3266158465206652,0.072275213766254,0.6285910783765739,2.2753881487589225,2.4154770325673725,0.1207573947727327,3.033359883245182,3.208142337282489,4275.654208678888,509.2766021356553,93.84815367420032,2101.1284815365393,94.34497756344824,29.253114047831172,1.539637581464799,57.942470983391715,-5.291973023859628e-13,5.11293106151316,88.73522261268715,7074.25242358873,7087.2944282953395,0.998159804867914,1.3241746144977498
1998,0.3450521738077573,1.0804187429203176,1.1425063313912238,0.0620875884709061,0.651037710049051,2.4232716294585,2.542944018902844,0.1213528714275413,3.1311750075287543,3.3111118205206864,5775.814102130947,548.3921217224581,99.952159810988,2227.770035908164,96.57100355771176,30.1868874350701,1.5887835492142162,62.74475650748656,4.4065942488529745e-12,5.43173231921272,94.52042749177528,8748.499423130268,8604.865594626115,1.0166921640930515,1.161577234552157
1999,0.3462646749161941,1.1009282681213068,1.1640693416590455,0.0631410735377387,0.6891173119828089,2.545777648263732,2.668676942800284,0.1271406116245672,3.1794414731672025,3.3617906358504035,5923.5100429858185,622.1238926996687,107.2951548043142,2464.324283300124,99.99434200300584,31.91607283931073,1.6797933073321438,67.87941949928238,4.5968178885825785e-12,5.819869158384364,101.47528564592984,9217.247715792932,10783.743070116145,0.8547354713351547,0.9949713574097478
2000,0.3398509045904107,1.0924295526370107,1.156498558509891,0.0640690058728802,0.7185396899324241,2.571056116195786,2.7124194096968055,0.133777177350654,3.214437678056529,3.40295860004759,6194.334695336127,736.1028248973723,114.13043953952234,2720.6639487331713,103.387356058695,33.53859184120731,1.765189044274069,72.50393239785413,5.628340890090088e-13,6.322726256186272,107.80771328333606,9868.619264564888,11439.713245123432,0.8626631676079577,0.9976687098181796
2001,0.424054291519956,1.3969359117815143,1.4742764349698316,0.0773405231883172,0.8149753417144393,2.9874871242127905,3.145535144005992,0.1432088508802682,3.294238355127635,3.476621895949972,4898.851029940414,568.6123513794553,124.41096558353544,2738.646776501967,108.26027691466336,35.785014680044945,1.8834218252655237,80.21593139248584,1.3226212032939876e-11,6.526597685725919,117.88436789780953,8438.781400320035,9115.001096358124,0.9258124394183264,1.3649034626363734
2002,0.5109556203625558,1.636617869848738,1.724877090397786,0.0882592205490483,0.9572487087470658,3.38010722790772,3.5410748837822505,0.1560584249290009,3.2030528770531044,3.3757865099396995,3896.4001648826,474.2336601359876,125.51616085128856,2668.7239798497003,111.94370146518447,37.18130885401595,1.9569109923166297,79.95547845110809,1.516708801496055e-11,6.422462553832709,119.09369829745586,7276.81766718476,7073.119683330098,1.0287988883228905,1.7745516330948643
2003,0.4832955196767786,1.4936177113405782,1.578819496456538,0.0852017851159597,0.923395593706108,3.138520989116897,3.312166018764347,0.1564315472290371,3.0904853252922546,3.2667786730413533,4424.950988518644,467.37123535321734,124.78182910861996,2771.091894704327,115.29329783547476,38.19720942173556,2.0103794432492403,77.84032632000321,7.669561573475268e-13,6.733913923631178,118.04791518498878,7903.4892455202835,8379.927022044181,0.9431453549332132,1.4890562743609783
2004,0.493085755888374,1.5363015390711332,1.624051081178874,0.0877495421077408,0.8835916505541204,3.027352470824797,3.16113109897523,0.1552383696458322,3.1156883376264575,3.293648339633909,4459.666776552841,529.9879230015457,132.1526705342899,2893.07334875136,122.34304621310991,40.12349131024072,2.111762700538985,82.7770399293898,4.009029854121736e-12,7.140376594116405,125.0122939401735,8137.223765053146,9137.714469953846,0.8905097430883335,1.4462333110629295
2005,0.4776987927213703,1.5045963917150018,1.5925737011786276,0.0879773094636259,0.8617780018932342,3.0454545943579676,3.205950497532708,0.1560779069379558,3.149675935213416,3.3338449362745948,4745.404098645251,606.6439440981565,135.2327855135171,2882.003062926181,122.17778581396944,40.563609915412854,2.1349268376533086,85.06368924289409,-6.528536370886869e-14,7.470559517556919,127.76222599596018,8491.461676997074,9032.763590378076,0.94007349932665,1.4971363322025872
2006,0.4032367275127391,1.2950397248483296,1.3721708873885363,0.0771311625402066,0.7826881484371995,2.8930420188242887,3.038467296793996,0.1417895109020393,3.211611533593295,3.4028916360184147,6066.236206053786,695.6877582114997,138.45059114792824,3064.390462882536,125.12920846649943,40.68615928949288,2.1413768047101516,87.84060233754452,1.743171434943107e-12,7.782452716178921,130.6681384317493,10089.894226762248,9730.555801434371,1.0369288694973526,1.422843607016974
2007,0.4471092672988287,1.4590592780788951,1.5455453589786483,0.0864860808997533,0.7578494711878823,2.66907000597486,2.794341441389937,0.1345847066159103,3.263317011731099,3.4567508929437416,5171.498266399207,597.6428744109761,144.36357741643533,3297.410001397895,129.7090658744723,41.76279456848464,2.1980418193939286,92.3244015848748,1.3705315695060503e-11,8.07833944366826,136.28523797276708,9340.623785498989,10651.242171104344,0.8769515926357471,1.355368464047113
2008,0.4854696363321761,1.5913706145289874,1.6834701105635017,0.0920994960345143,0.7724463953546261,2.798253050337949,2.944355168768106,0.1366495883657157,3.2780023619028427,3.4677145274882024,4746.0434048179795,541.8589874857381,151.1201402444843,3403.412333667232,134.2698163464916,43.5791755770468,2.2936408198445686,96.97982407443035,1.638709784365024e-11,8.267499773146183,142.8526404713381,8976.704682561925,7562.171714555679,1.1870538016590595,1.9983695947238016
2009,0.5434804649477566,1.7624877582049694,1.8601951497629168,0.0977073915579473,0.8686277615471913,3.08538964343511,3.2178826565669656,0.1443464946044859,3.2429643232427736,3.4227451946073764,4509.758828686142,248.2291735199223,150.37780110066672,3042.0937883279694,133.52025961007126,43.934851281828045,2.312360593780424,96.23194337831868,1.824784288951739e-11,7.898645846721298,142.4791552539454,8083.979851244771,7801.443033988216,1.0362159687670138,1.9275639192072809
2010,0.4928462783634153,1.5375416438736462,1.631826989325462,0.0942853454518155,0.8009764875026748,2.766255893144072,2.9081001075960695,0.1403263770306381,3.1197184829706535,3.3110262996085456,5356.206778895328,488.4577242687225,152.87506304482343,3234.936514908707,135.8616191931861,46.171503700498384,2.4300791421314942,95.44051063837968,-1.6832316266679314e-11,8.832969563830677,144.04209348099275,9368.337700310767,8722.79205343716,1.074006767892539,1.7525932305652518
2011,0.4943122085369477,1.596512035840969,1.691854428118065,0.0953423922770962,0.7481613884970701,2.5809255527437736,2.7275087826378104,0.1338218979417255,3.229764525877852,3.4226434202901266,5505.874642803251,548.6659470421283,166.58841165020905,3482.5272985291426,142.84165402878034,48.672441500227286,2.561707447380384,105.96637599768148,9.925218741520223e-12,9.387886704909958,157.2005249452991,9846.497954053511,9019.733225385931,1.091661771807248,1.8469328026393057
2012,0.4954007178637524,1.604707393689668,1.7007776184384993,0.0960702247488314,0.7533000091983317,2.6503584834021203,2.7856679462675564,0.1343762553121473,3.2392108768219483,3.433135151221674,5783.386744975742,547.6855495796849,178.65916428112908,3843.1064416439663,151.71968213617768,52.03965367269436,2.738929140668125,113.78882938927244,3.8845624934847894e-12,10.091752078490282,168.56741220263882,10504.5575826167,9870.693889447935,1.0642167308872157,1.809995997060764
2013,0.5119317894873153,1.6691716698024257,1.765590696087523,0.0964190262850972,0.7324956500196268,2.646695407112708,2.795481015768555,0.1388464380012758,3.260535298020957,3.448878800544327,5846.644762713219,566.8546805021548,188.46365374019337,3920.0553323935073,152.23660370139876,54.64490480513512,2.876047621322902,120.6506885476672,1.2844777179111703e-11,10.292012766055256,178.17164097413806,10674.255033050476,11610.265090362902,0.919380819470749,1.6232502210188768
2014,0.5133145450663671,1.629794302839248,1.7246908635888771,0.0948965607496293,0.7428282718832238,2.727714380996345,2.8431083850545753,0.1440311352168445,3.1750401746915813,3.359910371068658,5962.248997591885,565.1817846743244,188.79655519235632,4080.715380611344,149.74687008579525,56.19094985926883,2.957418413645728,119.26015498434212,2.1393670001778268e-12,10.38803193509753,178.4085232572588,10946.689588155705,12198.593190788466,0.8973731164690275,1.547691215204409
2015,0.5490389853029061,1.7251015823294171,1.8257795707814155,0.1006779884519979,0.7213937533795148,2.7565453889406735,2.926927226585206,0.1414739090507827,3.142038413497495,3.3254097061507,5304.45191026758,641.4807909465545,190.43393170487855,4148.540248365862,145.373682286922,57.26630657048083,3.014016135288465,119.65261233780244,3.0113304969840592e-12,10.500996661303796,179.93293504357473,10430.280563571798,12249.937125842704,0.851455844746164,1.554570686759979
2016,0.519525624475162,1.6224355735600835,1.7145942565133805,0.0921586829532968,0.7314248209779306,2.682109644465151,2.8123228935586924,0.1362230630600545,3.1229173252024074,3.30030738762021,5837.173810477467,573.666279380514,188.48022765603488,4249.291182806586,144.08994726902105,57.10990084228017,3.005784254856851,118.2338136838015,9.773244831957224e-12,10.130728875086598,178.3494987809483,10992.701447589625,12735.074189360204,0.8631831494765626,1.480008870411645
2017,0.5173820985958709,1.6107478439398513,1.703422611283522,0.0926747673436709,0.7108282242320808,2.541011612628316,2.6623254064721857,0.1264915438885962,3.1132655117200185,3.292387997007357,5979.825698195489,747.0726522526151,200.30257075005252,4683.97790210032,147.6512769504196,60.83808194299068,3.2020043127889832,125.36501605652212,7.516890077090128e-12,10.897468437743216,189.40510231230928,11758.830100248895,14912.064895744115,0.7885447241853709,1.3432249131856893
2018,0.5084798309705232,1.5780890754893688,1.6714207347811834,0.0933316592918144,0.7381455147185428,2.615283838467087,2.7345889356648603,0.1365191076688963,3.103543109030123,3.287093475450114,7023.5271383210065,1068.2558343055316,246.4666626543808,6224.44982819924,183.23838003040015,74.9801198217009,3.946322095878995,153.77759226932477,-1.1901773132794144e-11,13.762628467488012,232.70403418689276,14745.93784351056,14939.021786061678,0.9870751950618836,1.649817947814613
2019,0.5051091012607587,1.5946438499023452,1.687410512074156,0.0927666621718106,0.7880517233446309,2.822927668552462,2.954303947218464,0.1439956398124069,3.1570285427882685,3.340685225948924,7807.557467237007,971.5245125867737,265.02821579006144,6473.6924394324105,188.40601386694004,79.333489348665,4.175446807824473,166.9491541162142,2.0785150947566852e-11,14.570125517337011,250.4580902727245,15706.208648913193,17495.597697868532,0.8977234685058323,1.5148280176924136
2020,0.5291158431275479,1.6650402468474317,1.7647114441409657,0.0996711972935338,0.8316367281428076,2.9725959031086258,3.148184891747588,0.1481905367025792,3.1468349860884044,3.33520809679397,7408.686033757271,1028.6854911741138,284.97457430349,7235.016550563952,191.14566580351385,85.4443159266215,4.497069259295869,178.93777753435424,1.1605390315984936e-11,16.09541158320673,268.87916272028326,16148.50831560234,21814.164712248003,0.7402762621726897,1.3063739916820434
2021,0.5033769956323962,1.6153513130229795,1.7104887353527467,0.0951374223297669,0.7626371138549517,2.646501625289613,2.790106245925789,0.1374694445219354,3.209028873068786,3.3980272245136014,7919.769271681938,1423.688022078588,304.7238926147687,7967.722690715127,199.1150889319915,89.6767072425052,4.719826696973959,193.3786088434532,3.498994253519447e-12,16.948749831832828,287.7751427829359,17815.018966022413,26147.494612243376,0.681327952456319,1.1654037877574857
2022,0.4795632349142152,1.5436750235994752,1.6368476517679431,0.093172628168468,0.7500063249190215,2.703558974146651,2.856902123380559,0.1431337898992161,3.218918614300383,3.4132050428359957,8202.274593286576,1311.8002005047977,302.2320518194346,8442.54591671513,205.42224170371523,88.54787451278146,4.66041444804113,191.82011256507985,2.419968979593241e-11,17.203650293507938,285.0284015259267,18464.275004029656,20481.43862413309,0.9015126008909048,1.475638783807488
2023,0.4933768556735891,1.620127196487714,1.7148557088954863,0.0947285124077722,0.8030006152909313,2.9484874736740987,3.0900140884574943,0.1451386793203199,3.283751918755521,3.475752235183909,9496.15544779012,986.5523809058976,349.6054624441763,9337.088243891789,217.47186957371,100.58411497379872,5.29390078809467,224.41526477959744,4.6682516689174315e-11,19.312181902638716,330.2932805415375,20386.873404605692,24266.93790696558,0.8401090192246234,1.4406657477119331
2024,0.4715205858753556,1.5161047023778715,1.6015123817124717,0.0854076793346002,0.874414720027945,3.12399066932431,3.274542021255077,0.1570011393649248,3.21535209234459,3.396484543170771,10722.875639282403,842.8579734592544,349.70399940887347,9701.294475192162,219.1277787509167,102.96057437152623,5.418977598501381,222.67494626441837,4.1614203997627816e-11,18.64950117438589,331.0544982344876,21835.859866093608,28759.69428289503,0.7592521551621845,1.2159517273341172
2025,0.4207343989421818,1.3022484916271175,1.3779658763449432,0.0757173847178255,0.9302178121439708,3.2153523565910467,3.3536425219890176,0.1555723071794019,3.095179512065699,3.2751443186234597,13268.421998130869,802.8243874772012,345.18380016264956,10414.52359701335,219.28919407760668,105.39498922225508,5.547104695908163,215.27431739693833,7.540522872124217e-12,18.967388847540423,326.21641131510916,25050.24297686168,32456.662918183218,0.7718058704928585,1.0635221527018632
\end{filecontents*}
\pgfplotstabletypeset[exported,
    columns={year,aggregate_average_cost_pct,aggregate_data_pct,average_average_cost_pct,average_data_pct,stock_value_over_average_cost,premium,predicted},
    columns/year/.style={column name=Year, int detect, /pgf/number format/1000 sep={}},
    columns/aggregate_average_cost_pct/.style={column name={Agg.\ cost}},
    columns/aggregate_data_pct/.style={column name={Agg.\ data}},
    columns/average_average_cost_pct/.style={column name={Avg.\ cost}},
    columns/average_data_pct/.style={column name={Avg.\ data}},
    columns/stock_value_over_average_cost/.style={column name={Stock / cost}},
    columns/premium/.style={column name={Premium}},
    columns/predicted/.style={column name={Pred. / obs.}},
    create on use/predicted/.style={create col/expr={\thisrow{prediction_bn}/\thisrow{value_bn}}},
  ]{tables/by_year.csv}
  \end{adjustbox}
  \floatnote{\emph{Notes:} $\phi=\phiHeadline$. All firms in the estimation sample. Cost and data: labour-cost valuation and total data-related value, per cent of model value, on the aggregate and average measures. Pred./obs.: predicted over observed enterprise value.}
\end{table}

\begin{table}[H]
  \centering
  \caption{Data valuation by year, balanced panel}
  \label{tab:emp:balanced}
  \footnotesize
  \begin{adjustbox}{max width=\linewidth}
  \begin{filecontents*}{tables/by_year_balanced.csv}
year,aggregate_average_cost_pct,aggregate_stock_value_pct,aggregate_data_pct,aggregate_rent_pct,average_average_cost_pct,average_stock_value_pct,average_data_pct,average_rent_pct,stock_value_over_average_cost,premium,physical_bn,labour_bn,data_bn,rd_capital_bn,org_capital_bn,data_average_cost_bn,data_curvature_bn,data_integration_term_bn,data_dm_adjustment_bn,data_rent_bn,data_stock_value_bn,prediction_bn,value_bn,prediction_over_value,data_pct_of_observed_value,n_firms
2005,0.4508532105404864,1.380167960377784,1.4621182859934545,0.0819503256156704,0.5907157468683056,2.134349261262211,2.252027971479405,0.1137832570217839,3.061235737288479,3.243002937121497,3186.2412377620058,399.6655284546528,83.44254573716918,1951.680377902764,85.93304609422248,25.73002471938343,1.3542118273359702,51.681434645573695,-5.666956312773868e-13,4.676874544876665,78.76567119229253,5706.962735950814,6638.714892990076,0.8596487163467265,1.2569081077013489,448
2006,0.35461045494769,1.0953773619811873,1.162780333206776,0.0674029712255883,0.5531725322659967,1.9896919587631257,2.1013450142555024,0.1054806597243454,3.088959580006661,3.279035676989,4793.189339143892,492.69961909122406,88.14371853101242,2116.87088232716,89.52380227471076,26.880987953126233,1.4147888396382229,54.73850846508905,-5.90510014039237e-13,5.109433273159501,83.03428525785291,7580.427361367999,7395.168908495641,1.0250512807975936,1.1919094698398582,448
2007,0.4369030022920436,1.3874152203994117,1.4708717477368585,0.0834565273374473,0.5481110536136117,2.0068735659310817,2.0959524288766027,0.1102861166981183,3.175568062294996,3.366586496363026,3670.144031159547,402.5537865847314,95.7949573379528,2249.8100444034276,94.49868651557472,28.454625313040825,1.497611858581096,60.407362197030515,1.0753852000343251e-11,5.4353579692896,90.3595993686632,6512.801506001233,8087.735278839619,0.8052688770663685,1.1844472406087072,448
2008,0.4619021143850966,1.468413513167245,1.5553967598562752,0.08698324668903,0.5997962153764929,2.2399171163734293,2.3559684382254424,0.1142999021042905,3.179057786133018,3.367373110917417,3543.592955169367,402.8349183374045,100.67310051439328,2326.3681557542404,99.03377833762632,29.896627786210956,1.5735067255900506,63.57297283106427,9.402621232581483e-12,5.629993171518604,95.04310734287468,6472.5029081130315,5879.191575988505,1.1009171625819607,1.712362987550146,448
2009,0.4992890915759594,1.577883063503134,1.6678469362965969,0.0899638727934627,0.7414614366891965,2.5435137521723714,2.6528209217418075,0.1244983553758379,3.1602594371182695,3.3404433712585093,3576.592212505556,191.2518937255751,103.62370610906916,2240.335162483865,101.21956663063426,31.02094380663876,1.6326812529809875,65.38060535361404,1.1893457757811039e-11,5.58947569582347,98.03423041324568,6213.022541454699,6125.391655577706,1.0143061686181647,1.6917074357965451,448
2010,0.438773102398681,1.342396062444572,1.427036870512472,0.0846408080678998,0.676131009761386,2.2524518633976904,2.368443668757939,0.121945495344761,3.0594310706512604,3.2523344359787756,4428.730284944586,365.14476300506306,105.71559804123416,2404.266551728464,104.19232263186927,32.50452870767564,1.710764668825034,65.23007168865044,-1.2393155798352804e-11,6.270232976095452,99.44536506513872,7408.049520351216,6766.2467788188405,1.094853581684529,1.5623964288764616,448
2011,0.4597904029414272,1.46411373193911,1.5519962248923926,0.0878824929532826,0.6075153851385384,2.0897486304976765,2.201307012344772,0.1116514151156105,3.184306854977188,3.3754428430079733,4360.356050365353,380.95465713612913,116.7867747791224,2558.84554099408,107.9963358542186,34.59894900043684,1.8209973158124653,73.75372416083765,1.020202711020798e-11,6.61310430202525,110.17367047709712,7524.939359128904,6918.532577993282,1.0876496242952591,1.688028110911871,448
2012,0.4787222835890108,1.513775387687447,1.6048604616735476,0.0910850739861008,0.6148546230737051,2.1608564158312036,2.268743840500321,0.1154884424898479,3.162115989960982,3.3523830343593133,4380.017411101366,370.2720070070673,122.91088215459185,2674.127023805927,111.33740659681872,36.66373469106934,1.9296702468983864,77.34157678034693,2.873804242977432e-12,6.975900436274325,115.93498171831752,7658.664730665771,7340.798133757083,1.0433013673876903,1.6743531141304522,448
2013,0.5018212910195226,1.5810662286414885,1.6728686962713877,0.0918024676298992,0.6417732443844726,2.2736926553205015,2.3970322514764217,0.1216952942539347,3.1506559345645213,3.3335945010876538,4420.600417684262,356.94758096230737,128.56463188384978,2667.0101978769026,112.1564867238702,38.566367877647664,2.029808835665667,80.91317911498712,8.678219853444014e-12,7.055276055540652,121.50935582830914,7685.279315131192,8491.799398742736,0.9050236533224096,1.5139857390282274,448
2014,0.5031954964038933,1.5444841903103237,1.633653313359229,0.0891691230489055,0.6529507568181819,2.311804157979939,2.4496839245884536,0.127559257756289,3.069352172958704,3.2465578985388337,4609.312331468186,385.37815331766234,131.8570589986703,2831.7696153875427,112.98278680832898,40.6144178294232,2.1376009383906944,81.90793285037577,3.124614037808461e-12,7.197107380477497,124.6599516181928,8071.29994598039,9005.877282245323,0.8962258415282418,1.464122315530776,448
2015,0.5622928550603747,1.6977761284741766,1.7970597030446578,0.0992835745704811,0.7193067772331788,2.5491271244936136,2.6895852461765957,0.1296275253227793,3.019380582902627,3.195949738418254,3859.2804579529834,474.52229207166585,135.27917449762845,2945.5021884842154,113.22224025113744,42.328317267148606,2.22780617195519,83.24917582426758,-8.896929567134702e-13,7.473875234257958,127.80529926337049,7527.806353257631,9063.6552369374,0.830548620448329,1.492545457227024,448
2016,0.5673669261658433,1.7069822706367417,1.802167647657173,0.095185377020432,0.72250693652557,2.4218856850917536,2.575380105535581,0.131690975396272,3.008603765771473,3.1763706422506437,4021.853660986818,394.5521652341062,137.55414947377554,2965.579691189555,113.1658504185672,43.305446676811755,2.2792340356216716,84.70424923782966,8.45535664806851e-12,7.26521952350401,130.28892995027155,7632.705517302822,9489.342204885152,0.8043450591731715,1.4495646431947842,448
2017,0.504232738902298,1.4910381511474695,1.577043818870761,0.0860056677232912,0.6550264612105217,2.2593105148399903,2.3689983266629575,0.1223225926282592,2.957043516042656,3.127610916942731,4680.909864151879,562.1065763344923,138.58820015232834,3292.598148429175,113.64435214625624,44.31120233069131,2.332168543720596,84.38678266561129,1.748429756046496e-12,7.558046612303379,131.03015354002497,8787.847141214132,10927.494844358876,0.8041959540022753,1.268252258420163,448
2018,0.5323505027682806,1.5827182881248325,1.6760626651265902,0.093344377001758,0.7214637709004205,2.536649888960512,2.6769248852072356,0.1337074656972894,2.973075595673386,3.148419427446545,5018.643003659981,775.1471869438965,173.13385953259996,4222.5489898383075,140.32328178287403,54.99072265381626,2.894248560727172,105.60660429596903,-7.762252102410485e-12,9.642284022095206,163.49157551050473,10329.79632175766,11338.109434892252,0.9110686734040884,1.5270081888590032,448
2019,0.4995436719054349,1.510493804278752,1.5985424637424113,0.0880486594636591,0.7346974614074212,2.584995830834649,2.7256922480959176,0.135849717690703,3.023747250199764,3.200005432247813,6005.388955160475,681.4364390361477,182.3905339942756,4397.727995869099,142.85832587672945,56.996945116482856,2.999839216656993,112.34757173259814,1.3891558791046784e-11,10.046177928523711,172.3443560657519,11409.802249936727,12961.817096629313,0.8802625561584121,1.4071370752616603,448
2020,0.5285809212852397,1.601856065914482,1.697486098737006,0.0956300328225241,0.845015561858699,2.9668494926216167,3.111147724338726,0.150609088984791,3.0304840780472806,3.2114025126173376,5620.266301257285,764.9170361548985,196.1596189820723,4830.535450384248,144.0111600357684,61.08222753497177,3.214854080787988,120.81163638062498,8.42916271984801e-12,11.05090098567913,185.10871799639315,11555.889566814272,15392.444357635864,0.750750777350164,1.2743890081679043,448
2021,0.5028247429112698,1.550014627023525,1.6406002866308274,0.0905856596073019,0.8044160016880223,2.764606309067645,2.9061141831745885,0.1432033491962239,3.0826140695646846,3.262767613884772,6014.375647796721,1017.832320664888,204.92708296415876,5106.631381316103,147.21535204139883,62.80774704643,3.305670897180527,127.4986267793711,3.257148951318685e-12,11.31503824117386,193.6120447229849,12490.98178478327,17963.17219774386,0.6953661439794088,1.1408178951259913,448
2022,0.4998761924850458,1.538018217617094,1.630327547189994,0.0923093295729003,0.7589579769774982,2.504094227140196,2.643390568785506,0.1377475476421251,3.0767982967364564,3.2614626815594283,5765.132785011181,925.890987502601,201.72670050485593,5331.224414254328,149.4098876177449,61.85160469424804,3.2553476154867393,125.19795966392944,1.477322843452757e-11,11.421788531176938,190.304911973679,12373.38477489071,15294.854769530391,0.8089900140497129,1.3189187053068676,448
2023,0.4864948331141805,1.515610311482575,1.6054300988355603,0.0898197873529851,0.7767913721590622,2.7053486187751346,2.849170033149941,0.1450491980937049,3.115367745595071,3.299994140860207,6552.783850393781,703.2032964365306,213.72667385418137,5691.610071813362,151.412302569134,64.76577373512227,3.408724933427488,133.59470384433322,2.5327412329217138e-11,11.95747134127306,201.7692025129083,13312.736195066987,16929.3036500047,0.7863723440900827,1.2624658300940923,448
2024,0.4579264877174121,1.4197585854037391,1.4990691735780888,0.0793105881743494,0.9041565173346996,3.0703429707980954,3.194459313462046,0.1534513341739868,3.1004072126962803,3.273602234826759,7788.953068339458,589.0085319731098,219.53501864619977,5894.401600479865,152.85750735664135,67.06221553450818,3.5295902912899044,137.3283709167513,3.2313655641484717e-11,11.61484190361806,207.9201767425817,14644.755726795276,19515.59223023902,0.7504130827299988,1.1249211197702451,448
2025,0.4117067893288325,1.227447928982054,1.299119667084562,0.0716717381025083,0.899278464458199,2.976135873014809,3.1560747821311423,0.1500868351105715,2.981364312653305,3.155448733800083,9489.719752925748,581.0290038423644,218.5858293510831,6381.875484704289,154.47850039379378,69.27250219902696,3.6459211683698407,133.60814253697868,1.0881533311204617e-12,12.059263446706522,206.52656590437655,16825.68857121728,21240.249975511375,0.7921605720561765,1.029111378647136,448
\end{filecontents*}
\pgfplotstabletypeset[exported,
    columns={year,aggregate_average_cost_pct,aggregate_data_pct,average_average_cost_pct,average_data_pct,stock_value_over_average_cost,premium,predicted},
    columns/year/.style={column name=Year, int detect, /pgf/number format/1000 sep={}},
    columns/aggregate_average_cost_pct/.style={column name={Agg.\ cost}},
    columns/aggregate_data_pct/.style={column name={Agg.\ data}},
    columns/average_average_cost_pct/.style={column name={Avg.\ cost}},
    columns/average_data_pct/.style={column name={Avg.\ data}},
    columns/stock_value_over_average_cost/.style={column name={Stock / cost}},
    columns/premium/.style={column name={Premium}},
    columns/predicted/.style={column name={Pred. / obs.}},
    create on use/predicted/.style={create col/expr={\thisrow{prediction_bn}/\thisrow{value_bn}}},
  ]{tables/by_year_balanced.csv}
  \end{adjustbox}
  \floatnote{\emph{Notes:} $\phi=\phiHeadline$. Balanced panel. Cost and data: labour-cost valuation and total data-related value, per cent of model value, on the aggregate and average measures. Pred./obs.: predicted over observed enterprise value.}
\end{table}

\begin{figure}[H]
  \centering
  \includegraphics[width=0.95\textwidth]{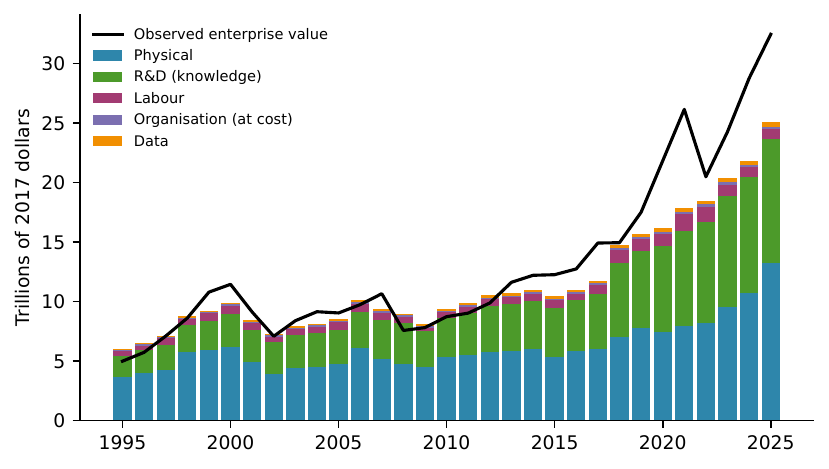}
  \caption{Decomposition of aggregate firm value over time}
  \label{fig:valueyear}
  \floatnote{\emph{Notes:} Aggregate predicted firm
  value decomposed into physical capital, labour, data,
  R\&D capital and organisation capital.
  The solid line denotes observed enterprise value.
  Values are expressed in trillions of constant
  \baseYear\ dollars. $\phi=\phiHeadline$.}
\end{figure}

\subsection{Quantity, price and composition}\label{app:emp:changes}

\begin{figure}[H]
  \centering
  \includegraphics[width=\textwidth]{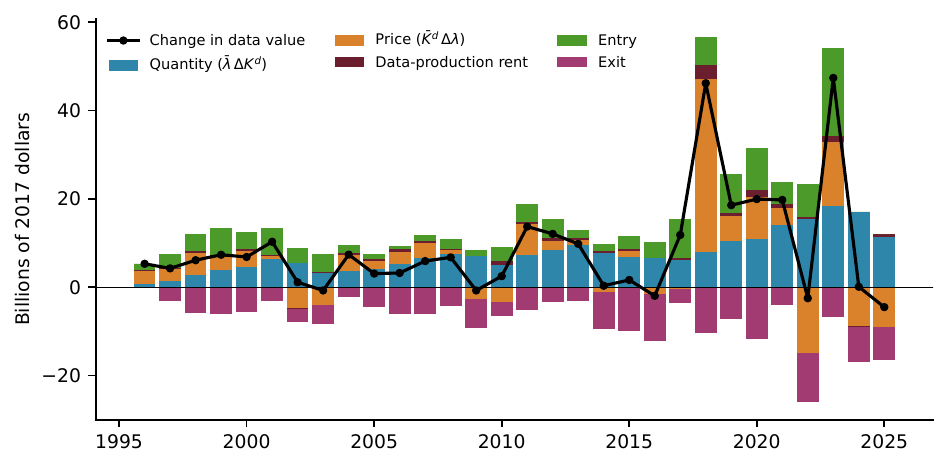}
  \caption{Decomposition of changes in data-related value}
  \label{fig:emp:changes}
  \floatnote{\emph{Notes:} $\phi=\phiHeadline$. Yearly changes in aggregate data-related value.}
\end{figure}

\begin{figure}[H]
  \centering
  \includegraphics[width=\textwidth]{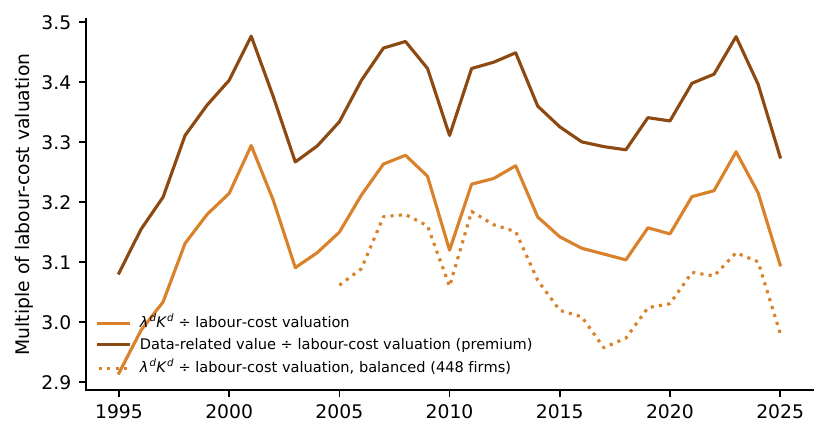}
  \caption{Valuation of data relative to labour cost over time}
  \label{fig:emp:premium}
  \floatnote{\emph{Notes:} $\phi=\phiHeadline$.}
\end{figure}

We split the yearly change in aggregate
data-related value into the
change in the stock of continuing firms valued at mean
shadow prices (quantity), the change in shadow prices valued
at the mean stock (price), the change in the data-production rent,
and the contributions of entering and exiting firms
(\cref{fig:emp:changes}). Cumulated over the sample, quantity
accounts for \valueChangeQuantityPct\ per cent of the total
change, price for \valueChangePricePct\ per cent, rent for
\valueChangeRentPct\ per cent, entry for \valueChangeEntryPct\
per cent and exit for $\valueChangeExitPct$ per cent.
Exits remove more data-related value than entries add, so
the three terms for continuing firms (quantity, price and
rent) together exceed 100 per cent of the net change.
No firm enters the estimation sample in the last two years. A block
needs at least \minFragmentYears\ years and its first two
years serve only as lags, so the last block that can enter
does so two years before the sample ends.
\Cref{fig:emp:premium} shows the
valuation premium and the ratio of shadow value to
labour-cost valuation over time; the levels are in
\cref{fig:valueyear}.

\subsection{BEA comparison by industry}\label{app:emp:bea}

\begin{figure}[H]
  \centering
  \includegraphics[width=\textwidth]{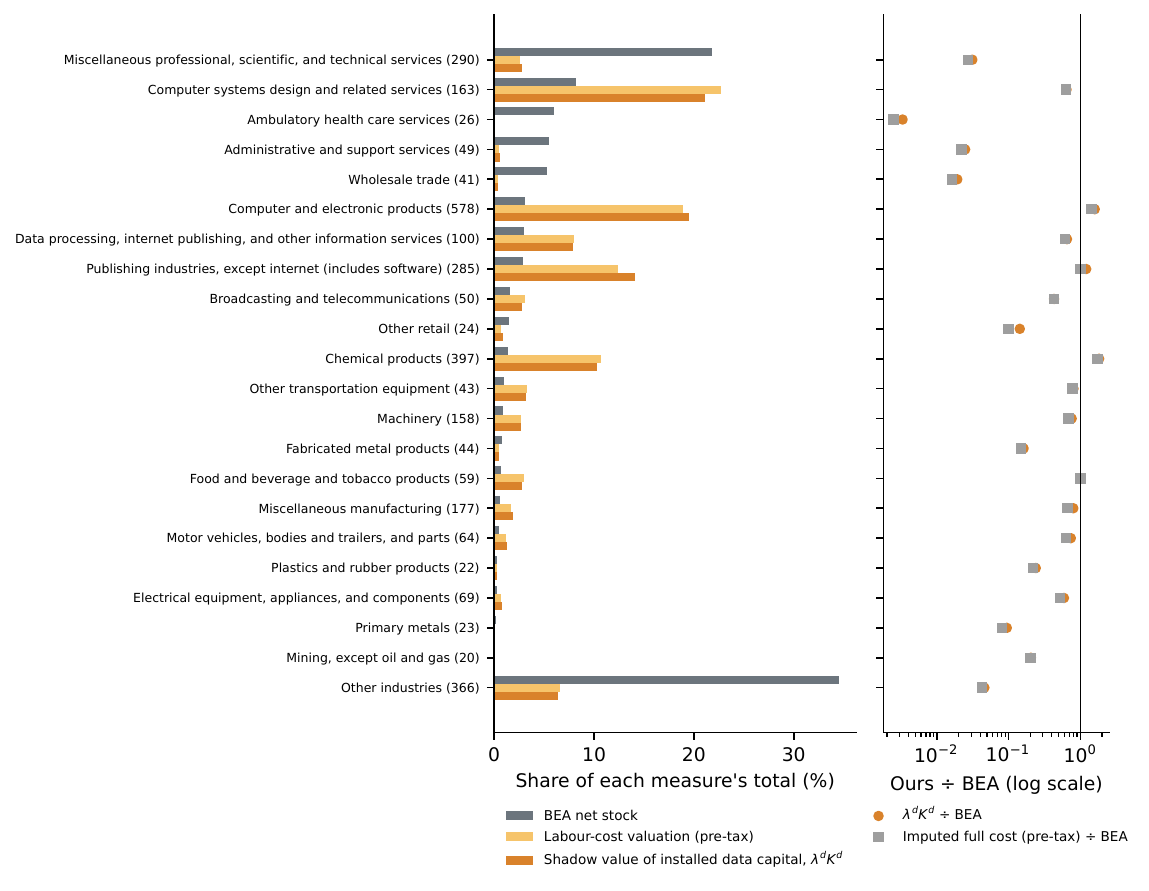}
  \caption{Comparison with BEA by industry}
  \label{fig:beaindustry}
  \floatnote{\emph{Notes:} Means over \beaFirstYear--\beaLastYear. Left: each industry\textquotesingle s share of each measure\textquotesingle s total; number of our firms in brackets. Right: ours over BEA\textquotesingle s net stock, log scale. Cost objects before tax; $\lambda^dK^d$ after tax. $\phi=\phiHeadline$.}
\end{figure}

\Cref{fig:beaindustry} compares the industry distribution of
our measures with that of BEA's net stock.

The industries with at least twenty of our firms hold
\beaStockShareInOurIndustriesPct\ per cent of BEA's stock but
\beaOurAverageCostShareInOurIndustriesPct\ per cent of ours at
labour cost. Ours is concentrated in computer systems design,
computer and electronic products, publishing including
software, data processing and chemicals; BEA places much more
in professional services, health care, administrative
services and wholesale trade. In computer and electronic
products, publishing and chemicals the shadow value of our
firms' stock exceeds BEA's industry total. Valuation is one
possible reason; another is that a listed firm's whole
workforce is assigned to one industry.
\section{Robustness and diagnostics}\label{app:robustness}

This appendix examines the sensitivity of the results
to the curvature of data production and to integration
costs, and provides additional diagnostics on model fit and
the valuation of data capital.
Unless otherwise indicated, the analysis uses the
baseline calibration with $\phi=\phiHeadline$.
Data shares are reported using the aggregate and
average measures of \citet{belo2022}.

\begin{figure}[H]
  \centering
  \includegraphics[width=0.9\textwidth]{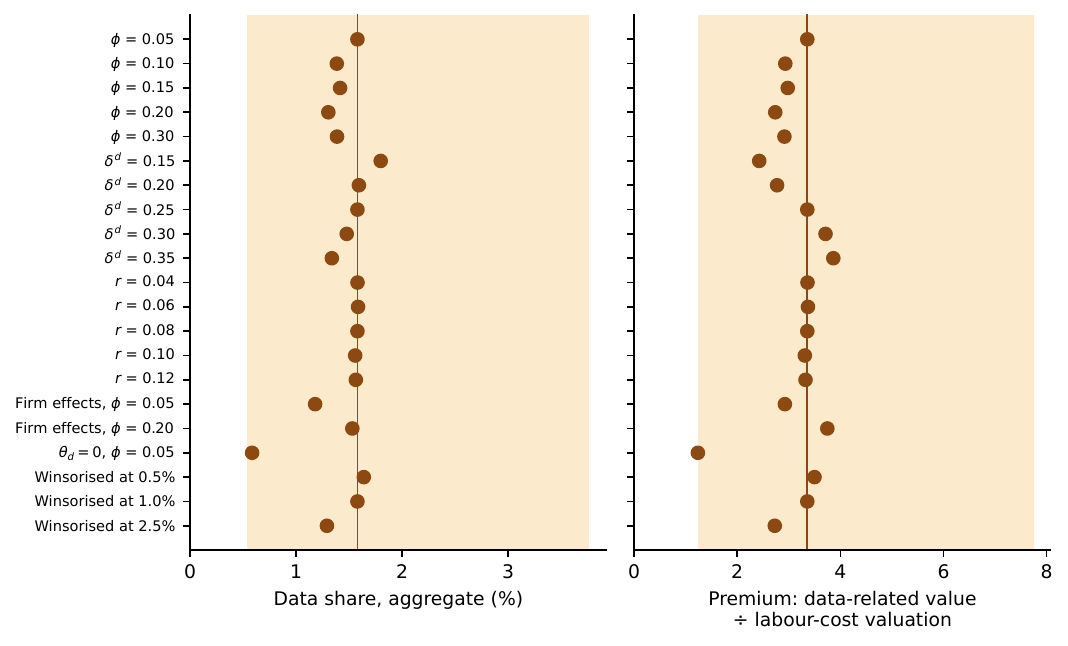}
  \caption{Data share and valuation premium across specifications}
  \label{fig:rob:overview}
  \floatnote{\emph{Notes:} Points: re-estimated specifications. Vertical line: baseline. Shaded band: 95 per cent interval of the baseline estimate.}
\end{figure}

\Cref{fig:rob:overview} gives an overview of the aggregate
data share and the valuation premium across specifications.
Besides the curvature grid and the restriction $\theta_d=0$
discussed below, it includes preliminary estimates over
alternative data depreciation rates, discount rates and
winsorisation thresholds, and with firm effects. The full
results for these checks will be added in a later version
of the paper.

\subsection{Sensitivity to calibrated parameters}
\label{sec:rob:grids}

\paragraph{Curvature of data production.}

\begin{figure}[H]
  \centering
  \resizebox{\textwidth}{!}{%
    \includegraphics[height=6cm]{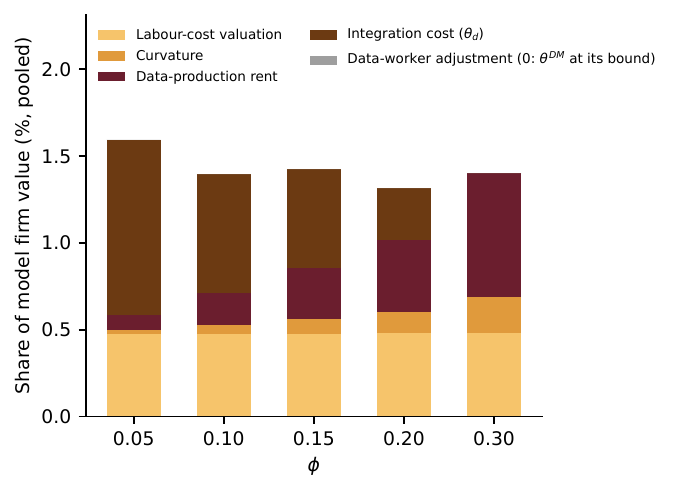}%
    \hspace{0.5cm}%
    \includegraphics[height=6cm]{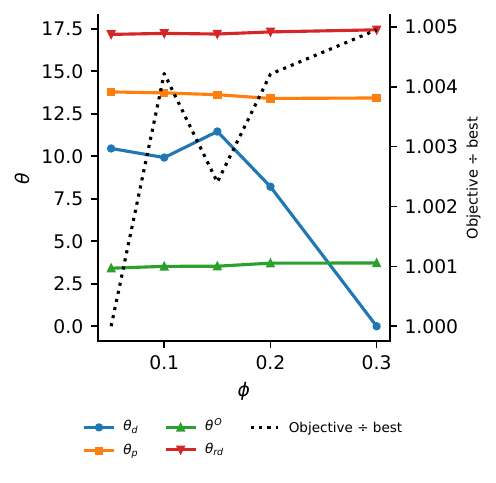}}
  \caption{Data-related value and coefficients across the curvature grid}
  \label{fig:phicomposition}
  \floatnote{\emph{Notes:} Left: contribution of each
  valuation term as a percentage of model firm value, sums
  pooled over all firm-years. Right: estimated coefficients
  (left axis) and objective relative to its lowest value on
  the grid (right axis). Parameters are re-estimated at each
  value of $\phi$.}
\end{figure}

\Cref{sec:res:valuationdeterminants} shows that the aggregate contribution
of data to firm value is relatively stable across
alternative values of $\phi$, while its composition and
the shadow value of installed data capital are
considerably more sensitive.
\Cref{tab:rob:phi} reports the estimates across the grid,
and \cref{fig:phicomposition} the composition of
data-related value, the coefficients and the objective.

The shadow value of installed data capital relative to
the imputed full-cost valuation declines from
\gridZeroFiveStockValueOverFullCost\ at $\phi=\phiGridMin$
to \gridThreeZeroStockValueOverFullCost\ at
$\phi=\phiGridMax$.
The direction of the difference between the two therefore
depends on the assumed production technology.
The composition of data-related value explains this
decline.
As curvature increases, the contribution of integration
costs declines, while the data-production rent rises from
\gridZeroFiveTermRentPct\ to \gridThreeZeroTermRentPct\
per cent of model firm value, approximately half of total
data-related value at the highest curvature calibration.

The estimation objective at the top of the grid is
\robPhiThreeZeroObjectiveOverBest\ times its lowest value.
Market valuations therefore provide limited information
for distinguishing between the alternative calibrations,
and hence between the shadow value of installed data
capital and the data-production rent.

The integration-cost parameter reaches its lower bound
at the highest value of $\phi$.
Its magnitude is not directly comparable across
calibrations because its units depend on $\phi$.

\begin{table}[H]
  \centering
  \caption{Estimates across the curvature grid}
  \label{tab:rob:phi}
  \begin{adjustbox}{max width=\linewidth}
  \begin{tabular}{lrrrrrrrr}
    \toprule
    & \multicolumn{2}{c}{Data share (\%)} & & Stock / & & & & \\
    \cmidrule(lr){2-3}
    & Aggregate & Average & Premium & lab.\ cost & $\theta_p$ & $\theta_{L,O}$ & $\theta_d$ & $R^2$ \\
    \midrule
    $\phi=\phiGridMin$ & $\robPhiZeroFiveDataAggPct$ & $\robPhiZeroFiveDataAvgPct$ & $\robPhiZeroFivePremium$ & $\robPhiZeroFiveStockValueOverAverageCost$ & $\robPhiZeroFiveThetaP$ & $\robPhiZeroFiveThetaLo$ & $\robPhiZeroFiveThetaD$ & $\robPhiZeroFiveXsRsq$ \\
    $\phi=\robPhiOneZeroValue$ & $\robPhiOneZeroDataAggPct$ & $\robPhiOneZeroDataAvgPct$ & $\robPhiOneZeroPremium$ & $\robPhiOneZeroStockValueOverAverageCost$ & $\robPhiOneZeroThetaP$ & $\robPhiOneZeroThetaLo$ & $\robPhiOneZeroThetaD$ & $\robPhiOneZeroXsRsq$ \\
    $\phi=\robPhiOneFiveValue$ & $\robPhiOneFiveDataAggPct$ & $\robPhiOneFiveDataAvgPct$ & $\robPhiOneFivePremium$ & $\robPhiOneFiveStockValueOverAverageCost$ & $\robPhiOneFiveThetaP$ & $\robPhiOneFiveThetaLo$ & $\robPhiOneFiveThetaD$ & $\robPhiOneFiveXsRsq$ \\
    $\phi=\robPhiTwoZeroValue$ & $\robPhiTwoZeroDataAggPct$ & $\robPhiTwoZeroDataAvgPct$ & $\robPhiTwoZeroPremium$ & $\robPhiTwoZeroStockValueOverAverageCost$ & $\robPhiTwoZeroThetaP$ & $\robPhiTwoZeroThetaLo$ & $\robPhiTwoZeroThetaD$ & $\robPhiTwoZeroXsRsq$ \\
    $\phi=\phiGridMax$ & $\robPhiThreeZeroDataAggPct$ & $\robPhiThreeZeroDataAvgPct$ & $\robPhiThreeZeroPremium$ & $\robPhiThreeZeroStockValueOverAverageCost$ & $\robPhiThreeZeroThetaP$ & $\robPhiThreeZeroThetaLo$ & $\robPhiThreeZeroThetaD$ & $\robPhiThreeZeroXsRsq$ \\
    \bottomrule
  \end{tabular}
  \end{adjustbox}
  \floatnote{\emph{Notes:} Parameters re-estimated at each $\phi$ (the baseline specification re-estimated at each value, without cross-validation). $\theta_d$ is not comparable across $\phi$. Premium: total data-related firm value over the labour-cost valuation. $R^2$: cross-sectional, portfolio $V/A$.}
\end{table}

In \cref{fig:phicomposition}, the coefficients on physical
capital, other labour and R\&D barely move across the grid;
the adjustment is in the integration-cost coefficient.

\subsection{Restricted integration costs}
\label{sec:rob:thetad}

Imposing $\theta_d=0$ and re-estimating the remaining
parameters reduces the aggregate data share to
\robThetaDZeroPhiZeroFiveDataAggPctTwoDp\ per cent
(\cref{tab:rob:alt}).
This restriction substantially reduces the valuation
premium, illustrating the importance of integration
costs for the baseline estimates.

\begin{table}[H]
  \centering
  \caption{Estimates with restricted integration costs}
  \label{tab:rob:alt}
  \begin{adjustbox}{max width=\linewidth}
  \begin{tabular}{lrrrrrrrr}
    \toprule
    & \multicolumn{2}{c}{Data share (\%)} & & Stock / & & & & \\
    \cmidrule(lr){2-3}
    & Aggregate & Average & Premium & lab.\ cost & $\theta_p$ & $\theta_{L,O}$ & $\theta_d$ & $R^2$ \\
    \midrule
    Baseline, $\phi=\phiHeadline$ & $\robPhiZeroFiveDataAggPct$ & $\robPhiZeroFiveDataAvgPct$ & $\robPhiZeroFivePremium$ & $\robPhiZeroFiveStockValueOverAverageCost$ & $\robPhiZeroFiveThetaP$ & $\robPhiZeroFiveThetaLo$ & $\robPhiZeroFiveThetaD$ & $\robPhiZeroFiveXsRsq$ \\
    $\theta_d=0$, $\phi=\phiHeadline$ & $\robThetaDZeroPhiZeroFiveDataAggPct$ & $\robThetaDZeroPhiZeroFiveDataAvgPct$ & $\robThetaDZeroPhiZeroFivePremium$ & $\robThetaDZeroPhiZeroFiveStockValueOverAverageCost$ & $\robThetaDZeroPhiZeroFiveThetaP$ & $\robThetaDZeroPhiZeroFiveThetaLo$ & $\robThetaDZeroPhiZeroFiveThetaD$ & $\robThetaDZeroPhiZeroFiveXsRsq$ \\
    \bottomrule
  \end{tabular}
  \end{adjustbox}
  \floatnote{\emph{Notes:} The restricted row re-estimates the model with $\theta_d=0$. Premium: total data-related firm value over the labour-cost valuation. $R^2$: cross-sectional, portfolio $V/A$.}
\end{table}

\subsection{Model fit and cross-validation}
\label{sec:rob:fit}

We assess predictive performance using cross-validation
across time and across firms (\cref{tab:rob:cv}).
Out-of-sample portfolio-level $R^2$ averages
\cvTimeTestPortfolioRsqCrossSection\ across time folds and
\cvFirmTestPortfolioRsqCrossSection\ across held-out-firm folds.
Predictive performance at the individual firm level
is considerably weaker.
These results motivate our emphasis on portfolio,
sectoral and aggregate valuations rather than
individual firm-level estimates.

\begin{table}[H]
  \centering
  \caption{Cross-validation}
  \label{tab:rob:cv}
  \begin{tabular}{lrrrr}
    \toprule
     & \multicolumn{2}{c}{Portfolio $R^2$} & \multicolumn{2}{c}{Firm-year $R^2$} \\
    \cmidrule(lr){2-3}\cmidrule(l){4-5}
     & Cross-section & Time series & Clipped & Raw \\
    \midrule
    Training rows & \cvTrainPortfolioRsqCrossSection & \cvTrainPortfolioRsqTimeSeries & \cvTrainFirmRsqClipped & $\cvTrainFirmRsqRaw$ \\
    Held-out years & \cvTimeTestPortfolioRsqCrossSection & \cvTimeTestPortfolioRsqTimeSeries & \cvTimeTestFirmRsqClipped & $\cvTimeTestFirmRsqRaw$ \\
    Held-out firms & \cvFirmTestPortfolioRsqCrossSection & \cvFirmTestPortfolioRsqTimeSeries & \cvFirmTestFirmRsqClipped & $\cvFirmTestFirmRsqRaw$ \\
    \bottomrule
  \end{tabular}
  \floatnote{\emph{Notes:} Means over \nCvFolds\ folds per scheme, $\phi=\phiHeadline$. $R^2$ on $V/A$. Schemes as in \cref{sec:est:fit}.}
\end{table}

\subsection{Economic diagnostics}
\label{sec:rob:diagnostics}

At the baseline, the share of firm-years with a negative
shadow price of installed data capital is
\negativeShadowPriceFirmYearsPct\ per cent; their shares of
the data stock and of its shadow value are
\negativeShadowPriceDataStockPct\ and
\negativeShadowPriceStockValuePct\ per cent.

\end{appendices}

\end{document}